\documentclass[aps, prd, onecolumn, tightenlines, notitlepage, superscriptaddress, nofootinbib, preprintnumbers, floatfix,showkeys,11pt,altaffilletter]{revtex4-2}
\pdfoutput=1
\usepackage[normalem]{ulem}
\usepackage{amstext}
\usepackage{amssymb}
\usepackage{amsmath}
\usepackage{graphicx}
\graphicspath{{plots/}}
\usepackage{url}
\usepackage{color}
\usepackage{caption}
\usepackage{subcaption}
\usepackage{placeins} 
\usepackage{ulem}
\usepackage[utf8]{inputenc}
\pdfoutput=1
\usepackage{textcomp}
\usepackage{comment}
\usepackage{yfonts}
\usepackage{epsfig,amsfonts,mathrsfs,amsmath,amssymb,graphicx,color,slashed,multirow}
\usepackage{amsmath,latexsym,amssymb,graphicx,slashed,color,enumerate,url,cancel,gensymb}
\usepackage{textcomp}

\usepackage[x11names]{xcolor}
\usepackage[colorlinks,linktoc=page]{hyperref}

\usepackage{booktabs}
\usepackage{adjustbox}

\definecolor{vdrgreen}{rgb}{0.0, 0.7, 0.0}

\definecolor{indianred}{rgb}{0.8, 0.36, 0.36}
\definecolor{blue(ncs)}{rgb}{0.0, 0.53, 0.74}
\def\d{\mathrm{d}}

\AtBeginDocument{\hypersetup{citecolor=indianred,linkcolor=indianred,urlcolor=indianred}}

\usepackage{float}
\usepackage[T1]{fontenc}
\usepackage{ae,aecompl}
\graphicspath{{Figures/}}
\usepackage{appendix}



\newcommand{\AddrIISERB}{Department of Physics, Indian Institute of Science Education and Research - Bhopal, \\ 
Bhopal Bypass Road, Bhauri, Bhopal 462066, India}

\newcommand{\AddrUHH}{%
  Institute of Experimental Physics, University of Hamburg, 22761, Hamburg, Germany}

\usepackage{orcidlink}
\begin{document}

\title{\LARGE \textcolor{indianred}{One Event, Many Interpretations: Dark Matter Scenarios for the LZ High Energy Nuclear Recoil}}
\author{Ayan Chattaraj~\orcidlink{0009-0001-3561-7049}}
\email{ayan23@iiserb.ac.in}
\affiliation{\AddrIISERB}
\author{Anirban Majumdar~\orcidlink{0000-0002-1229-7951}}\email{anirban19@iiserb.ac.in}
\affiliation{\AddrIISERB}
\author{Dimitrios K. Papoulias~\orcidlink{0000-0003-0453-8492}}\email{dimitrios.papoulias@uni-hamburg.de}
\affiliation{\AddrUHH}
\author{Rahul Srivastava~\orcidlink{0000-0001-7023-5727}}
\email{rahul@iiserb.ac.in}
\affiliation{\AddrIISERB}

\begin{abstract}

\vspace{1cm}

The LUX-ZEPLIN (LZ) Collaboration has recently reported a single high-energy nuclear recoil event, LZ230616, at $T_\mathcal{N}= 248 \pm 23 \rm{(stat)} \pm 23 \rm{(sys)}$~keV, with no accompanying excess at lower recoil energies. We interpret this event in terms of spin-1/2 dark matter (DM) scattering off xenon nuclei. We perform a comprehensive analysis considering the possibility of: 1) elastic, 2) endothermic inelastic and 3) exothermic inelastic scattering. In each case we further consider the possibility of scattering happening through a heavy mediator such as: a) scalar, b) vector, c) pseudoscalar and d) axial-vector.
 Using a binned likelihood constructed from the public LZ data and the Feldman-Cousins approach, we determine the $90\%$ CL confidence regions and the local significance of each scenario. For elastic scattering, the steeply falling recoil spectra of the coherent scalar and vector interactions disfavor a DM interpretation of the event at any DM mass.  In contrast, the pseudoscalar and axial-vector interactions, whose momentum and spin dependence suppress low-energy recoils, provide a viable DM interpretation of the event, with local significances reaching up to $2.9\sigma$ and $2.6\sigma$, respectively. Inelastic scattering kinematically suppresses low-energy recoils and can accommodate the observed event for all four mediators, with local significances up to $3.6\sigma$. For the scalar and vector mediators, such an interpretation requires mass splittings of $|\delta|\gtrsim 80$-$100$~keV, whereas for the spin-dependent interactions the data favor a DM interpretation across the entire kinematically accessible range of mass splittings considered.  Finally, we examine tree-level inelastic scattering as well as loop-induced elastic scattering mediated by the Standard Model Higgs and $Z$ bosons, finding viable DM interpretations of the event.

\end{abstract}

\maketitle

\newpage
\tableofcontents

\section{Introduction}
\label{sec:intro}

The LUX-ZEPLIN (LZ) Collaboration has recently reported a search for dark matter (DM) interactions in an extended nuclear recoil energy window, reaching recoil energies of about $270$~keV with an exposure of \(2.84~\mathrm{ton \times yr}\)~\cite{LZ:2026axp}. In the high-energy part of this window, where the expected background is very small, LZ observed an isolated event on 16 June 2023, dubbed LZ230616, consistent with a nuclear recoil energy of $T_\mathcal{N}=248\pm23\,(\mathrm{stat})\pm23\,(\mathrm{sys})~\mathrm{keV_{nr}}$.
No corresponding excess is observed at lower recoil energies. Interpreted as a DM signal, the LZ230616 event is in tension with the background-only hypothesis at a maximum local significance of $3.4\sigma$, which reduces to a global significance of $2.6\sigma$ once the look-elsewhere effect is taken into account~\cite{LZ:2026axp}. The Collaboration has interpreted the event within a broad set of DM-nucleus interactions. These include the twenty elastic interactions $\mathcal{L}_1$--$\mathcal{L}_{20}$ built from relativistic DM-quark operators, in isoscalar and isovector form, for DM masses between $10$~GeV and $4$~TeV, and inelastic scattering through the non-relativistic operators $\mathcal{O}_1$ and $\mathcal{O}_4$ for three DM masses and mass splittings up to $350$~keV. Most of the elastic interactions, as well as inelastic scattering with mass splittings of a few hundred keV, describe the event with local significances of $2.5$--$3.4\sigma$, whereas the inelastic interactions with $\delta\lesssim 50$~keV, which behave essentially as elastic scattering, show no preference for a signal.

The event has prompted a large number of studies exploring its possible origin. Neutrino interactions have been examined as a possible explanation that does not involve DM. Elastic neutrino-nucleus scattering has been shown to be excluded, both within and beyond the SM and for exotic neutrino fluxes~\cite{Chattaraj:2026nu}, whereas inelastic up-scattering of atmospheric neutrinos into a heavy neutral fermion can provide a viable explanation of  the LZ event~\cite{Jeesun:2026lz,AristizabalSierra:2026lz}. A substantial fraction of the remaining studies interpret LZ230616 as TeV-scale electroweak DM, most prominently a quasi-degenerate Higgsino, whose pseudo-Dirac splitting naturally leads to inelastic scattering~\cite{Wu:2026lz, Du:2026lz, Bisal:2026lz, Cheung:2026lz, Langhoff:2026hig, Unwin:2026hig, Smirnov:2026lz, Visinelli:2026lz, Paul:2026typeII}. This interpretation is, however, challenged by solar capture and the associated neutrino signals~\cite{Pospelov:2026lz, Bose:2026nu, Rodd:2026lz, Luengas:2026lz}. Elastic scattering through a momentum-dependent pseudoscalar interaction,  realized by a light Axion or Majoron has been shown to account for the event while evading these constraints~\cite{Unwin:2026rdp,CentellesChulia:2026ats}. Inelastic DM scattering with a mass splitting of a few hundred keV has been extensively studied, both at the phenomenological level, considering endothermic and exothermic scattering and accounting for constraints from the low- and high-energy sidebands~\cite{Su:2026lz, DiMauro:2026edge, Dent:2026lz, deLima:2026exo, Baer:2026exo, Zhu:2026endo, Fan:2026inel, Ahmed:2026iso, Xing:2026lz}, and within a variety of ultraviolet completions involving scalar, vector, axion-like or dark-photon mediators~\cite{Okada:2026BL, Lee:2026flavor, Du:2026UB, Bandyopadhyay:2026lz, Borah:2026SD, Yuan:2026alp, Lee:2026mix, Das:2026hiddenU1, Kumar:2026BL, An:2026alp, Okada:2026Zp, Tang:2026dp, Choudhury:2026hdo, DiMauro:2026UB, Unwin:2026axion, Kim:2026exo, Roy:2026exo,Pradhan:2026inq,Ahmed:2026jfv,Kim:2026euj,Dai:2026mbu}.
Alternative proposals include DM with magnetic-dipole or other electromagnetic interactions~\cite{Liang:2026dipole, Asadi:2026lz, He:2026dipole, Bera:2026anapole}, composite DM~\cite{Sannino:2026lz, Buttazzo:2026lz}, boosted DM~\cite{Alhazmi:2026lz, Kannike:2026lz, Heikinheimo:2026lz, Chauhan:2026lz,Mahapatra:2026lz}, DM absorption~\cite{Lou:2026lz}, and neutron disappearance~\cite{Aghaie:2026lz, Lee:2026neutron}. Since both elastic and inelastic interpretations rely on the high-velocity tail of the DM halo, a number of studies  have also examined the dependence of the signal on  astrophysical inputs~\cite{McCabe:2026lz, OHare:2026lz, Das:2026gaia, Oliveira:2026jtn}, and proposed ways to discriminate between interpretations with other targets and observables~\cite{Palmisano:2026lz, Graham:2026heavy}.

In this work, we revisit the DM interpretation of LZ230616 within a model-independent framework based on Standard Model (SM) as well as new physics mediators. We consider a spin-1/2 weakly interacting massive particle (WIMP) that couples to quarks through a heavy scalar, pseudoscalar, vector or axial-vector mediator, and scatters off xenon either elastically or inelastically, in both the endothermic and the exothermic regime for the inelastic scattering case. 
For each of the resulting scenarios, we confront the predicted signal with the binned LZ data following Ref.~\cite{Oliveira:2026jtn}. We construct the $90\%$ confidence level (CL) regions in the space of DM mass, mass splitting and coupling relying on the Feldman-Cousins method, and quantify the preference for a signal through the local significance.
In contrast to the analysis performed by the LZ Collaboration, we also consider exothermic scattering, and translate the effective couplings into the couplings and masses of the underlying mediators for a heavy mediator. Additionally, we explore whether the event can be accounted for by inelastic DM scattering mediated by the SM $Z$ and Higgs bosons.

The paper is organized as follows. In Sec.~\ref{subsec:rate} we review the kinematics of elastic and inelastic DM-nucleus scattering and discuss which part of the DM velocity distribution produces high-energy recoils, while in Sec.~\ref{subsec:xsec} we present the interaction channels and the corresponding differential cross sections. Sec.~\ref{sec:analysis} describes the statistical analysis of the LZ data. Our results are presented in Sec.~\ref{sec:results}, separately for elastic, endothermic and exothermic scattering. The case of both endothermic and exothermic inelastic scattering via SM mediators ($Z$ and $h$) are discussed separately in greater detail in subsections \ref{sec:results_endo_SM} and \ref{sec:results_exo_SM}, respectively. Here, the constraints and their impact on allowed parameter space from loop-induced elastic scattering are also analyzed.   Finally, our conclusions are summarized  in Sec.~\ref{sec:conclusions}.

\section{Theory}

\subsection{Dark Matter Nucleus Scattering}
\label{subsec:rate}

 We consider a generic spin-1/2 WIMP dark matter $\chi_1$ that scatters off a target nucleus $\mathcal{N}$ either elastically, $\chi_1\,\mathcal{N}\to\chi_1\,\mathcal{N}$, or inelastically into a nearly degenerate partner state, $\chi_1\,\mathcal{N}\to\chi_2\,\mathcal{N}$, with mass splitting\footnote{Note that in our convention, $\chi_1$  always accounts for the  dark matter abundance in the Galactic halo  as described by the Standard Halo Model. Instead, the partner state $\chi_2$  has a negligible Galactic abundance.}
\begin{equation}
\label{eq:delta}
\delta \equiv m_{\chi_2}-m_{\chi_1}\,, \qquad |\delta| \ll m_{\chi_1}\,.
\end{equation}
The case $\delta>0$ corresponds to \emph{endothermic} scattering, in which part of the kinetic energy of the incoming WIMP is spent in up-scattering to the heavier state, while $\delta<0$ corresponds to \emph{exothermic} scattering, in which the incoming state de-excites and the released mass energy is transferred to the recoiling nucleus~\cite{Tucker-Smith:2001myb, Graham:2010ca, Essig:2010ye}. Elastic scattering is recovered for $\delta=0$, and throughout we write $m_\chi\equiv m_{\chi_1}$ for the mass of the incoming state. The differential rate of nuclear recoil events is given by~\cite{Lewin:1995rx, Freese:2012xd}
\begin{equation}
\label{Eq.DM_Nuclear_Scattering}
\left[\frac{\d R}{\d T_\mathcal{N}}\right]^X_{\chi \mathcal{N}} = t_\mathrm{run}\, N_\mathrm{target}\, n_\chi \int_{v_\mathrm{min}}^{v_\mathrm{max}} \d^3v \; v\, f(\mathbf{v})\, \frac{\d\sigma^X_{\chi \mathcal{N}}}{\d T_\mathcal{N}}\,,
\end{equation}
where $T_\mathcal{N}$ is the nuclear recoil energy, $t_\mathrm{run}$ is the experiment exposure time, and $N_\mathrm{target} = m_\mathrm{det} N_A / m_\mathrm{target}$ is the number of target nuclei in the detector, while $X$ denotes the nature of the SM or  beyond the SM (BSM) interaction. Here, $N_A$ denotes Avogadro's number, $m_\mathrm{target}$ is the molar mass of the target nuclei, and $m_\mathrm{det}$ is the detector fiducial mass. The rate also accounts for the WIMP number density $n_\chi = \rho_\chi / m_\chi$, where we adopt the Standard Halo Model (SHM) with $\rho_\chi = 0.3~\mathrm{GeV/cm}^3$ fixed to the local DM density. The integration runs over all WIMP velocities in the laboratory frame that are kinematically capable of producing a nuclear recoil of energy $T_\mathcal{N}$. The lower limit, $v_\mathrm{min}(T_\mathcal{N})$, denotes the minimum WIMP speed required to produce such a recoil and is derived below for elastic, endothermic and exothermic scattering. The upper limit, $v_\mathrm{max}=v_\mathrm{esc}+v_\mathrm{lab}$, corresponds to the maximum WIMP speed in the laboratory frame for a gravitationally bound DM halo.

The WIMP velocity distribution $f(\mathbf{v})$ in the laboratory frame is obtained via the Galilean transformation $f(\mathbf{v}) = \tilde{f}(\mathbf{v}+\mathbf{v}_\mathrm{lab})$, where $\tilde{f}(\mathbf{v})$ is the distribution in the DM rest frame and $|\mathbf{v}_\mathrm{lab}| = 253.7~\mathrm{km/s}$ is the lab velocity relative to the local DM rest frame. Under the assumption of the SHM, the local DM halo is smooth, virialized and isotropic, with a Maxwellian velocity distribution of root-mean-square (rms) dispersion $\sigma_v$. The distribution in the DM rest frame is
\begin{equation}
\label{eq:SHM}
\tilde{f}(\mathbf{v}) = \frac{1}{N_\mathrm{esc}} \left( \frac{3}{2\pi\sigma_v^2} \right)^{3/2} e^{-3v^2 / (2\sigma_v^2)}\, \Theta(v_\mathrm{esc} - |\mathbf{v}|)\,,
\end{equation}
where the Heaviside function $\Theta(x)$ enforces the cutoff at the Galactic escape velocity $v_\mathrm{esc} = 544~\mathrm{km/s}$. The normalization factor $N_\mathrm{esc}$ is
\begin{equation}
\label{eq:Nesc}
N_\mathrm{esc} = \mathrm{erf}\!\left[\frac{v_\mathrm{esc}}{v_{_0}}\right] - \frac{2}{\sqrt{\pi}}\frac{v_\mathrm{esc}}{v_{_0}}\, e^{-(v_\mathrm{esc}/v_{_0})^2}\,,
\end{equation}
where the local circular speed $v_{_0} = 238~\mathrm{km/s}$ is related to $\sigma_v$ through $v_{_0} = \sqrt{2/3}\,\sigma_v$. With these choices the laboratory-frame speed distribution peaks at $|\mathbf{v}|\simeq 340~\mathrm{km/s}$ and terminates at $v_\mathrm{max} = 798~\mathrm{km/s}$.

We now turn to the kinematics. Consider a WIMP with laboratory speed $v$ scattering off a nucleus at rest. In the center of mass frame, non relativistic energy conservation reads
\begin{equation}
\label{eq:energy_cons}
\frac{1}{2}\,\mu_{\chi\mathcal{N}}\, v^2 = \frac{1}{2}\,\mu_{\chi\mathcal{N}}\, v'^2 + \delta\,,
\end{equation}
where $v'$ is the final relative speed, $\mu_{\chi\mathcal{N}} = m_\chi m_\mathcal{N}/(m_\chi + m_\mathcal{N})$ is the $\chi$--$\mathcal{N}$ reduced mass, $m_\mathcal{N}$ is the nucleus mass, while terms of $\mathcal{O}(\delta/m_\chi)$ have been neglected.  The momentum transfer $\mathbf{q} = \mu_{\chi\mathcal{N}}(\mathbf{v}-\mathbf{v}')$ is related to the nuclear recoil energy through $q^2 = 2\,m_\mathcal{N}\,T_\mathcal{N}$, where $q\equiv|\mathbf{q}|$. Eliminating the scattering angle, one finds that a recoil of energy $T_\mathcal{N}$ is kinematically accessible provided that $v \geq |q/(2\mu_{\chi\mathcal{N}}) + \delta/q|$. The minimum WIMP speed required to produce such a recoil is therefore given by
\begin{equation}
\label{eq:vmin_general}
v_\mathrm{min}(T_\mathcal{N}) = \frac{1}{\sqrt{2\,m_\mathcal{N}\,T_\mathcal{N}}}\left| \frac{m_\mathcal{N}\,T_\mathcal{N}}{\mu_{\chi\mathcal{N}}} + \delta \right|,
\end{equation}
which, for elastic, endothermic and exothermic scattering, explicitly reads
\begin{equation}
\label{eq:vmin}
v_\mathrm{min}(T_\mathcal{N}) =
\begin{cases}
\displaystyle \sqrt{\frac{m_\mathcal{N}\,T_\mathcal{N}}{2\,\mu_{\chi\mathcal{N}}^{\,2}}} & \text{(elastic, } \delta=0\text{)}\,, \\[4ex]
\displaystyle \frac{1}{\sqrt{2\,m_\mathcal{N}\,T_\mathcal{N}}}\left( \frac{m_\mathcal{N}\,T_\mathcal{N}}{\mu_{\chi\mathcal{N}}} + \delta \right) & \text{(endothermic, } \delta>0\text{)}\,, \\[4ex]
\displaystyle \frac{1}{\sqrt{2\,m_\mathcal{N}\,T_\mathcal{N}}}\left| \frac{m_\mathcal{N}\,T_\mathcal{N}}{\mu_{\chi\mathcal{N}}} - |\delta| \right| & \text{(exothermic, } \delta<0\text{)}\,.
\end{cases}
\end{equation}
Equivalently, a WIMP of speed $v$ can only produce recoil energies inside the window
\begin{equation}
\label{eq:Twindow}
T_\mathcal{N}^{\pm}(v) = \frac{\mu_{\chi\mathcal{N}}^{2}\, v^{2}}{2\, m_\mathcal{N}} \left[ 1 \pm \sqrt{1-\frac{2\delta}{\mu_{\chi\mathcal{N}}\, v^{2}}} \right]^{2},
\end{equation}
and the full range of recoil energies accessible in a given target is $T_\mathcal{N}^-(v_\mathrm{max}) \leq T_\mathcal{N} \leq T_\mathcal{N}^+(v_\mathrm{max})$. Outside this range the rate of Eq.~\eqref{Eq.DM_Nuclear_Scattering} becomes zero, independently of the interaction $X$.

The three cases in Eq.~\eqref{eq:vmin} are qualitatively different. In the elastic case $v_\mathrm{min}\propto\sqrt{T_\mathcal{N}}$ vanishes as $T_\mathcal{N}\to 0$ and grows monotonically with energy, so that $T^-_\mathcal{N}(v)=0$ for every $v$. Hence  for elastic scattering, arbitrarily slow WIMPs can produce arbitrarily small recoils, and the accessible part of the velocity distribution shrinks monotonically as $T_\mathcal{N}$ increases. In both inelastic cases, instead, $v_\mathrm{min}$ becomes very large as $T_\mathcal{N}\to 0$ because of the term $\delta/\sqrt{2m_\mathcal{N}T_\mathcal{N}}$. Consequently, low energy recoils can only be produced by WIMPs from the high velocity end of the distribution, and recoils with $T_\mathcal{N} < T^-_\mathcal{N}(v_\mathrm{max})$ are kinematically forbidden, since they would require WIMP speeds above $v_\mathrm{max}$.
For endothermic scattering, $v_\mathrm{min}$ has a minimum value
\begin{equation}
\label{eq:Tstar_endo}
v_\delta \equiv \sqrt{\frac{2\delta}{\mu_{\chi\mathcal{N}}}}\,,
\qquad \text{reached at} \qquad
T^\ast_\mathcal{N} = \frac{\mu_{\chi\mathcal{N}}\,\delta}{m_\mathcal{N}}\,,
\end{equation}
and hence WIMPs slower than $v_\delta$ do not have enough energy to produce $\chi_2$ and cannot scatter. Since no WIMP in the halo is faster than $v_\mathrm{max}$, only splittings with $\delta < \delta_\mathrm{max} = \mu_{\chi\mathcal{N}} v_\mathrm{max}^2/2$ can be probed.
For exothermic scattering, the situation is different, and $v_\mathrm{min}$ drops to zero at
\begin{equation}
\label{eq:Tstar_exo}
T^\ast_\mathcal{N} = \frac{\mu_{\chi\mathcal{N}}\,|\delta|}{m_\mathcal{N}}\,.
\end{equation}
Here, the released energy $|\delta|$ drives the recoil, so even very slow WIMPs can scatter, and there is no kinematic upper limit on $|\delta|$. 
WIMPs of any speed can produce a recoil of energy $T^\ast_\mathcal{N}$, while slower WIMPs produce recoils within a narrower energy range around this value.

These features determine which part of the velocity distribution is responsible for a high energy recoil, and hence whether an isolated high energy event, such as the one recently reported by LZ at $T_\mathcal{N}\simeq 248~\mathrm{keV}$~\cite{LZ:2026axp}, can arise without an accompanying excess at low energies. In the elastic case, producing a $248~\mathrm{keV}$ xenon recoil from a TeV-scale WIMP requires $v_\mathrm{min}\simeq 305$--$340~\mathrm{km/s}$, close to the peak of the laboratory frame distribution. Such recoils can be produced by all WIMPs faster than $v_\mathrm{min}$, which make up about $55\%$ of the local WIMPs. However, since $T^-_\mathcal{N}(v)=0$, every WIMP capable of producing a $248~\mathrm{keV}$ recoil can equally produce a lower energy recoil event, while the remaining slower WIMPs contribute exclusively at lower recoil energies. The low recoil window therefore always receives contributions from a larger portion of the velocity distribution than any high energy bin. For the coherent spin-independent interactions, once nuclear form factor suppression at large momentum transfer is included, the elastic spectrum is steeply falling, and a $248~\mathrm{keV}$ recoil comes at the price of overpopulating the low energy WIMP search region, where no corresponding excess is observed. Spin-dependent interactions, such as those mediated by axial-vector and pseudoscalar mediators, lead to flatter spectra since the nuclear spin responses decrease more slowly with momentum transfer than the charge form factor. In the pseudoscalar case, the additional momentum dependence of the cross section further flattens the recoil spectrum (see the next section). The velocity distribution still favors low energies, but the low energy region then receives only a moderate number of events, which can remain compatible with the data.

Endothermic scattering removes this tension, because only the tail of the DM velocity distribution can contribute. For a xenon target with $\delta\simeq 150$--$200~\mathrm{keV}$ and TeV-scale WIMPs, Eq.~\eqref{eq:Tstar_endo} implies $v_\delta\simeq 470$--$575~\mathrm{km/s}$. This is well above the peak of $f(\mathbf{v})$, so only about $6$--$20\%$ of the local WIMPs can scatter (a $248~\mathrm{keV}$ recoil requires $v_\mathrm{min}\simeq 490$--$580~\mathrm{km/s}$). Therefore, the central part of the distribution, which in the elastic case overpopulates the low recoil window, is kinematically forbidden. Low energy recoils require WIMP velocities close to $v_\mathrm{max}$, and below $T^-_\mathcal{N}(v_\mathrm{max})\simeq 16~(32)~\mathrm{keV}$ for $\delta=150~(200)~\mathrm{keV}$ they are kinematically forbidden. Most recoils  cluster around $T^\ast_\mathcal{N}\simeq 135$--$200~\mathrm{keV}$, where the smallest speed $v_\delta$ is sufficient. The spectrum therefore peaks at high recoil energies, induced by the high velocity tail which contains few WIMPs. Hence, based on kinematic arguments, a single event at a few hundred keV, with no corresponding excess at low energies, is expected.

Exothermic scattering suppresses the low recoil window through a different mechanism. Interestingly the energy scale of the signal is set by the released mass energy rather than the WIMP speed. Choosing $T^\ast_\mathcal{N}\simeq 248~\mathrm{keV}$ in Eq.~\eqref{eq:Tstar_exo} gives $|\delta|\simeq 250$--$280~\mathrm{keV}$ for TeV-scale WIMPs on xenon. Most WIMPs then produce recoils close to $T^\ast_\mathcal{N}$. For instance, a WIMP with typical speed $v\simeq 340~\mathrm{km/s}$ can only produce recoils with $T_\mathcal{N}\simeq 90$--$700~\mathrm{keV}$. Low energy recoils need the highest speeds, and below $T^-_\mathcal{N}(v_\mathrm{max})\simeq 28$--$34~\mathrm{keV}$ they are kinematically forbidden. The roles are therefore reversed with respect to the endothermic case. The bulk of the halo populates the high energy region around $T^\ast_\mathcal{N}$, while only the tail reaches the low recoil window. Since the incoming state $\chi_1$ is the heavier one, exothermic scattering requires $\chi_1$ to live longer than the age of the Universe, so that a sizable fraction of the present day halo is still in this state.

In both inelastic scenarios the predictions are particularly sensitive to the high velocity end of $f(\mathbf{v})$, and therefore to the adopted values of $v_\mathrm{esc}$ and $v_\mathrm{lab}$. In the endothermic case the tail supplies the entire signal, while in the exothermic case it controls the population in the low energy recoil window.

\subsection{Interaction channels and differential cross sections}
\label{subsec:xsec}

We consider a model-agnostic framework for DM–quark interactions described by Lorentz invariant bilinear operators involving the DM and quark fields, with a BSM mediator $X=S, P, V, A$ (scalar, pseudoscalar, vector, or axial-vector) of mass $M_X$. The interaction Lagrangian is given by,
\begin{equation}
\label{eq:Lint}
\mathcal{L}^X = X \Big[ \textsl{g}^X_\chi \left(\bar\chi_2\, \Gamma_X\, \chi_1 + \mathrm{h.c.}\right) + \sum_{q} \textsl{g}^X_q\; \bar q\, \Gamma_X\, q \Big],
\qquad
\Gamma_X = \left\{\mathbb{I},\; i\gamma_5,\; \gamma^\mu,\; \gamma^\mu\gamma_5\right\}\, .
\end{equation}
For the scalar, vector and axial-vector mediators we assume universal quark couplings, $\textsl{g}^X_u = \textsl{g}^X_d = \textsl{g}^X_s = \textsl{g}^X_q$. Instead, for the pseudoscalar mediator we assume coupling to up quarks only, $\textsl{g}^P_d = \textsl{g}^P_s = 0$. Indeed, the choice of quark couplings matters for the pseudoscalar and deserves further discussion. In the nucleon matrix element of $\bar q\, i\gamma_5 q$, each quark contributes a direct term as well as a second term from the axial anomaly, i.e., the  one proportional to $\bar m$ in Eq.~\eqref{eq:CN}. If all light quarks couple with the same strength, summing over $q=u,d,s$ and using the identity $\bar m\sum_q 1/m_q = 1$ leads to an exact cancellation of the two terms, resulting in a vanishing pseudoscalar nucleon coupling~\cite{Cheng:2012qr,Bishara:2017pfq}. A signal is therefore possible only for flavor-dependent couplings. In the present study, we consider the simplest case, that is a nonzero coupling to the $u$ quark only. Coupling only to the $d$ quark leads to a nucleon coupling of comparable size. At leading order in $\delta/m_\chi$, the inelastic cross sections coincide with the elastic ones, so $\delta$ enters only through $v_\mathrm{min}$.

Following Ref.~\cite{Del_Nobile:2021wmp}, the effective nucleon couplings ($N = p, n$) are given by the expressions
\begin{align}
\label{eq:CN}
\textsl{g}^S_N &= \sum_{q=(u,d,s)} \textsl{g}^S_q\, \frac{m_N}{m_q}\, f^{(N)}_{Tq}+\sum_{Q=(c,b,t)} \textsl{g}^S_Q\, \frac{m_N}{m_Q}\, f^{(N)}_{TQ}\,, &
\textsl{g}^V_N &= \sum_{q=(u,d,s)} \textsl{g}^V_q\, F^{q,N}_1(0)\,, \nonumber \\
\textsl{g}^A_N &= \sum_{q=(u,d,s)} \textsl{g}^A_q\, \Delta^{(N)}_q\,, &
\tilde{\textsl{g}}^A_N(q^2) &= \sum_{q=(u,d,s)} \textsl{g}^A_q\, G^N_q(-q^2)\,, \\
\textsl{g}^P_N(q^2) &= \textsl{g}^P_u\, \frac{m_N}{m_u} \Big[ G^N_u(-q^2) - \bar m \sum_{q'=(u,d,s)} \frac{G^N_{q'}(-q^2)}{m_{q'}} \Big], \nonumber
\end{align}
where $F^{u,p}_1(0) = F^{d,n}_1(0) = 2$, $F^{d,p}_1(0) = F^{u,n}_1(0) = 1$, $F^{s,N}_1(0) = 0$, and $\bar m = (1/m_u + 1/m_d + 1/m_s)^{-1}$. The axial form factor, which includes the $\pi^0$ and $\eta$ poles, is
\begin{equation}
\label{eq:GqN}
G^N_q(-q^2) = \Delta^{(N)}_q - a^N_{q,\pi}\, \frac{q^2}{q^2 + m_\pi^2} - a^N_{q,\eta}\, \frac{q^2}{q^2 + m_\eta^2}\,,
\end{equation}
with $a^p_{u,\pi} = -a^p_{d,\pi} = g_A^3/2$, $a^n_{u,\pi} = -a^n_{d,\pi} = -g_A^3/2$, $a^N_{s,\pi} = 0$, and $a^N_{u,\eta} = a^N_{d,\eta} = -a^N_{s,\eta}/2 = g_A^8/6$ for both $N = p, n$. Here $g_A^3 = \Delta^{(p)}_u - \Delta^{(p)}_d$ and $g_A^8 = \Delta^{(p)}_u + \Delta^{(p)}_d - 2\Delta^{(p)}_s$. The scalar coupling $\textsl{g}^S_N$ of Eq.~\eqref{eq:CN} depends on the scalar quark content of the nucleon, $f^{(N)}_{Tq}$. For the light quarks we use $f^{(p)}_{Tu} = 0.026$, $f^{(p)}_{Td} = 0.038$, $f^{(p)}_{Ts} = 0.044$, $f^{(n)}_{Tu} = 0.018$, $f^{(n)}_{Td} = 0.056$ and $f^{(n)}_{Ts} = 0.044$~\cite{Freeman:2012ry, Alexandrou:2014sha, FlavourLatticeAveragingGroup:2019iem, Del_Nobile:2021wmp}. The heavy quarks contribute through their coupling to gluons, which gives~\cite{Del_Nobile:2021wmp}
\begin{equation}
\label{eq:fTG}
f^{(N)}_{TQ} = \frac{2}{27}\, f^{(N)}_{TG} \quad (Q = c, b, t)\,, \qquad
f^{(N)}_{TG} = 1 - \sum_{q=u,d,s} f^{(N)}_{Tq}\,,
\end{equation}
where $f^{(N)}_{TG}$ denotes the gluon contribution to the nucleon mass. This gives $f^{(p)}_{TG} = 0.892$ and $f^{(n)}_{TG} = 0.882$, so that each heavy quark contributes $f^{(p)}_{TQ} \simeq 0.066$ and $f^{(n)}_{TQ} \simeq 0.065$. The axial-vector and pseudoscalar couplings, $\textsl{g}^A_N$, $\tilde{\textsl{g}}^A_N$ and $\textsl{g}^P_N$, instead depend on the spin content of the nucleon, encoded in $\Delta^{(N)}_q$, which denotes the contribution of quark flavor $q$ to the nucleon spin. Here, we adopt  $\Delta^{(p)}_u = \Delta^{(n)}_d = 0.777$, $\Delta^{(p)}_d = \Delta^{(n)}_u = -0.438$ and $\Delta^{(p)}_s = \Delta^{(n)}_s = -0.053$~\cite{Lin:2018obj, FlavourLatticeAveragingGroup:2019iem, Del_Nobile:2021wmp}.

The respective differential cross sections read~\cite{Del_Nobile:2021wmp}
\begin{align}
\label{eq:xsec_S}
\frac{\d\sigma^{S}_{\chi\mathcal{N}}}{\d T_\mathcal{N}} &= \frac{2\, m_\mathcal{N}}{(2J+1)\, v^2}\, \frac{\big(\textsl{g}^{S}_\chi\big)^2}{\big(q^2+M_S^2\big)^2} \sum_{N,N'} \textsl{g}^{S}_N\, \textsl{g}^{S}_{N'}\, W^{NN'}_{M}(q)\,, \\[1ex]
\label{eq:xsec_V}
\frac{\d\sigma^{V}_{\chi\mathcal{N}}}{\d T_\mathcal{N}} &= \frac{2\, m_\mathcal{N}}{(2J+1)\, v^2}\, \frac{\big(\textsl{g}^{V}_\chi\big)^2}{\big(q^2+M_V^2\big)^2} \sum_{N,N'} \textsl{g}^{V}_N\, \textsl{g}^{V}_{N'}\, W^{NN'}_{M}(q)\,, \\[1ex]
\label{eq:xsec_A}
\frac{\d\sigma^{A}_{\chi\mathcal{N}}}{\d T_\mathcal{N}} &= \frac{2\, m_\mathcal{N}}{(2J+1)\, v^2}\, \frac{\big(\textsl{g}^{A}_\chi\big)^2}{\big(q^2+M_A^2\big)^2} \sum_{N,N'} \Big[ \textsl{g}^{A}_N\, \textsl{g}^{A}_{N'}\, W^{NN'}_{\Sigma'}(q) + \tilde{\textsl{g}}^{A}_N(q^2)\, \tilde{\textsl{g}}^{A}_{N'}(q^2)\, W^{NN'}_{\Sigma''}(q) \Big]\,, \\[1ex]
\label{eq:xsec_P}
\frac{\d\sigma^{P}_{\chi\mathcal{N}}}{\d T_\mathcal{N}} &= \frac{m_\mathcal{N}}{8\,(2J+1)\, v^2}\, \frac{q^4}{m_\chi^2\, m_N^2}\, \frac{\big(\textsl{g}^{P}_\chi\big)^2}{\big(q^2+M_P^2\big)^2} \sum_{N,N'} \textsl{g}^{P}_N(q^2)\, \textsl{g}^{P}_{N'}(q^2)\, W^{NN'}_{\Sigma''}(q)\,,
\end{align}
where $J$ represents the nuclear spin. The nuclear response functions $W^{NN'}_{M}$, $W^{NN'}_{\Sigma'}$ and $W^{NN'}_{\Sigma''}$ are computed from shell model calculations using  \textsc{DMFormFactor}~\cite{Anand:2013yka} (see also Ref.~\cite{Fitzpatrick:2012ix})\footnote{For the spin-dependent responses $W^{NN'}_{\Sigma'}$ and $W^{NN'}_{\Sigma''}$ of $^{129}$Xe and $^{131}$Xe, we use the updated shell model inputs obtained with the GCN5082 interaction~\cite{Hoferichter:2020osn}, in line with the LZ analysis~\cite{LZ:2023lvz}.}. The spin-independent scalar and vector interactions exhibit a coherent enhancement, and we sum over all naturally occurring xenon isotopes, weighted by their respective natural abundances. The axial-vector and pseudoscalar interactions are spin-dependent, so only $^{129}$Xe and $^{131}$Xe contribute, weighted by their natural abundances. The pseudoscalar cross section is additionally suppressed by $q^4/(m_\chi^2 m_N^2)$, which shifts its spectrum toward higher recoil energies.

Throughout this work we consider heavy mediators, $M_X^2\gg q^2$. The cross sections then depend on the couplings and on the mediator mass only through the effective coupling
\begin{equation}
\label{eq:CX}
C_X \equiv \frac{\sqrt{\textsl{g}^X_\chi\, \textsl{g}^X_q}}{M_X}\,.
\end{equation}
A light mediator, $M_X\lesssim q$, enhances the rate at small momentum transfer through the propagator $1/q^4$. It therefore shifts the spectrum toward low recoil energies, where LZ observes no excess, and cannot account for an isolated event at $T_\mathcal{N}\simeq 248$~keV. The largest momentum transfer in the region of interest is $q_{\rm max}\simeq 260$~MeV. We, therefore, restrict ourselves to $M_X\geq 1$~GeV in all cases.

\subsection{$Z$-mediated and Higgs-mediated inelastic scattering}
We also consider inelastic WIMP-nucleus scattering  mediated by the SM $Z$ or Higgs boson. In both cases the quark couplings and the mediator mass are fixed by the SM. For the $Z$ boson we follow Ref.~\cite{Smirnov:2026lz} and take the DM states to belong to an SU(2)$_L$ doublet with hypercharge $Y_\chi=-1$. The $Z$ coupling is fixed by the SM weak gauge coupling $g$, as 
\begin{equation}
\label{eq:CZ}
\textsl{g}^Z_\chi = \frac{g}{2c_W}\,, \qquad
\textsl{g}^Z_q = \frac{g}{2c_W}\, \textsl{g}^q_V\,, \qquad
\textsl{g}^u_V = \frac{1}{2}-\frac{4}{3}s_W^2\,, \qquad
\textsl{g}^d_V = \textsl{g}^s_V = -\frac{1}{2}+\frac{2}{3}s_W^2\,,
\end{equation}
where $c_W=\cos\theta_W$ and $s_W=\sin\theta_W$. Inserting $\textsl{g}^Z_q$ into Eq.~\eqref{eq:CN} gives $\textsl{g}^Z_p = g\,(1-4s_W^2)/(4c_W)$ and $\textsl{g}^Z_n = -g/(4c_W)$, so the $Z$ couples mainly to neutrons. We neglect the axial couplings of the quarks, since they couple only to the nuclear spin and lack the coherent enhancement. The cross section then follows from Eq.~\eqref{eq:xsec_V} with the substitution $M_V
 \to m_Z$. In the heavy mediator limit, $\textsl{g}^Z_\chi \textsl{g}^Z_N/m_Z^2 = (G_F/\sqrt{2})\,\{1-4s_W^2,\,-1\}$ for $N=p,n$. There is no free coupling, and the signal depends only on $m_\chi$ and $\delta$. For the Higgs boson the quark couplings follow from the SM Yukawa interactions, $\mathcal{L}\supset -(m_q/v_h)\,\bar q q\, h$, where $v_h=246$~GeV is the vacuum expectation value of the Higgs field. This gives $\textsl{g}^h_q = m_q/v_h$ for all six quarks, while the DM coupling to the Higgs is a free parameter. For inelastic scattering it is the off diagonal Yukawa coupling, $\mathcal{L}\supset -y_{\chi_1\chi_2h}\,\bar\chi_1\chi_2\,h+\mathrm{h.c.}$, so that $\textsl{g}^h_\chi = y_{\chi_1\chi_2h}$. The cross section then follows from Eq.~\eqref{eq:xsec_S} by trading $M_S$ with  $m_h = 125$~GeV, and the rate scales as $y_{\chi_1\chi_2h}^2$.

We note that in both the Higgs and the $Z$ boson mediated scenarios, the off-diagonal couplings of the DM states also induce elastic $\chi_1\,\mathcal{N}\to\chi_1\,\mathcal{N}$ scattering at loop level, through diagrams involving the Higgs and the $Z$ boson (see Appendix~\ref{app:loop}). Contrary to  inelastic scattering, the loop-induced elastic contributions are not suppressed at low recoil energies and  may have important implications for the probed parameter space. For this reason, the latter corrections are taken into account in the relevant results shown in Sections~\ref{sec:results_endo_SM} and \ref{sec:results_exo_SM}. For instance, in the Higgs case the loop-induced contribution to the rate scales as $y_{\chi_1\chi_2h}^4$ and  adds sizably to the inelastic one (without interference since the final states differ), causing an appreciable modification in  the allowed parameter space, which is particularly pronounced for larger values of $y_{\chi_1\chi_2h}$. In contrast, for the $Z$ boson the impact of loop effects is found to be rather small.

\section{Analysis strategy}
\label{sec:analysis}

LZ is a dual phase xenon time projection chamber. A particle interaction in the liquid xenon produces a prompt scintillation signal, $S1$, and a delayed signal, $S2$, from the ionization electrons that drift to the gas phase. Both are measured in photons detected (phd), and the corrected signals $S1_c$ and $S2_c$ are obtained from them by correcting for the position of the interaction in the detector.
The LZ Collaboration analyzed its data in the $(S1_c,\log_{10}S2_c)$ plane by means of an unbinned profile likelihood, for a total exposure of $\mathcal{E}=2.84~\mathrm{ton \times yr}$~\cite{LZ:2026axp}. While the observed events have been made public, the signal and background counts entering that likelihood have not, so the unbinned likelihood cannot be reconstructed from the information provided by the Collaboration. We therefore follow the methodology introduced in Ref.~\cite{Oliveira:2026jtn} and construct a binned likelihood from the public projection of the data shown in Fig.~5 of Ref.~\cite{LZ:2026axp}. In this projection, the events are divided into three slices in $S1_c$ ($S1_c<250$, $250$--$500$ and $>500$~phd), labeled by $k=1,2,3$. Each slice is further divided into 32 bins, labeled by $j$, of width $0.5$ in  $x \equiv (\log_{10}S2_c-\mu_{\rm NR}) /{\sigma_{\rm NR}}\,$ space, covering $-8\le x<8$, where $\mu_{\rm NR}$ and $\sigma_{\rm NR}$ are the median and width of the nuclear recoil (NR) band. Figure~5 of Ref.~\cite{LZ:2026axp} provides the observed counts $n_{kj}$, the background expected after the LZ fit, $b_{kj}$, and the shape of a reference NR signal. Since data, background and signal share the same binning in $x$, the explicit form of $\mu_{\rm NR}$ and $\sigma_{\rm NR}$ is not required  as discussed later in this section.

\textbf{Recoil-energy slices:}
The slices are defined in the observable $S1_c$, whereas the signal is predicted as a function of the nuclear recoil energy $T_\mathcal{N}$. Following Ref.~\cite{Oliveira:2026jtn}, we map the slice boundaries onto recoil energy using the constant-energy contours of Fig.~4 of Ref.~\cite{LZ:2026axp}. The NR median crosses the boundaries $S1_c=250$ and $500$~phd at $T_\mathcal{N}=128.7$ and $232.3$~keV, respectively, and the upper edge of the region of interest ($S1_c=600$~phd) corresponds to $T_\mathcal{N}=271.7$~keV. Together with the lower analysis threshold of $5.4$~keV, this defines the energy intervals
\begin{equation}
  \qquad
  T_\mathcal{N}^{(k)}\in\{5.4,\;128.7,\;232.3,\;271.7\}~\mathrm{keV},
  \label{eq:slices}
\end{equation}
which are associated with the slices $k=1,2,3$. In this approach a recoil of energy $T_\mathcal{N}$ is assigned entirely to the slice that contains the NR median at that energy. Therefore,  fluctuations in $S1_c$ that move events across slice boundaries are not accounted for which is an unavoidable limitation of our analysis.

\textbf{Expected signal per bin:}
Given the differential rate of events, $dR/dT_\mathcal{N}$, of Eq.~\eqref{Eq.DM_Nuclear_Scattering}, the expected number of signal events in slice $k$ is
\begin{equation}
  N_k \;=\; \int_{T_\mathcal{N}^{(k)}}^{T_\mathcal{N}^{(k+1)}}
  \d T_\mathcal{N}\;\varepsilon(T_\mathcal{N})\,\frac{\d R}{\d T_\mathcal{N}}\,,
  \label{eq:Nk}
\end{equation}
where $\varepsilon(T_\mathcal{N})$ is the NR detection efficiency, taken from Ref.~\cite{LZ:2026axp}. The differential rate includes the contributions of all naturally occurring xenon isotopes, weighted by their abundances. 
The expected signal in bin $j$ of slice $k$ is then obtained by distributing $N_k$ over the 32 bins in $x$ space,
\begin{equation}
  R_{kj} \;=\; N_k\,P_{kj}\,,
  \qquad
  \sum_{j=1}^{32}P_{kj}=1\,,
  \label{eq:Rkj}
\end{equation}
where $P_{kj}$ is the probability that an NR signal event in slice $k$ falls into the $j$-th bin in $x$ space.
Following Ref.~\cite{Oliveira:2026jtn}, we take $P_{kj}$ from the reference NR signal $\mathcal{L}_{10}^{s}$ shown in Fig.~5 of Ref.~\cite{LZ:2026axp}, normalized to unity in each slice as in Eq.~\eqref{eq:Rkj}.
The normalization removes the overall rate of the reference model, so that only its shape in $x$ space is retained and the entire model dependence of the signal enters through $N_k$. In this way, the dependence on $\mu_{\rm NR}$ and $\sigma_{\rm NR}$ is implicitly incorporated into $P_{kj}$, without requiring explicit knowledge of their functional forms. The same $P_{kj}$ is adopted for all the DM interactions considered in this work. This is because $P_{kj}$ describes how the detector converts a nuclear recoil of a given energy into $S1_c$ and $S2_c$ signals, and is therefore independent of the underlying nature of the DM interaction.

\textbf{Likelihood:}
The expected number of events in bin $(k,j)$ is $\mu_{kj}(\theta)=R_{kj}(\theta)+b_{kj}$ with $\theta \equiv 
\{m_\chi,\delta,C_X, M_X\}$ being the set of unknown BSM free parameters, and the binned likelihood is defined by the product of Poisson probabilities
\begin{equation}
  \mathcal{L}(\theta) \;=\; \prod_{k=1}^{3}\prod_{j=1}^{32}
  \frac{\mu_{kj}^{\,n_{kj}}(\theta)}{n_{kj}!}\,e^{-\mu_{kj}(\theta)}\,.
  \label{eq:likelihood}
\end{equation}
Given the limited information available, for the background $b_{kj}$ we adopt the post-fit expectation provided by the LZ Collaboration in Fig.~5 of Ref.~\cite{LZ:2026axp}, which is held fixed in our analysis. 
The pre-fit and post-fit background expectations differ only marginally and, since the expected background in the vicinity of the observed event is negligible, we expect this approximation to have little impact on our results.

\textbf{Test statistic and confidence regions:}
For a fixed DM model, the signal hypothesis is fully specified by the total number of expected signal events, $s(\theta)=\sum_{k,j}R_{kj}(\theta)$. We define the likelihood-ratio test statistic
\begin{equation}
  t(\theta) \;=\; -2\ln\frac{\mathcal{L}(\theta)}{\mathcal{L}( \hat \theta)}\,,
  \label{eq:teststat}
\end{equation}
where $\hat\theta$ maximizes the likelihood over the scanned parameters $\theta$ within the physical region $s(\hat \theta) \geq 0$, the background-only hypothesis $s(\theta)=0$ included. Since the counts in most bins are small and the signal has a physical boundary at $s(\theta)=0$, the test statistic $t$ deviates from the asymptotic distribution expected from Wilks' theorem~\cite{Wilks:1938dza}. We therefore construct confidence regions with the unified approach of Feldman and Cousins~\cite{Feldman:1997qc}, in which the distribution of $t$ is determined by Monte Carlo pseudo-experiments. For each tested value of $s(\theta)$ we generate $6000$ pseudo-data sets by drawing the counts in every bin independently from a Poisson distribution with mean $\mu_{kj}(\theta)$. For each pseudo-data set we compute $t(\theta)$ with Eq.~\eqref{eq:teststat}, replacing $n_{kj}$ by the pseudo-counts and finding its own individual best fit $s(\hat \theta)$. This yields the distribution of $t(\theta)$ under the hypothesis $s(\theta)$ and the critical value $t_{\rm crit}(\theta)$ is defined as the $90\%$ quantile of this distribution. The value of $s(\theta)$ is accepted if the test statistic $t_{\rm obs}(\theta)$  (evaluated with the LZ observed counts  $n_{kj}$),  satisfies
\begin{equation}
  t_{\rm obs}(\theta)\;\leq\;t_{\rm crit}(\theta)\,,
  \label{eq:FC}
\end{equation}
and it is excluded otherwise. The accepted values define the allowed region at $90\%$ confidence level (CL), while values with $t_{\rm obs}(\theta)>t_{\rm crit}(\theta)$ form the excluded region. By construction, this procedure is more general and has the correct coverage, i.e., it switches automatically between an upper limit and a two-sided interval depending on the data.

 We fix one of the free model parameters (such as DM mass or the mass splitting), and at each fixed value we apply the Feldman-Cousins test to a grid of couplings. Finally, to assess whether the data contain an excess compatible with a given signal, we compute the local significance $\mathcal{Z}$, which quantifies the preference of the data for a signal over the background-only hypothesis, $s(\theta)=0$, according to 
\begin{equation}
  \mathcal{Z} \;=\; \sqrt{t_0}\,,
  \qquad
  t_0 \;\equiv\; t(\theta=0) \;=\; -2\ln\frac{\mathcal{L}(0)}{\mathcal{L}(\hat \theta)}\,,
  \label{eq:Z}
\end{equation}
where $s(\hat \theta)\geq 0$ is the best-fit number of signal events for the observed data.

\begin{figure}[!ht]
  \centering
  \includegraphics[width=0.6\textwidth]{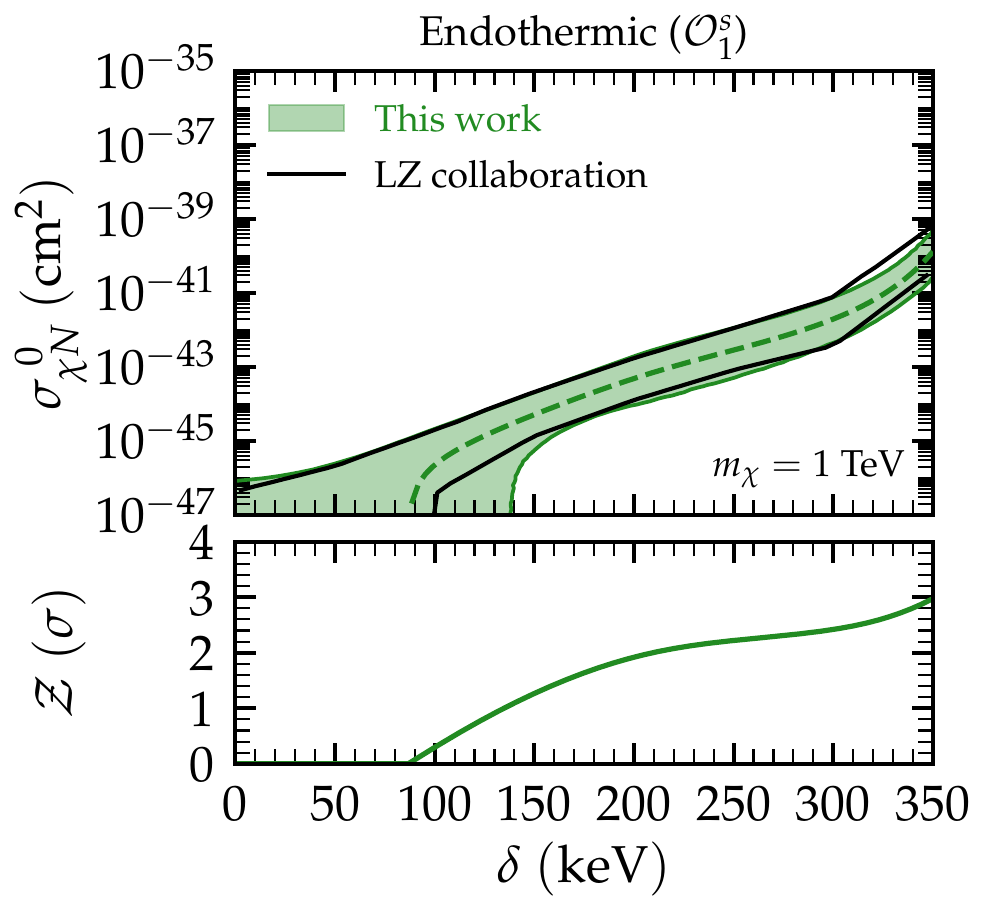}
  \caption{Validation of our analysis for endothermic scattering through the isoscalar operator $\mathcal{O}_1^s$ at $m_\chi=1$~TeV. Upper panel: $90\%$ CL allowed region (shaded) and best fit (dashed) of the reference cross section $\sigma^0_{\chi N}$ of Eq.~\eqref{eq:sigma0}, compared with the region obtained by the LZ Collaboration (black lines)~\cite{LZ:2026axp}. Lower panel:  the corresponding local significance $\mathcal{Z}$ as  function of $\delta$.}
  \label{fig:validation}
\end{figure}

\textbf{Validation against the LZ analysis:}
As a validation of our statistical inference procedure, we reproduce the LZ result for endothermic scattering through the isoscalar operator $\mathcal{O}_1^s$, shown in Fig.~S7 and Table~S8 of Ref.~\cite{LZ:2026axp}. In our framework this operator is generated by the vector mediator with universal quark couplings, which couples equally to protons and neutrons with the contact coupling $c_N=\textsl{g}^V_\chi\,\textsl{g}^V_N/M_V^2=\sum_q \textsl{g}^V_\chi\,\textsl{g}^V_q\,F_1^{q,N}(0)/M_V^2=3\,C_V^2$ for $N=p,n$. Following the convention of the Collaboration, we express the signal in terms of the reference DM-nucleon cross section
\begin{equation}
  \sigma^0_{\chi N} \;=\; \frac{\mu_{\chi N}^2\,c_N^2}{\pi} \;=\; \frac{9\,\mu_{\chi N}^2\,C_V^4}{\pi}\,,
  \label{eq:sigma0}
\end{equation}
where $\mu_{\chi N}$ is the DM-nucleon reduced mass. We perform the scan over $\delta$ at $m_\chi=1$~TeV, directly on a logarithmic grid in $\sigma^0_{\chi N}$, and compare our result with the $90\%$ CL region reported by LZ  in Fig.~\ref{fig:validation}. The two regions agree reasonably well,\footnote{Note, that by performing a simplistic $\chi^2$ analysis based on the Wilks' theorem, it would lead to a rather poor agreement with the LZ reported constraints. For instance, for the case of $\mathcal{O}_1^s$ operator this would lead to an artificially larger   preferred region.} whereas partial deviations are due to existing limitations of our analysis, summarized below. The upper boundaries coincide within a factor of order unity over the whole range $0\leq\delta\leq 350$~keV, and both regions show the same steep rise of the cross section with $\delta$, which reflects the kinematic depletion of the signal discussed in Sec.~\ref{subsec:rate}. Both analyses find no preference for a signal at small splittings. Our local significance vanishes for $\delta\lesssim 87$~keV, while LZ reports  $\mathcal{Z}=0.8$ for $\delta = 100$~keV and $\mathcal{Z}=0$ for $\delta\leq 50$~keV  in Table~S8 of Ref.~\cite{LZ:2026axp}. At larger splittings our significance follows the same trend as that of the Collaboration but is systematically lower by $0.3$--$0.5\sigma$. 
Correspondingly, the lower edge of our allowed region, i.e.\ the exclusion of the background-only hypothesis, sets in at $\delta\simeq 140$~keV rather than at $\delta\simeq 100$~keV. This discrepancy can be attributed to two main factors, previously identified in Ref.~\cite{Oliveira:2026jtn}. First, the LZ Collaboration uses the full unbinned likelihood in the $(S1_c,\log_{10}S2_c)$ plane, including the signal and background densities and their nuisance parameters, whereas our binned projection retains only the position of the event in one of 96 bins and maps the $S1_c$ slices onto recoil energy along the NR median. Second, the $P_{kj}$ conversion probability is extracted from the $\mathcal{L}_{10}^s$ spectrum of LZ, and hence our event reconstruction  becomes less accurate as we approach the elastic limit $\delta=0$ .

\FloatBarrier
\section{Results}
\label{sec:results}

In this section we present the $90\%$ CL regions obtained with the Feldman-Cousins (FC) construction of Sec.~\ref{sec:analysis} for each interaction channel $X=S,V,A,P$. For elastic scattering the regions are shown in the $(m_\chi,C_X)$ plane. For inelastic scattering we perform two complementary raster scans: over the mass splitting $\delta$ at fixed benchmark values of $m_\chi$, yielding regions in the $(\delta,C_X)$ plane, and over $m_\chi$ at fixed values of $\delta$, yielding regions in the $(m_\chi,C_X)$ plane.
Wherever the data favor a nonzero DM signal, we also translate the best-fit effective coupling into the coupling $\textsl{g}=\sqrt{\textsl{g}^X_\chi \textsl{g}^X_q}$ of the underlying mediator, shown as a function of the mediator mass $M_X$ in the $(m_\chi,M_X)$ plane for elastic scattering ($X=P,A$) and in the $(\delta,M_X)$ and $(m_\chi,M_X)$ planes for inelastic scattering.
In the absence of a preference for a signal ($\mathcal{Z}=0$) the Feldman-Cousins intervals reduce to upper limits on the coupling, and we present the excluded region, $t_{\rm obs}>t_{\rm crit}$. 
Conversely, when the data favor a nonzero signal ($\mathcal{Z}>0$), we present the allowed region, $t_{\rm obs}\leq t_{\rm crit}$, together with the local significance $\mathcal{Z}$ as a function of the scanned parameter. The confidence interval still corresponds to an upper limit on the coupling as long as it includes the background-only hypothesis, and becomes two-sided only when the latter is excluded at $90\%$ CL.

\begin{figure*}[t]
  \centering
  \includegraphics[width=0.49\textwidth]{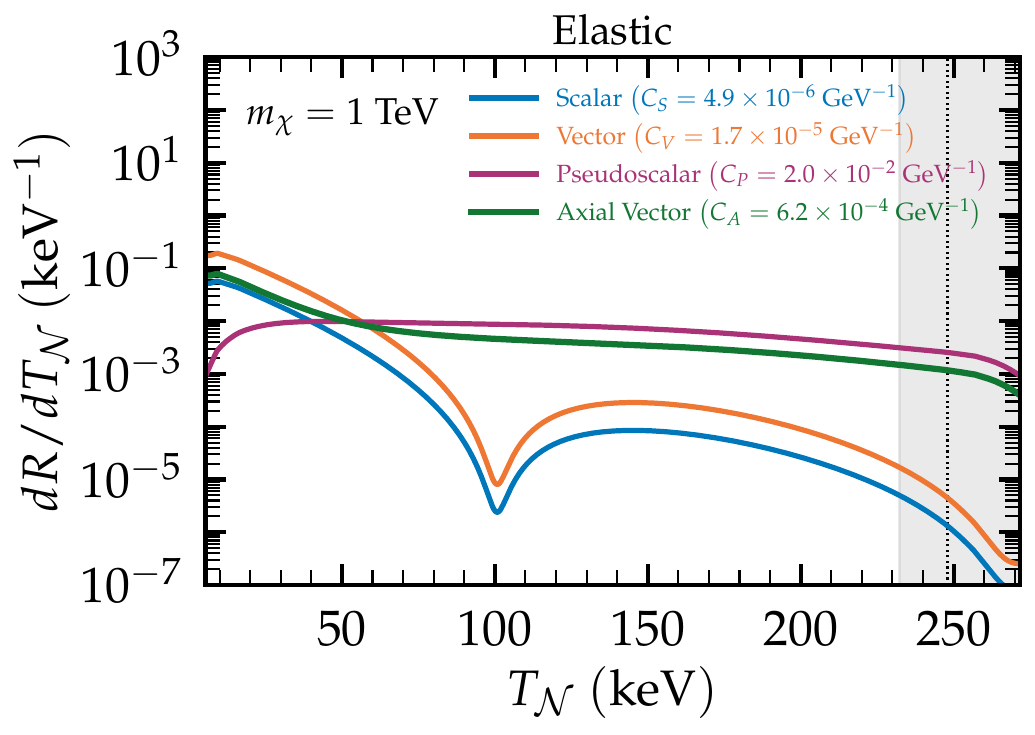}
  \includegraphics[width=0.49\textwidth]{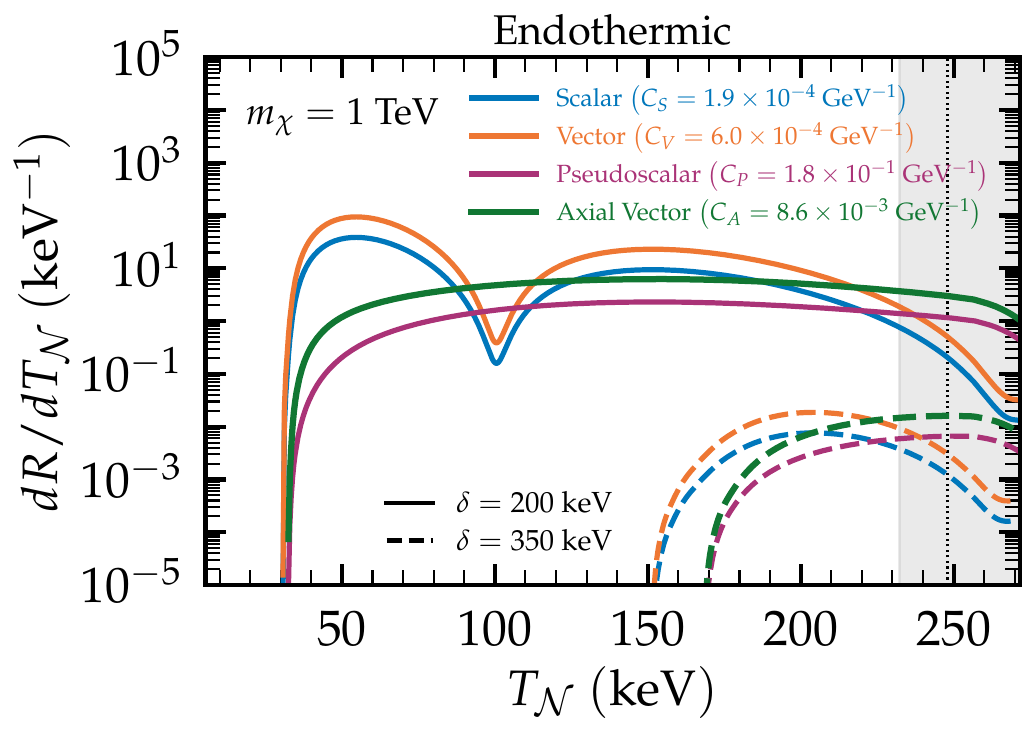}
  \caption{Differential event rate in LZ for $m_\chi=1$~TeV and the four BSM interactions $X=S,V,A,P$, for elastic (left) and endothermic (right) scattering, including the NR detection efficiency. The effective couplings are given in the legends. In the left panel they lie close to the $90\%$ CL exclusion edge (scalar and vector) or the best fit (pseudoscalar and axial-vector). In the right panel they lie close to the best fit at $\delta=350$~keV (dashed) and are kept the same for $\delta=200$~keV (solid). The grey band marks the highest $S1_c$ slice, $232.3\leq T_\mathcal{N}\leq 271.7$~keV, and the dotted line marks LZ230616 at $248$~keV.}
  \label{fig:spectra}
\end{figure*}

Before presenting the confidence regions, we compare the recoil spectra of the four BSM interactions $X=S,V,A,P$. Figure~\ref{fig:spectra} illustrates the differential rate in the LZ region of interest for $m_\chi=1$~TeV, for elastic (left) and endothermic (right) scattering. For the elastic case, the chosen scalar and vector couplings lie close to the edge of the $90\%$ CL exclusion region, while for the pseudoscalar and axial-vector cases the chosen couplings are close to their best fit values. The scalar and vector spectra are largest at threshold and show a dip near $100$~keV due to the first minimum of the spin-independent nuclear form factor. As a result, only about $\sim10^{-5}$ of their events fall into the highest $S1_c$ slice, which contains LZ230616. On the other hand, the pseudoscalar and axial-vector spectra are much flatter (see Sec.~\ref{subsec:xsec}). For endothermic scattering, the selected couplings are close to the best fit values at $\delta=350$~keV, and the same couplings are used for $\delta=200$~keV. As can be seen, the latter spectra exhibit a lower kinematic cutoff at $T^-_\mathcal{N}(v_\mathrm{max})$, corresponding to approximately $30$~keV for $\delta=200$~keV and $150$~keV for $\delta=350$~keV, as discussed in Sec.~\ref{subsec:rate}.

\subsection{Elastic scattering}
\label{sec:results_elastic}

The scalar and vector interactions lead to qualitatively different signals from the pseudoscalar and axial-vector ones, and we therefore discuss them separately. Both interactions are spin-independent, coherently enhanced  and independent of the momentum transfer. Therefore, their recoil spectra are exponentially falling as dictated by the velocity integral and further suppressed by the nuclear form factor, hence they are largest at threshold. Moreover, the recoil energy of the LZ event, lies beyond the first minimum of the xenon charge nuclear form factor near $T_\mathcal{N}\simeq 100$~keV. The rate in this region is therefore strongly suppressed relative to the low-energy part of the spectrum. Thus, any coupling large enough to produce an event at $T_\mathcal{N}\simeq 250$~keV would produce a large excess at lower recoil energies, which has not been observed by LZ. Accordingly, the best fit is consistent with the background-only hypothesis ($\mathcal{Z}=0$) for all values of $m_\chi$, and hence elastic scattering through scalar or vector mediators is excluded as an explanation of the LZ event.

\begin{figure}[ht!]
  \centering
  \includegraphics[width=0.48\textwidth]{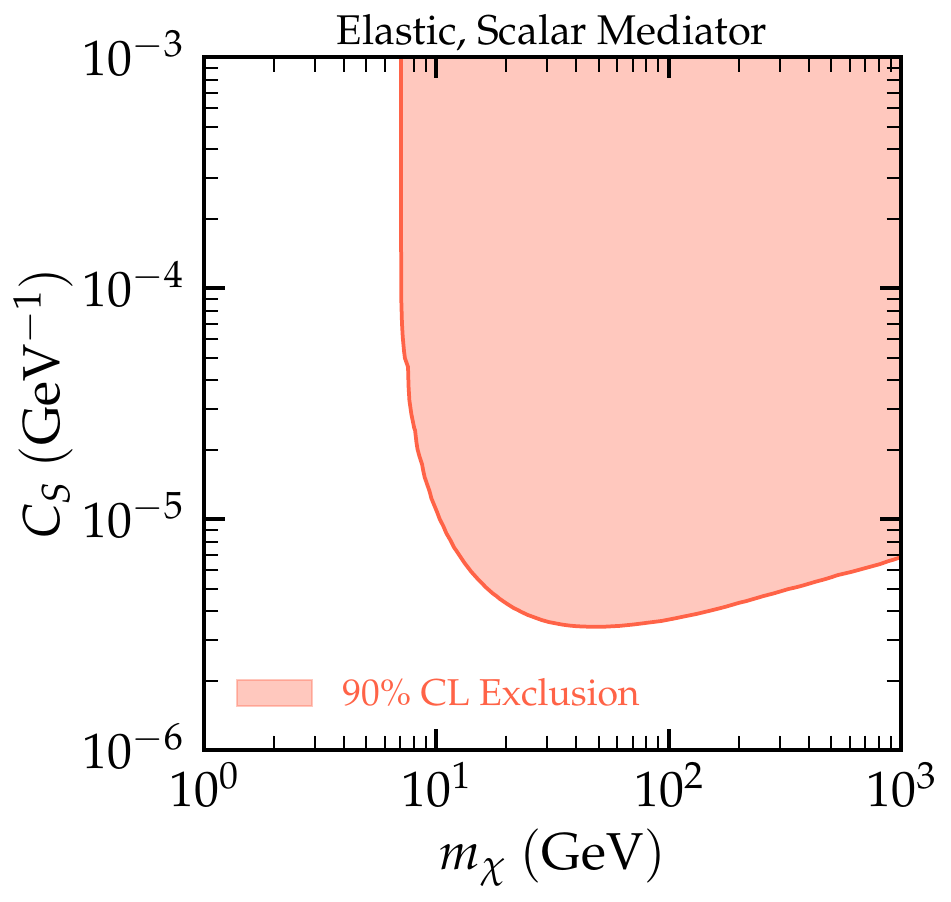}\hfill
  \includegraphics[width=0.48\textwidth]{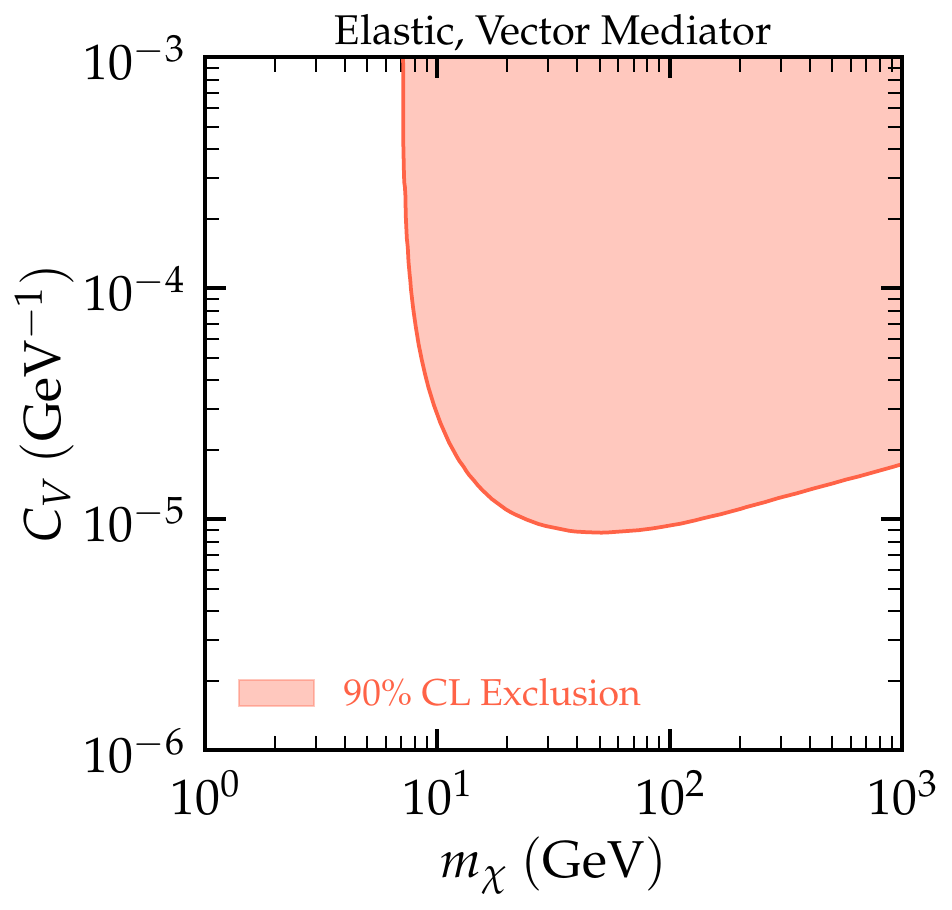}
  \caption{$90\%$ CL exclusion regions (shaded) in the $(m_\chi,C_X)$ plane, obtained with the Feldman-Cousins construction for elastic DM-nucleus scattering mediated by a scalar (left) and a vector (right) particle. In both cases the best fit is background-only ($\mathcal{Z}=0$) for all $m_\chi$.}
  \label{fig:elastic_SV}
\end{figure}

Figure~\ref{fig:elastic_SV} shows the resulting $90\%$ CL exclusion regions in the $(m_\chi,C_S)$ and $(m_\chi,C_V)$ planes obtained with the FC construction. Below $m_\chi\simeq 7$~GeV, the maximum recoil energy allowed by the largest WIMP speed in the laboratory frame, $v_{\rm max}$, falls below the $5.4$~keV analysis threshold, and the data yield no constraint on the couplings. The limits are the most stringent for $m_\chi\simeq 40$--$50$~GeV, where they reach $C_S\simeq 3.5\times10^{-6}~\mathrm{GeV}^{-1}$ and $C_V\simeq 9\times10^{-6}~\mathrm{GeV}^{-1}$. In the heavy DM limit, one has $\mu_{\chi\mathcal{N}} \simeq m_\mathcal{N}$, and as a result, the lower integration limit $v_{\rm min}$ becomes independent of $m_\chi$, rendering the velocity integral in Eq.~\eqref{Eq.DM_Nuclear_Scattering} independent of $m_\chi$ as well. Consequently, the rate scales as $C_X^4/m_\chi$ and the bound weakens approximately as $C_X\propto m_\chi^{1/4}$.

The pseudoscalar cross section given in Eq.~\eqref{eq:xsec_P} vanishes at zero momentum transfer. The nucleon vertex $\bar N i\gamma_5 N$ couples the upper and lower components of the nucleon spinor and reduces in the non-relativistic limit to $\boldsymbol{\sigma}_N\cdot\mathbf{q}$. Together with the analogous suppression at the DM vertex, the cross section acquires the factor
\begin{equation*}
\label{eq:PS_qdep}
\frac{q^4}{\big(q^2+M_P^2\big)^2} \;\xrightarrow{\;M_P\,\gg\,q\;}\; \frac{q^4}{M_P^4} = \frac{4\,m_\mathcal{N}^2\,T_\mathcal{N}^2}{M_P^4}\,,
\end{equation*}
and therefore  for a heavy mediator the pseudoscalar cross section  grows as $T_\mathcal{N}^2$. Between the analysis threshold, $5.4$~keV, and the recoil energy of the observed event, $248$~keV, this factor increases by $(248/5.4)^2\simeq 2\times10^3$,  compensating the steep fall of the halo integral and of the nuclear response with increasing recoil energy, and shifting the spectrum toward high recoil energies  where the background is small.

\begin{figure*}[t]
  \centering
    \includegraphics[width=0.49\textwidth]{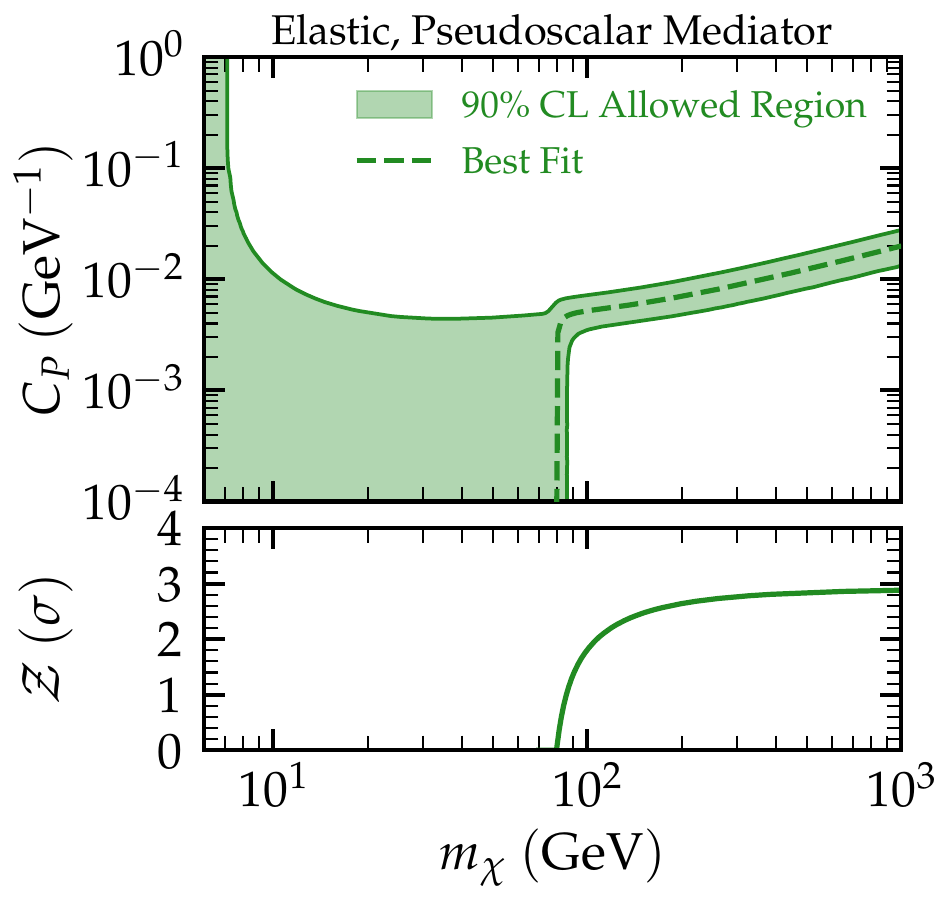}
  \includegraphics[width=0.49\textwidth]{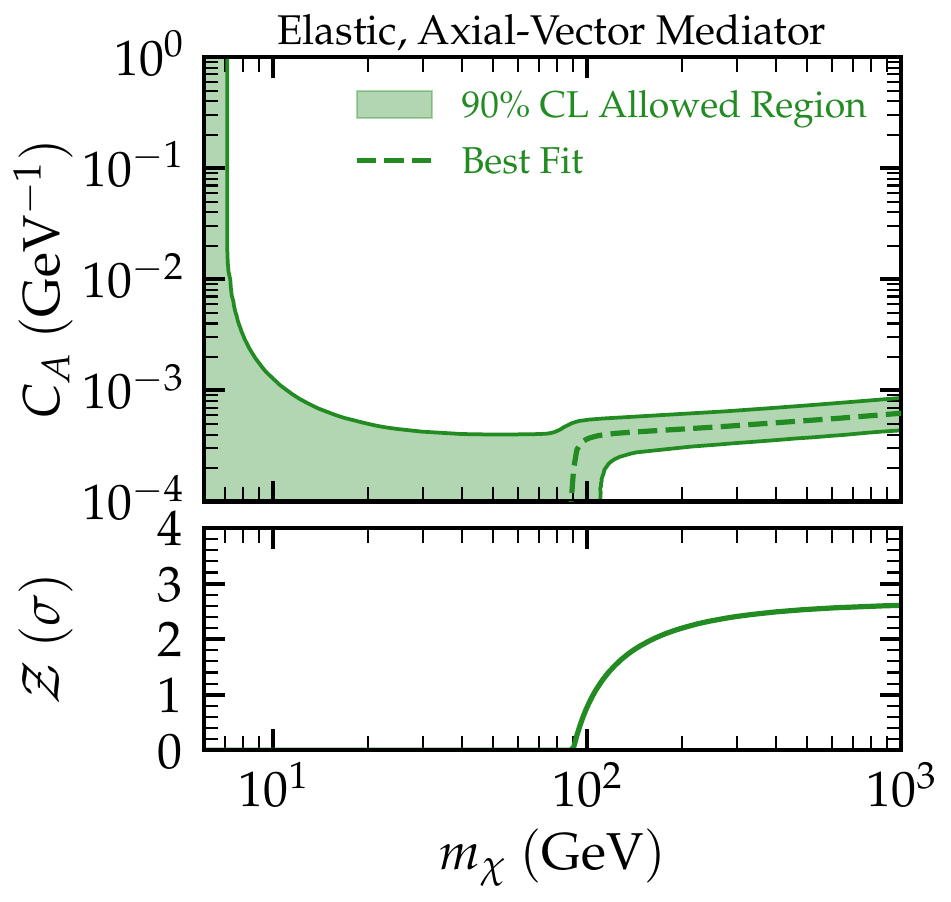}
  \caption{Elastic DM-nucleus scattering mediated by a heavy pseudoscalar (left) and axial-vector (right) mediators. Upper frames: $90\%$ CL allowed regions (shaded) and best-fit couplings (dashed) in terms of the effective couplings $C_P$ and $C_A$. Lower frames: local significance $\mathcal{Z}$ as a function of $m_\chi$.}
  \label{fig:elastic_PA}
\end{figure*}

\begin{figure*}[h]
  \centering
    \includegraphics[width=0.49\textwidth]{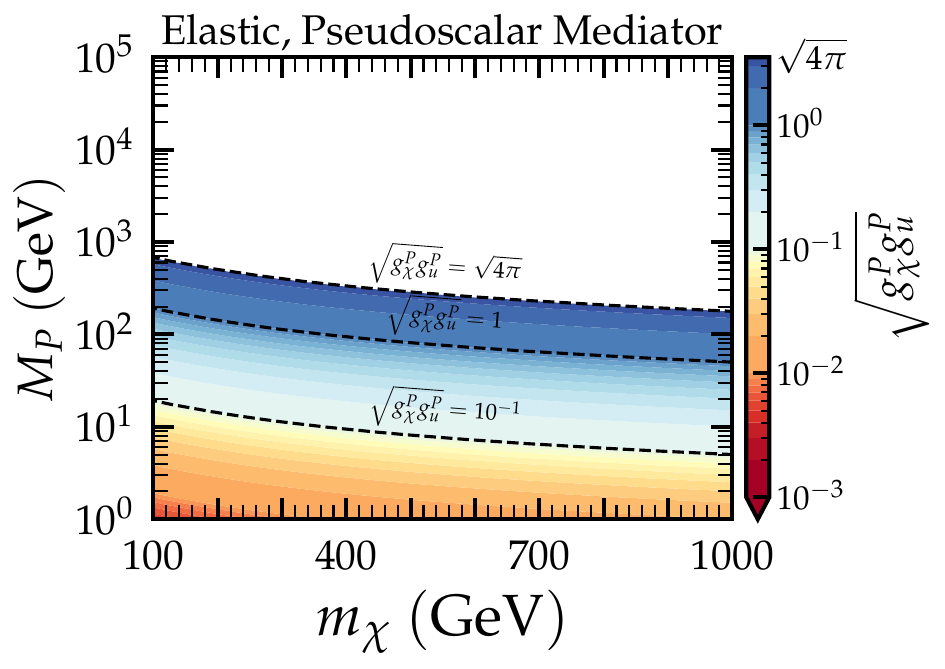}
  \includegraphics[width=0.49\textwidth]{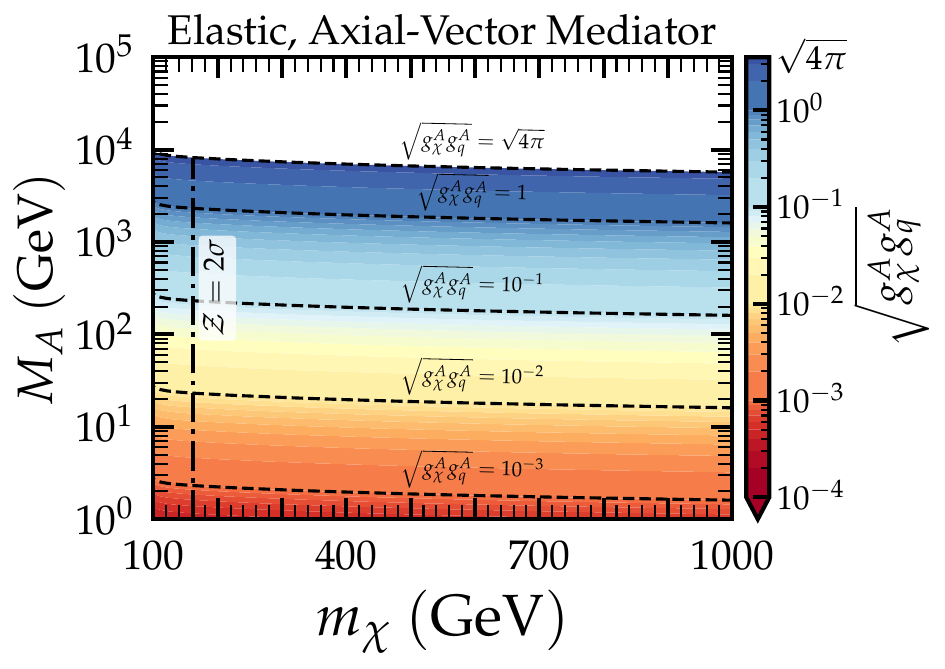}
  \caption{Best-fit coupling $\textsl{g}$ (color gradient) in the $(m_\chi,M_X)$ plane for elastic DM-nucleus scattering mediated by a heavy pseudoscalar, $\textsl{g}=\sqrt{\textsl{g}^P_\chi \textsl{g}^P_u}$ (left), and a heavy axial-vector, $\textsl{g}=\sqrt{\textsl{g}^A_\chi \textsl{g}^A_q}$ (right), shown up to the perturbative limit $\textsl{g}=\sqrt{4\pi}$. The couplings correspond to the best-fit effective couplings $C_X=\textsl{g}/M_X$ shown in Fig.~\ref{fig:elastic_PA}. The local significance $\mathcal{Z}$ gradually grows with $m_\chi$, reaching $\mathcal{Z} \simeq 2.9\sigma$ ($2.6\sigma$) at $m_\chi = 1$~TeV for the pseudoscalar (axial-vector) mediator. For the axial-vector, the dash dotted vertical line marks the value of $m_\chi$ at which $\mathcal{Z}$ reaches $2\sigma$.}
  \label{fig:elastic_BF_Contour}
\end{figure*}

The left panel of Fig.~\ref{fig:elastic_PA} depicts the resulting $90\%$ CL  region in the $(m_\chi,C_P)$ plane together with the best-fit coupling  in the upper frame, and the local significance $\mathcal{Z}$ in the lower frame. For $m_\chi\lesssim 70$~GeV, the maximum recoil energy allowed by $v_{\rm max}$ lies below the lower edge of the highest $S1_c$ slice, $T_\mathcal{N}=232.3$~keV, so this slice receives no signal.
Between $m_\chi\simeq 70$ and $80$~GeV, only WIMPs in the high-velocity tail of the velocity distribution can induce recoils in this slice, and the expected signal remains too small.
Consequently, for $m_\chi\lesssim 80$~GeV, the data show no preference for a nonzero DM signal ($\mathcal{Z}=0$) and the FC construction yields only an upper limit on $C_P$. Above this mass, the predicted spectrum extends to the energy of the LZ event and the data favor a non-zero signal. The allowed region then becomes a two-sided band around the best fit, which rises from $C_P\simeq 4.5\times10^{-3}~\mathrm{GeV}^{-1}$ at $m_\chi\simeq 85$~GeV. The local significance increases rapidly above threshold, reaching $\mathcal{Z}\simeq 2.6\sigma$ at $m_\chi=200$~GeV, and saturates at $\mathcal{Z}\simeq 2.9\sigma$ for $m_\chi\gtrsim 500$~GeV. In the heavy DM limit discussed above, the additional $1/m_\chi^2$ dependence of the pseudoscalar cross section leads to a rate scaling as $C_P^4/m_\chi^3$, with the best-fit coupling consequently growing approximately as $m_\chi^{3/4}$.
To translate the effective coupling into the parameters of the underlying model, the left panel of Fig.~\ref{fig:elastic_BF_Contour} shows the best-fit value of $\textsl{g}$, obtained from Eq.~\eqref{eq:CX} as $\textsl{g}=C_P^{\rm bf}(m_\chi)\times M_P$, in the $(m_\chi,M_P)$ plane, restricted to the perturbative region $\textsl{g}\leq\sqrt{4\pi}$. Notice that the perturbativity requirement bounds the mediator mass from above, e.g., $M_P\lesssim 640$~GeV at $m_\chi=100$~GeV and $M_P\lesssim 150$~GeV at $m_\chi=1$~TeV. We finally note  that in order to remain in the heavy mediator regime, we only consider $M_P\geq 1$~GeV.

The axial-vector interaction is momentum independent at leading order, $\bar N\gamma^i\gamma_5 N \simeq 2m_N\,\sigma^i_N$, and couples only to the spin of the unpaired neutron in $^{129}$Xe and $^{131}$Xe. Its recoil spectrum still falls with $T_\mathcal{N}$, but much more slowly than in the scalar and vector cases. The spin structure functions of xenon fall more slowly with momentum transfer than the charge nuclear form factor and have no minimum below the signal window. As a result, a signal producing an event at $T_\mathcal{N}\simeq 250$~keV is accompanied by only a moderate number of events at lower recoil energies, which remains compatible with the observed counts.

The right panel of Fig.~\ref{fig:elastic_PA} shows the corresponding allowed region in the $(m_\chi,C_A)$ plane together with the best-fit coupling (upper frame), and the local significance $\mathcal{Z}$ (lower frame). The results are qualitatively similar to those obtained for pseudoscalar interactions. Specifically, for $m_\chi\lesssim 90$~GeV the data show no preference for a DM signal ($\mathcal{Z}=0$), and the FC construction yields an upper limit on $C_A$. Above this mass the allowed region becomes a two-sided band around the best fit, $C_A\simeq(4.3$--$6.2)\times10^{-4}~\mathrm{GeV}^{-1}$ for $m_\chi$ between $150$~GeV and $1$~TeV. Unlike in the pseudoscalar case, the best-fit axial-vector coupling grows only as $m_\chi^{1/4}$ in the heavy DM limit, following the same scaling as for scalar and vector interactions. The local significance saturates at $\mathcal{Z}\simeq 2.6\sigma$ for $m_\chi\gtrsim 500$~GeV which is lower than in the pseudoscalar case. This is because the falling spectrum places a larger fraction of the signal in the low-energy slices where no excess is observed.
The right panel of Fig.~\ref{fig:elastic_BF_Contour} shows the best-fit value of $\textsl{g}=C_A^{\rm bf}(m_\chi) \times M_A$ in the $(m_\chi,M_A)$ plane, restricted to the perturbative region $\textsl{g}\leq\sqrt{4\pi}$. Owing to the absence of momentum suppression, the required effective coupling is about an order of magnitude smaller than for the pseudoscalar mediator, while perturbativity allows mediator masses up to $M_A\simeq 10$~TeV at $m_\chi=100$~GeV and $M_A\simeq 6$~TeV at $m_\chi=1$~TeV.

\FloatBarrier
\subsection{Endothermic scattering}
\label{sec:results_endo}
\subsubsection{BSM mediators}
\label{sec:results_endo_BSM}
For endothermic scattering the signal depends on $m_\chi$ and $\delta$, and we perform two raster scans. First, we fix $m_\chi=500$~GeV, $1$~TeV and $100$~TeV and scan over $\delta$. Second, we fix $\delta=300$, $350$ and $400$~keV and scan over $m_\chi$ between $100$~GeV and $100$~TeV. Given the similarities in their phenomenology, we discuss the scalar and vector mediator scenarios together: both are coherent, probe the same nuclear response $W_M$, and couple to protons and neutrons with nearly equal strength ($\textsl{g}^X_p\simeq\textsl{g}^X_n$). Their spectra therefore have the same shape, and the local significance as well as all kinematic boundaries coincide. Only the size of the best-fit coupling differs. Indeed, for universal quark couplings Eq.~\eqref{eq:CN} gives $\textsl{g}^V_N=3\,\textsl{g}^V_q$, while the scalar coupling is enhanced by the ratios $m_N/m_q$ which leads to $\textsl{g}^S_N\simeq 19.4\,\textsl{g}^S_q$. Identical vector and scalar rates are then achieved by requiring $C_V/C_S\simeq\sqrt{19.4/3}\simeq 2.5$.

\begin{figure*}[t]
  \centering
  \includegraphics[width=0.49\textwidth]{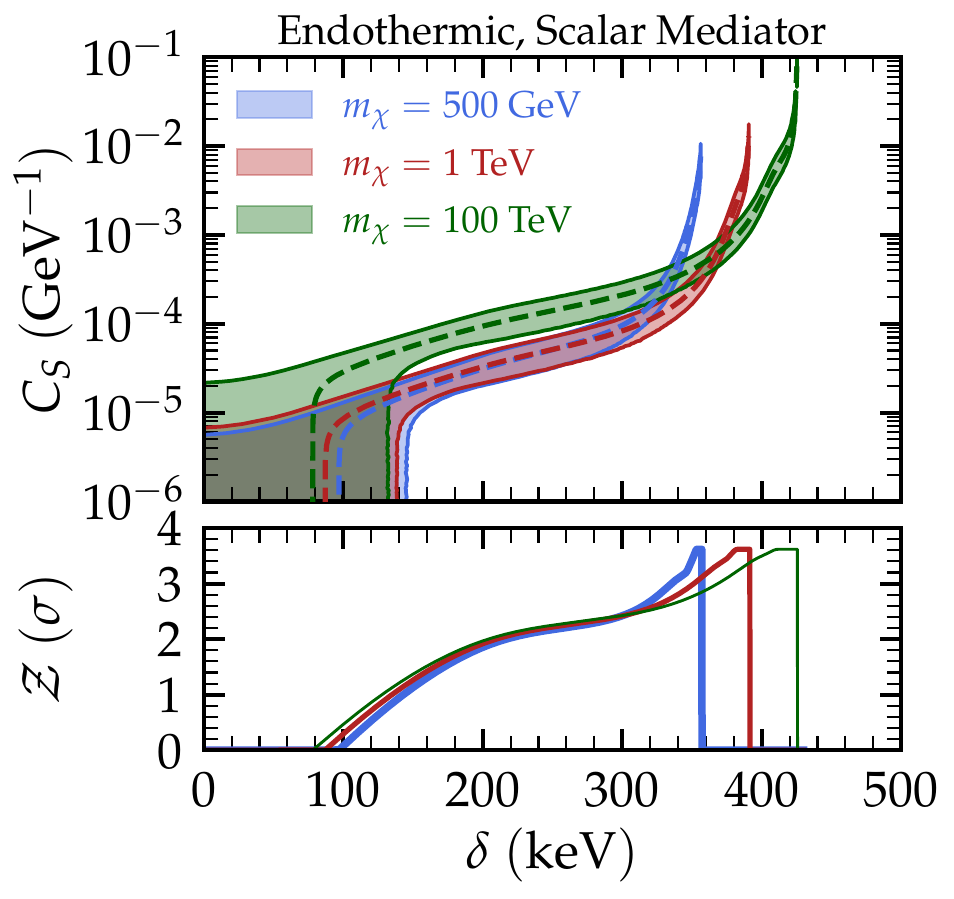}\hfill
  \includegraphics[width=0.49\textwidth]{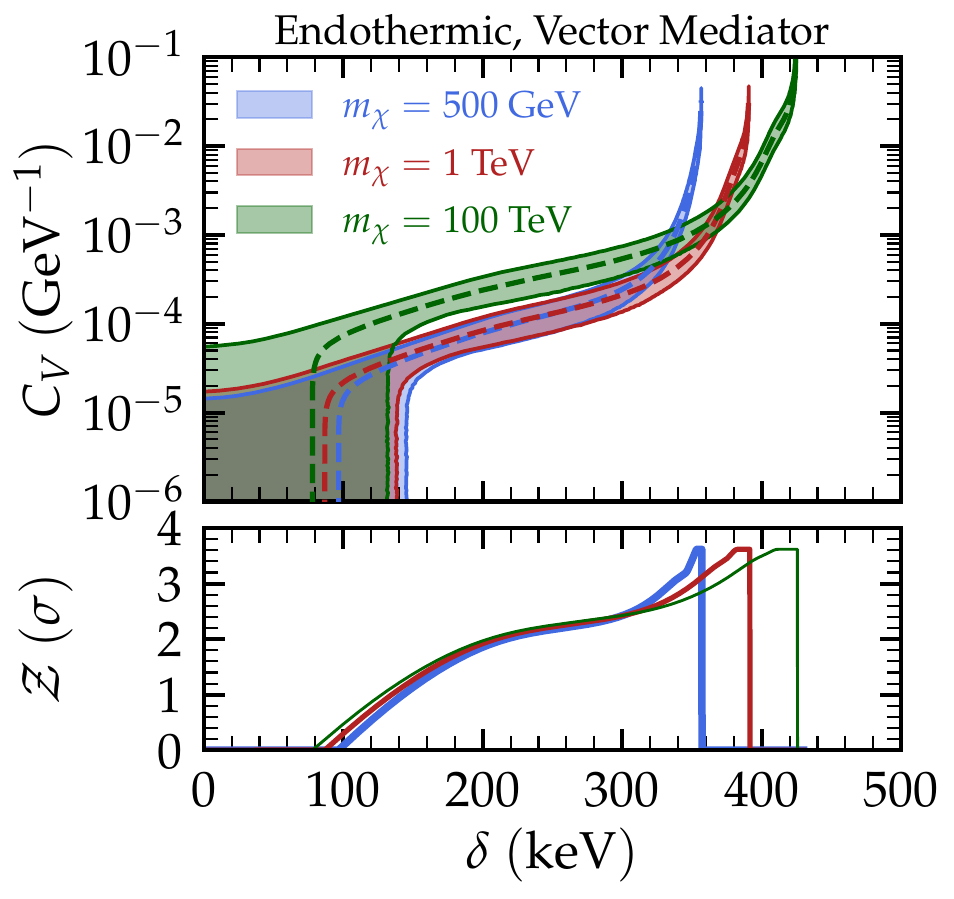}
  \caption{Endothermic DM-nucleus scattering mediated by a heavy scalar (left) and a heavy vector (right), as a function of the mass splitting $\delta$ for $m_\chi=500$~GeV, $1$~TeV and $100$~TeV. Upper frames: $90\%$ CL allowed regions (shaded) and best-fit couplings (dashed) in terms of the effective couplings $C_S$ and $C_V$. Lower frames: local significance $\mathcal{Z}$.}
  \label{fig:endo_delta}
\end{figure*}

Figure~\ref{fig:endo_delta} shows the $90\%$ CL regions in the $(\delta,C_{S,V})$ parameter space. For $\delta\lesssim 80$--$100$~keV, depending on $m_\chi$, the recoil spectra remain close to those of elastic scattering and peak at low recoil energies. Consequently, the best fit corresponds to the background-only hypothesis ($\mathcal{Z}=0$), and the FC construction yields only upper limits on the couplings.
For larger $\delta$ the spectrum moves to higher energies and the data favor a nonzero signal. Up to $\delta\simeq 135$--$145$~keV the background-only hypothesis lies still inside the $90\%$ CL region, while above this value the region becomes a two-sided band. The significance grows to $\mathcal{Z}\simeq 2.4\sigma$ at $\delta=300$~keV, where most of the signal still falls in the intermediate $S1_c$  slice ($k=2$). 
As the mass splitting approaches its kinematic upper limit, the entire signal is confined to the highest $S1_c$ slice ($k=3$), which contains the observed event, and the local significance reaches its maximum value of $\mathcal{Z}\simeq 3.6\sigma$ for all three benchmark masses.

As can be seen, the kinematically accessible range of mass splittings terminates at $\delta_{\rm up}\simeq 357$, $392$ and $426$~keV for $m_\chi=500$~GeV, $1$~TeV and $100$~TeV, respectively. Beyond these values, no signal is expected within the region of interest. Although the maximum mass splitting is set by the kinematic condition $\delta<\delta_{\rm max}$ discussed in Sec.~\ref{subsec:rate}, the finite recoil-energy window, $T_\mathcal{N}\leq T_\mathcal{N}^{\rm max}=271.7$~keV, can impose a more restrictive bound. For the benchmark masses considered here and $\delta$ close to the edge of the allowed range, $v_{\rm min}$ continuously decreases with increasing recoil energy, so only the largest recoils within the window, close to $T_\mathcal{N}^{\rm max}=271.7$~keV, remain kinematically accessible. The cutoff is  determined by the condition $v_{\rm min}(T_\mathcal{N}^{\rm max})=v_{\rm max}$,
\begin{equation}
  \delta_{\rm up} \;=\; v_{\rm max}\sqrt{2m_\mathcal{N}T_\mathcal{N}^{\rm max}}-\frac{m_\mathcal{N}T_\mathcal{N}^{\rm max}}{\mu_{\chi\mathcal{N}}}\;\leq\;\delta_{\rm max}\,,
  \label{eq:delta_up}
\end{equation}
evaluated for $^{136}$Xe, which has the largest reduced mass among the xenon isotopes. For $m_\chi=500$~GeV, the resulting cutoff nearly coincides with $\delta_{\rm max}$, whereas for $m_\chi=1$ and $100$~TeV the finite recoil-energy window reduces the maximum accessible mass splitting by $6$ and $22$~keV, respectively.

\begin{figure*}[t]
  \centering
  \includegraphics[width=0.49\textwidth]{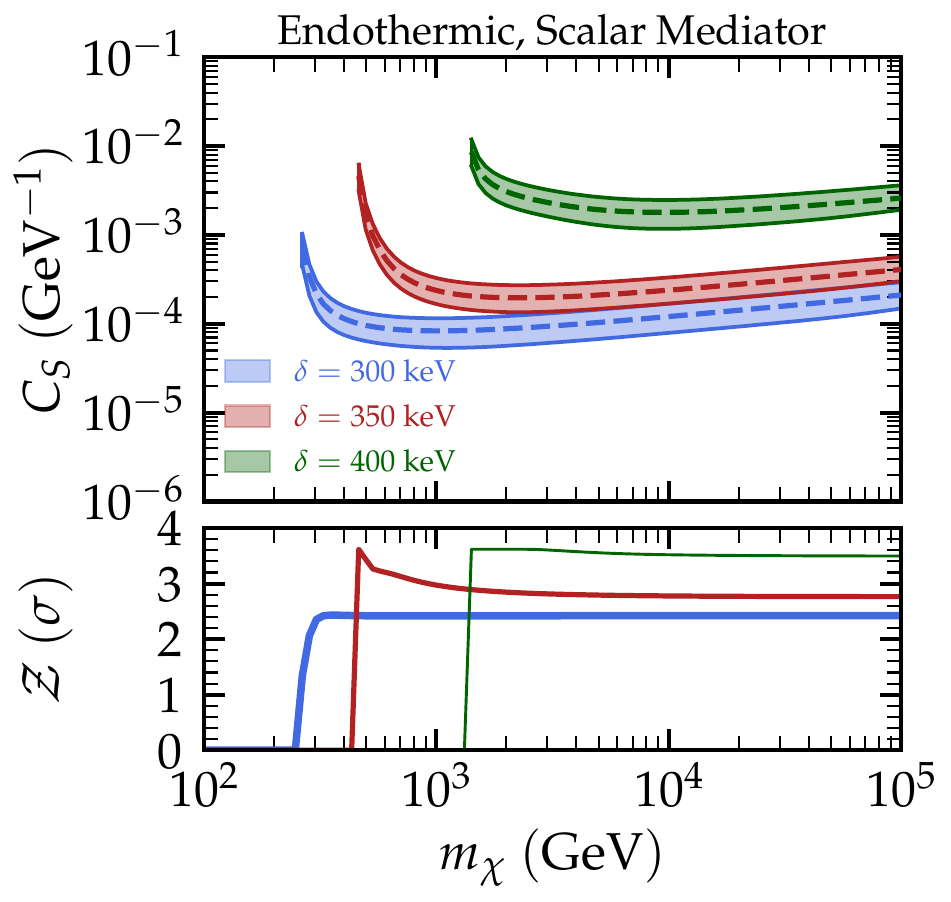}\hfill
  \includegraphics[width=0.49\textwidth]{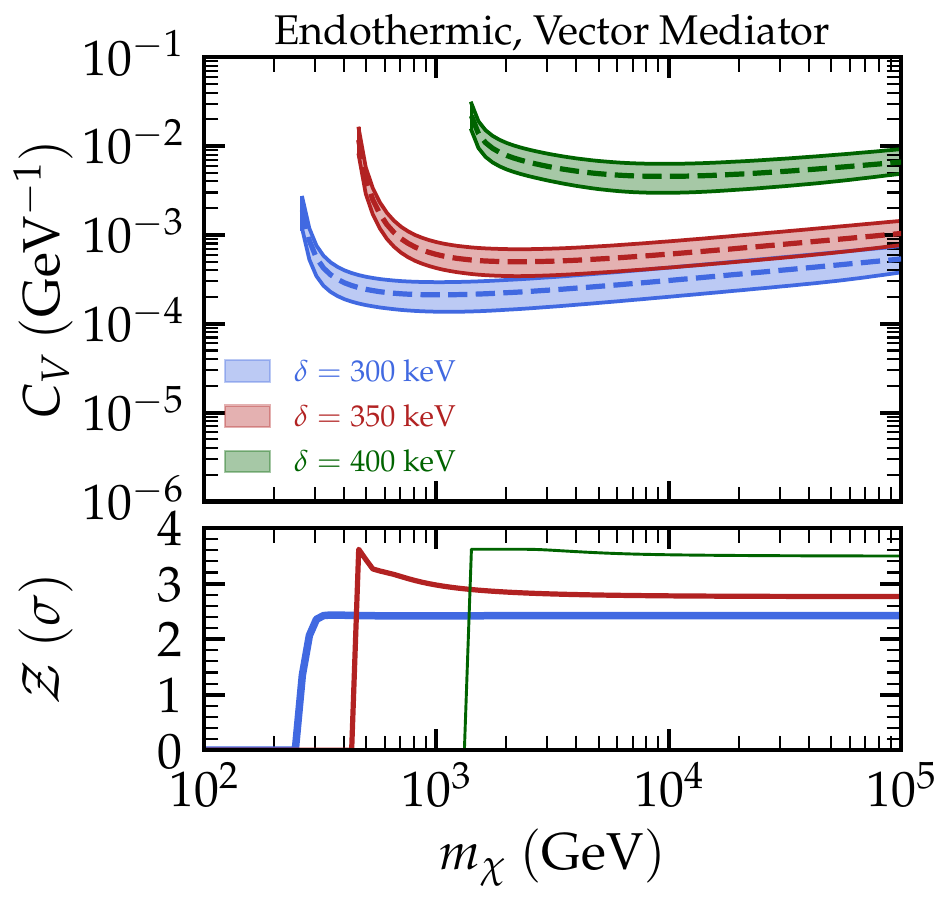}
  \caption{Same as Fig.~\ref{fig:endo_delta}, as a function of $m_\chi$ for fixed mass splittings $\delta=300$, $350$ and $400$~keV.}
  \label{fig:endo_mass}
\end{figure*}

Turning now to  the scan over $m_\chi$ shown in Fig.~\ref{fig:endo_mass}, the same condition gives a corresponding lower bound on the DM mass, $m_\chi\gtrsim 0.26$, $0.45$ and $1.3$~TeV for $\delta=300$, $350$ and $400$~keV, respectively. For $\delta=400$~keV the window raises this bound from $1.06$~TeV, given by $\delta<\delta_{\rm max}$, to $1.3$~TeV. Above these masses the background-only hypothesis is excluded at $90\%$ CL, and the allowed regions appear as closed bands. The best-fit coupling is largest near the threshold,  reaches a minimum at $m_\chi\simeq 1$, $2$ and $9$~TeV, and then grows slowly as $m_\chi^{1/4}$ (as in the elastic case). The local significance depends on how much of the signal falls in the highest $S1_c$ slice: it stays at $\mathcal{Z}\simeq 2.4\sigma$ for $\delta=300$~keV, while for $\delta=350$~keV it reaches $3.6\sigma$ just above the threshold and settles at $2.8\sigma$ for heavier DM, and finally for $\delta=400$~keV it stays at $3.5$--$3.6\sigma$.

\begin{figure*}[t]
  \centering
  \includegraphics[width=\textwidth]{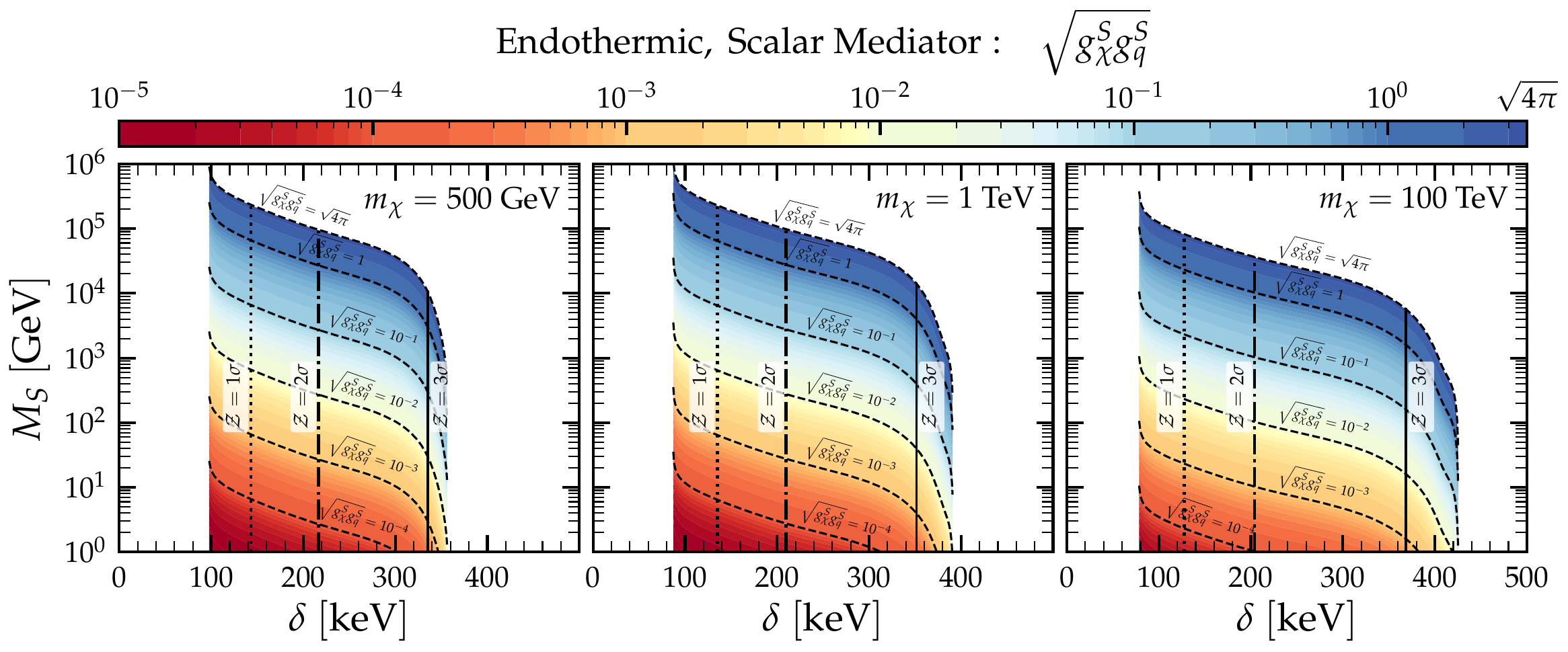}\\[6pt]
  \includegraphics[width=\textwidth]{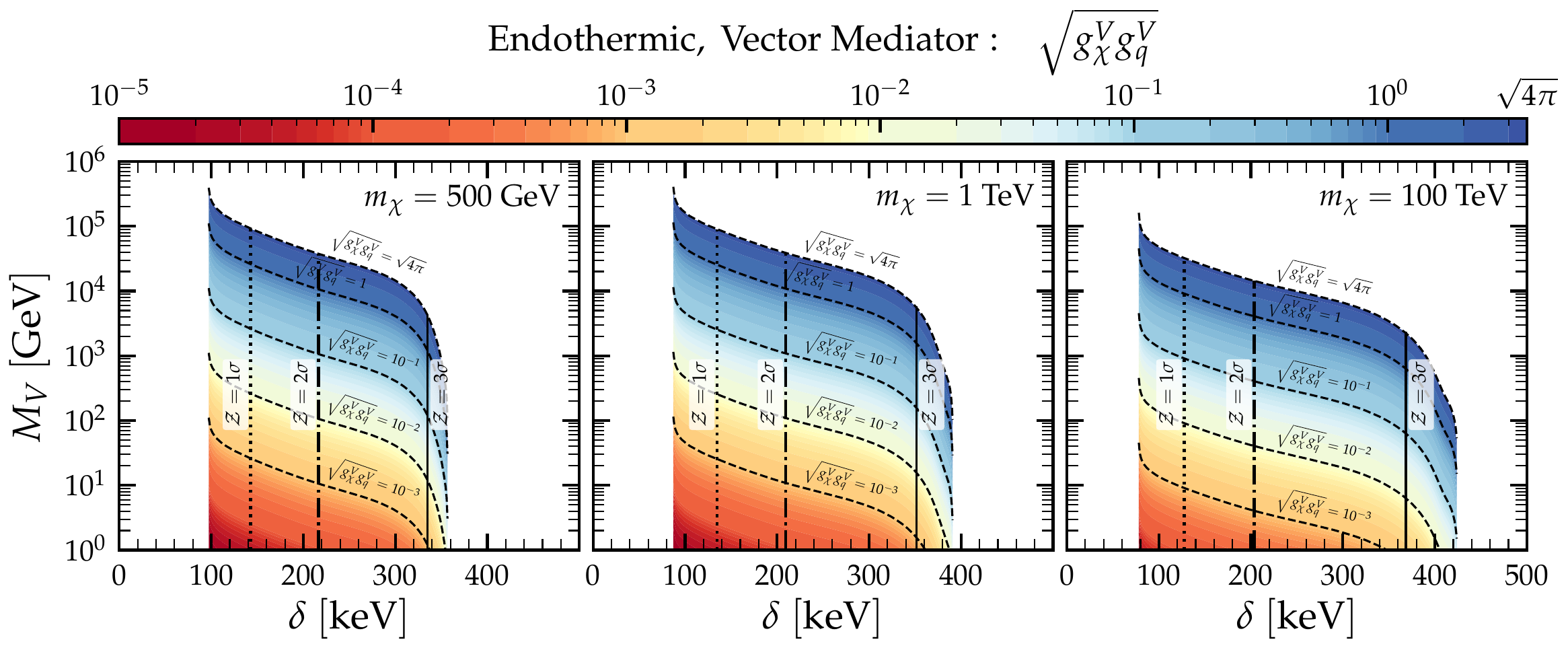}
  \caption{Best-fit coupling $\textsl{g}=\sqrt{\textsl{g}^X_\chi \textsl{g}^X_q}$ (color gradient) in the $(\delta,M_X)$ plane for endothermic scattering via a heavy scalar (upper row) and a heavy vector (lower row), for $m_\chi=500$~GeV, $1$~TeV and $100$~TeV, shown up to the perturbative limit $\textsl{g}=\sqrt{4\pi}$.  The vertical lines mark the values of $|\delta|$ at which the local significance reaches $\mathcal{Z} = 1\sigma$ (dotted), $2\sigma$ (dash dotted) and $3\sigma$ (solid).}
  \label{fig:endo_bestfit_delta}
\end{figure*}

\begin{figure*}[t]
  \centering
  \includegraphics[width=\textwidth]{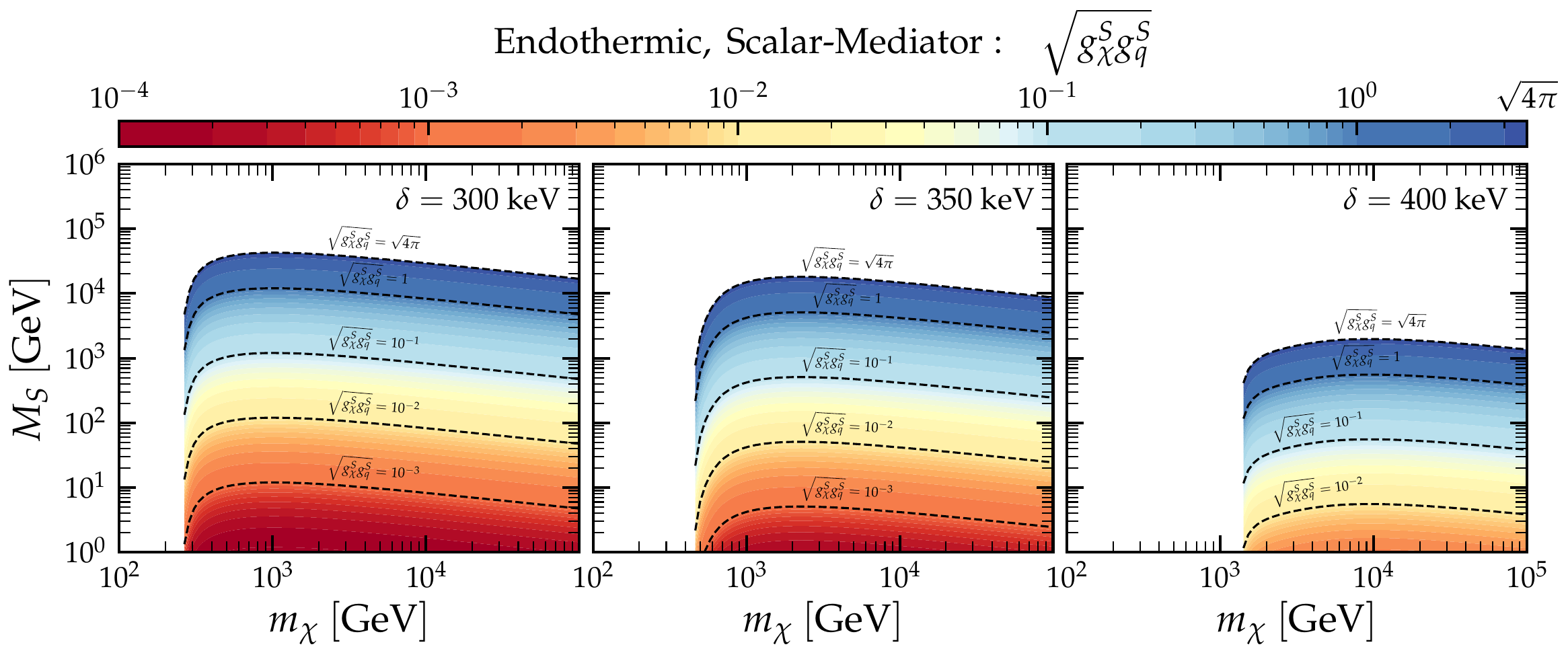}\\[6pt]
  \includegraphics[width=\textwidth]{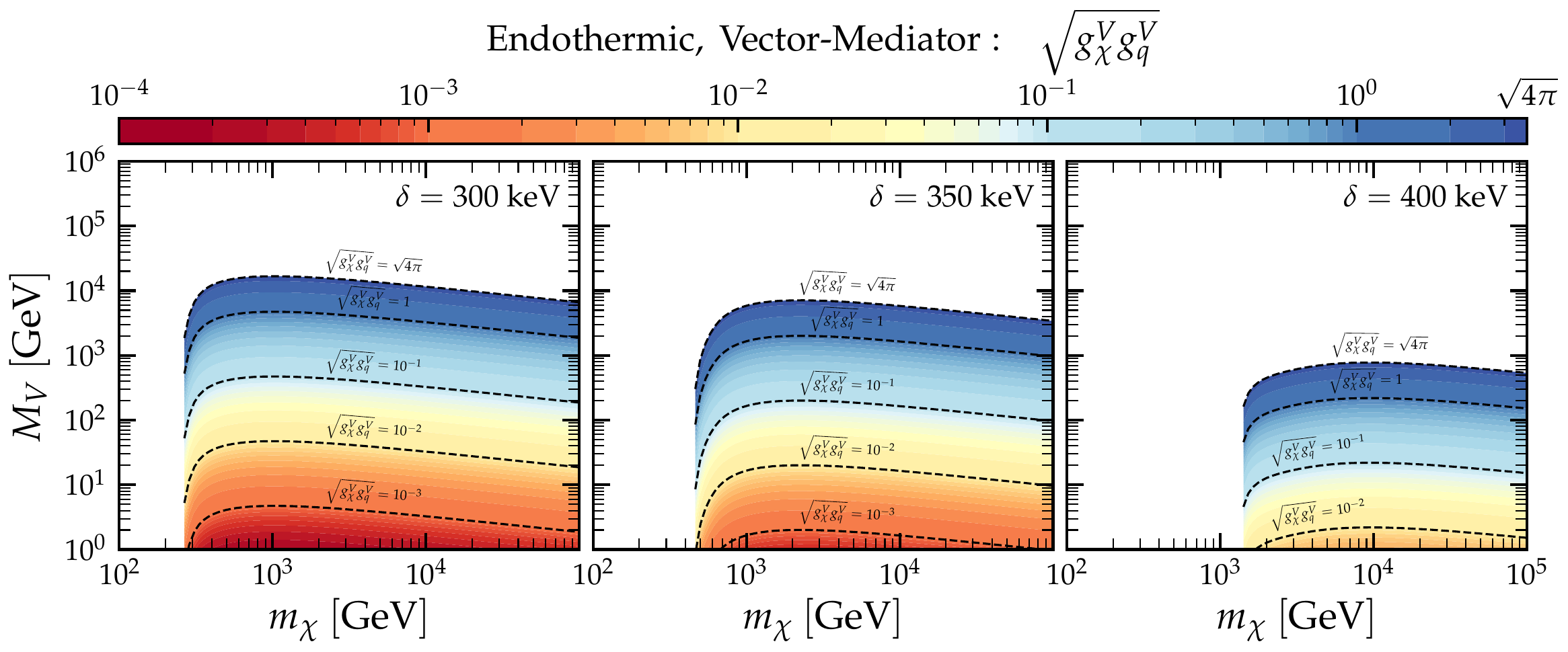}
  \caption{Best-fit coupling $\textsl{g}=\sqrt{\textsl{g}^X_\chi \textsl{g}^X_q}$ (color gradient) in the $(m_\chi,M_X)$ plane for endothermic scattering via a heavy scalar (upper row) and a heavy vector (lower row), for $\delta=300$, $350$ and $400$~keV, shown up to the perturbative limit $\textsl{g}=\sqrt{4\pi}$. The dashed lines are contours of constant $\textsl{g}$. The local significance $\mathcal{Z}$ is almost constant over the entire parameter space, with $\mathcal{Z} \simeq 2.4\sigma$, $2.8\sigma$ and $3.5\sigma$ for $\delta = 300$, $350$ and $400$~keV, respectively.}
  \label{fig:endo_bestfit_mass}
\end{figure*}

Figures~\ref{fig:endo_bestfit_delta} and \ref{fig:endo_bestfit_mass} show the best-fit coupling $\textsl{g}=C_X^{\rm bf} \times M_X$ for $X=S,V$ in the $(\delta,M_X)$ and $(m_\chi,M_X)$ planes, respectively. We restrict ourselves to regions where the data favor a nonzero signal and the perturbativity condition $\textsl{g}\leq\sqrt{4\pi}$ is satisfied. As discussed previously, the latter condition imposes an upper bound on the mediator mass. In the scan over $\delta$ this bound is weakest near the onset of the signal, $M_V\lesssim (1$--$3)\times10^{5}$~GeV, and falls steeply toward $\delta_{\rm up}$, while in the scan over $m_\chi$ one finds $M_V\lesssim 17$, $7$ and $0.8$~TeV for $\delta=300$, $350$ and $400$~keV, respectively. Finally, the bounds on $M_S$ are larger by a factor of $2.5$ similarly to the elastic scattering case.

\begin{figure*}[t]
  \centering
  \includegraphics[width=0.49\textwidth]{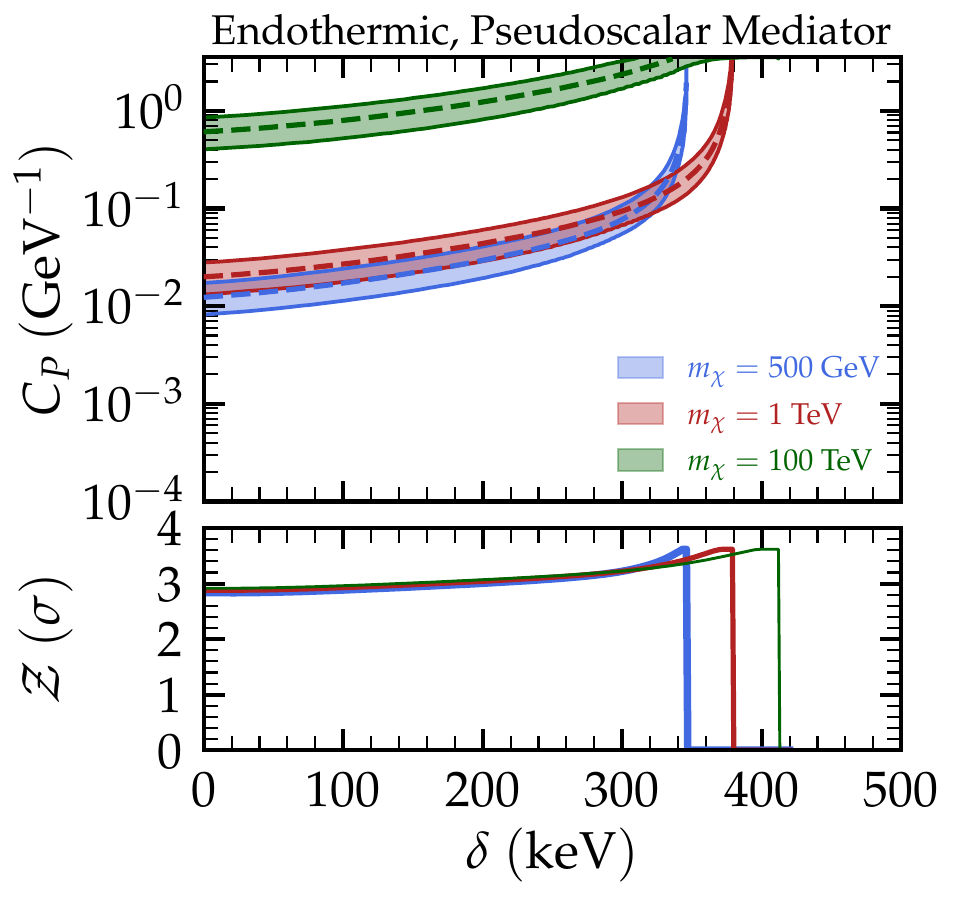}\hfill
  \includegraphics[width=0.49\textwidth]{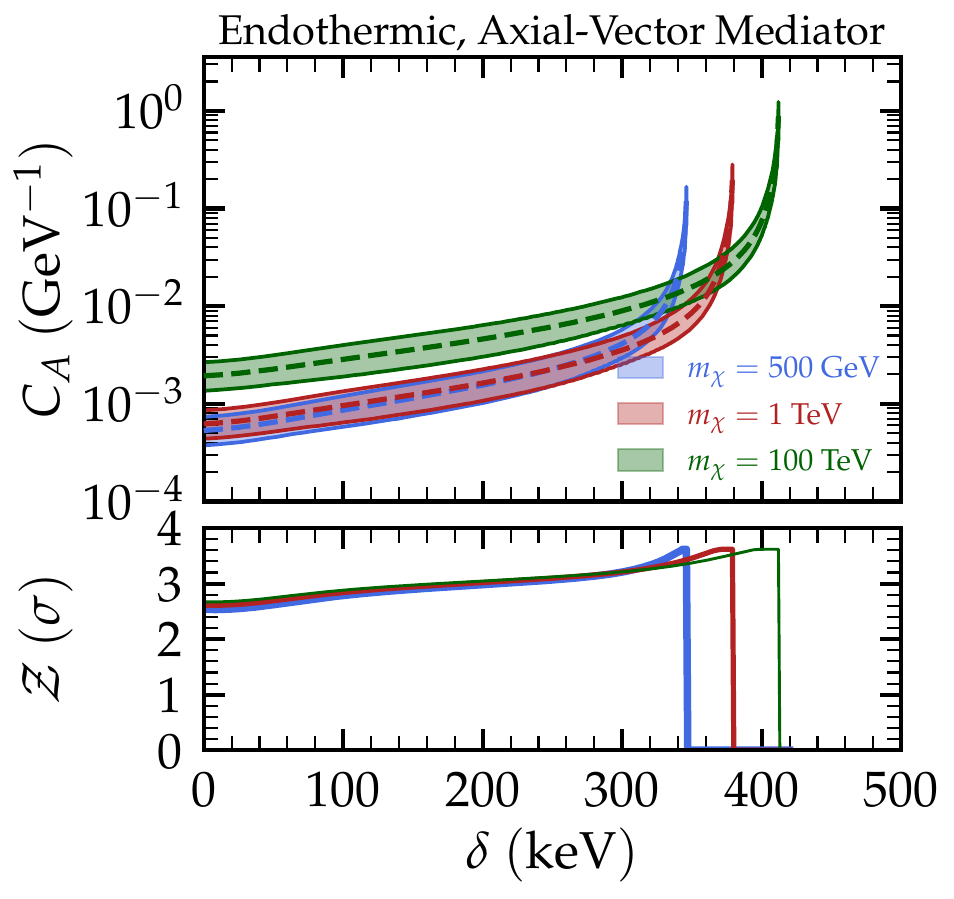}
  \caption{Same as Fig.~\ref{fig:endo_delta}, for a heavy pseudoscalar (left) and a heavy axial-vector (right) mediator.}
  \label{fig:endo_PA_delta}
\end{figure*}

\begin{figure*}[t]
  \centering
  \includegraphics[width=0.49\textwidth]{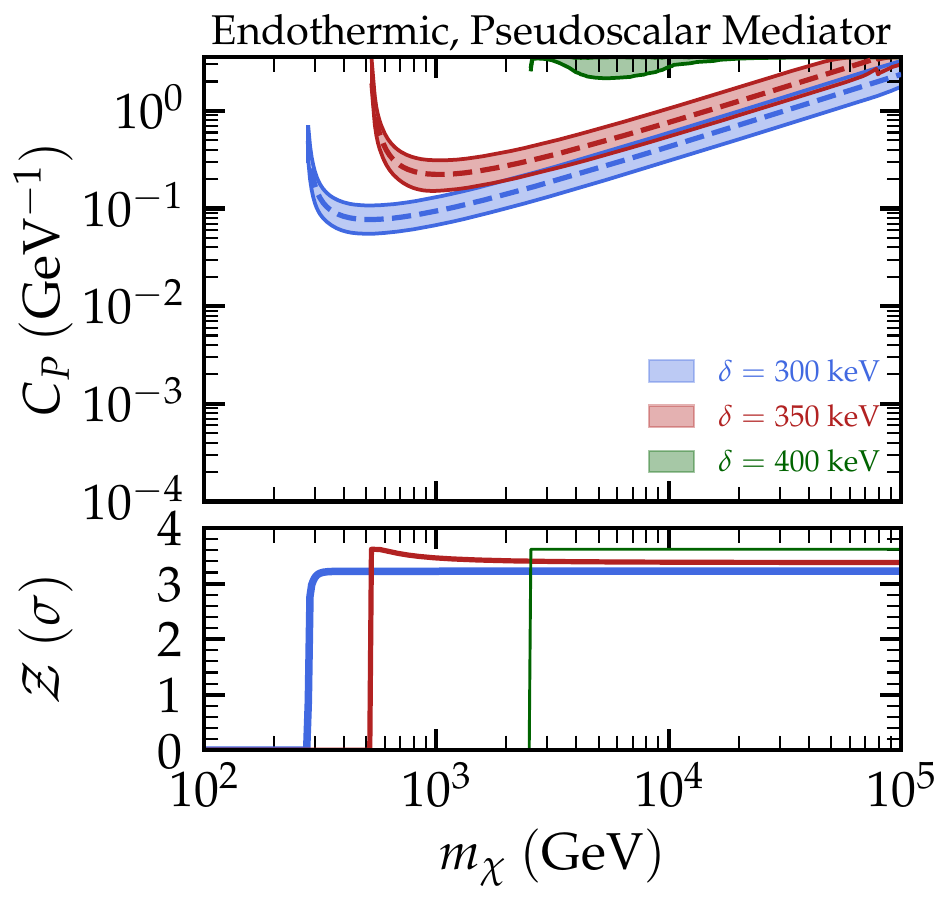}\hfill
  \includegraphics[width=0.49\textwidth]{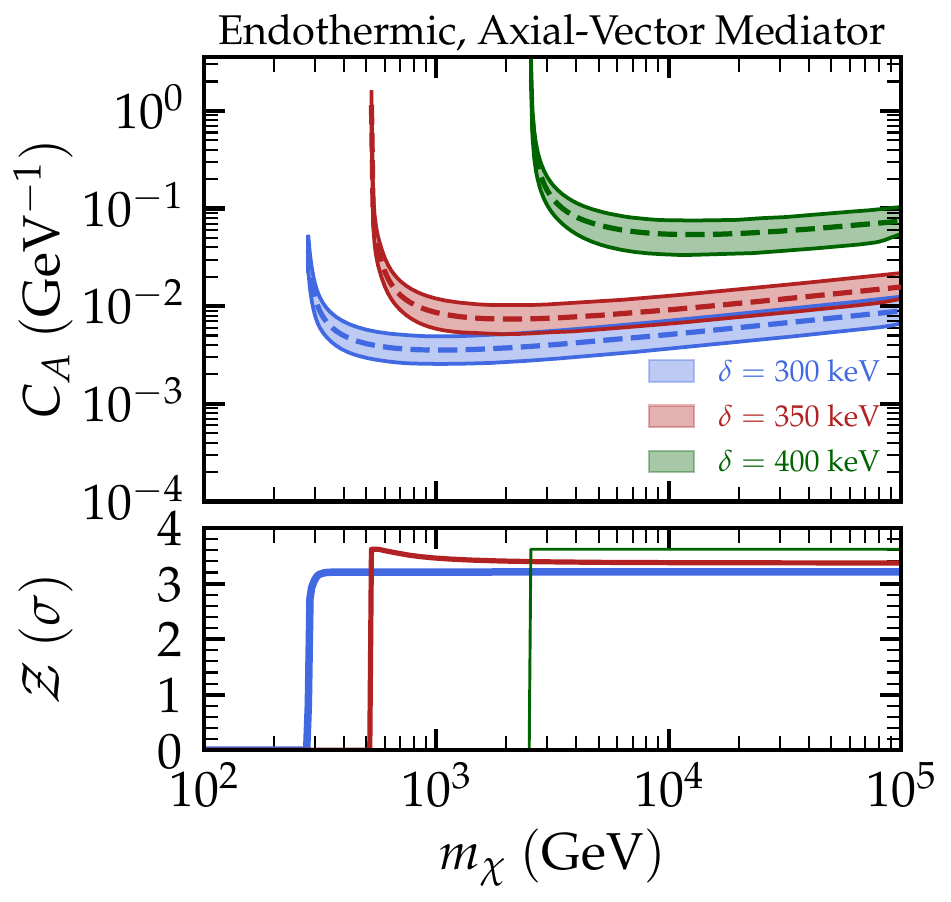}
  \caption{Same as Fig.~\ref{fig:endo_mass}, for a heavy pseudoscalar (left) and a heavy axial-vector (right) mediator.}
  \label{fig:endo_PA_mass}
\end{figure*}

\begin{figure*}[t]
  \centering
  \includegraphics[width=\textwidth]{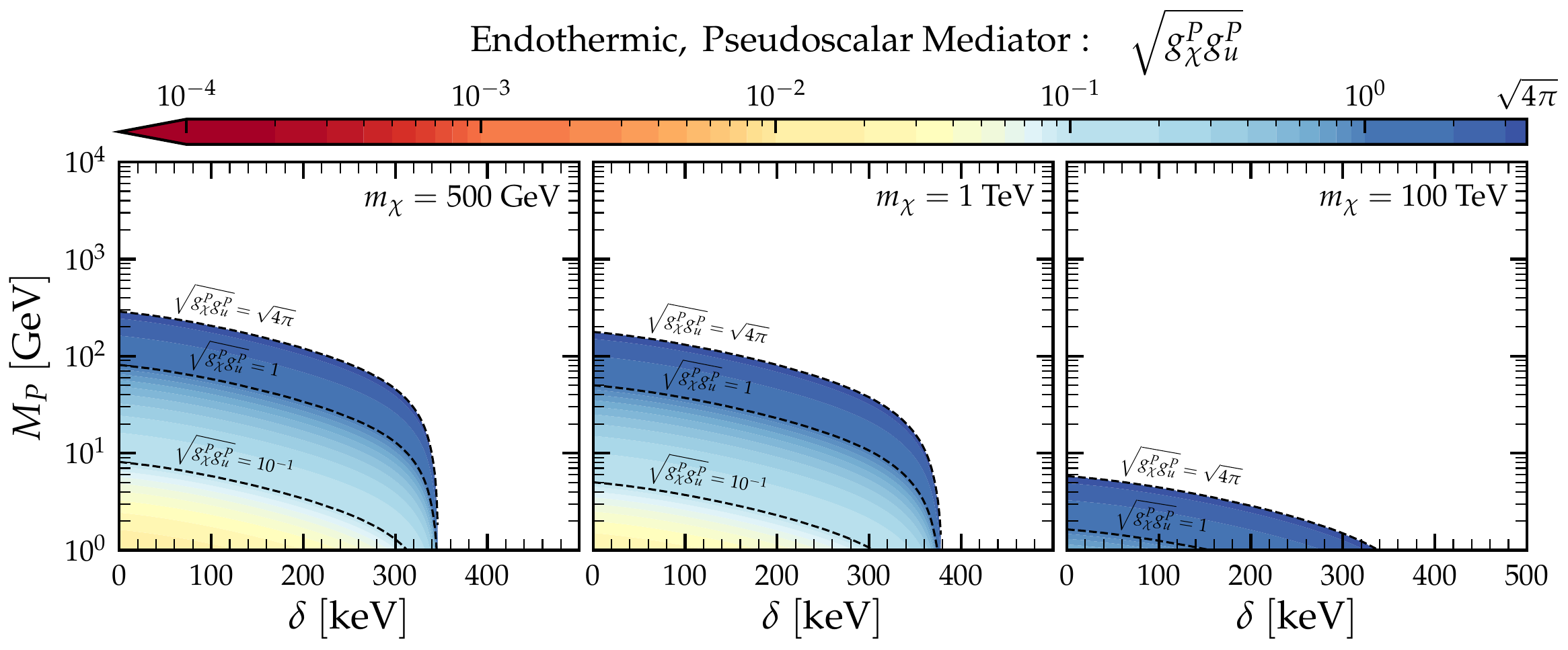}\\[6pt]
  \includegraphics[width=\textwidth]{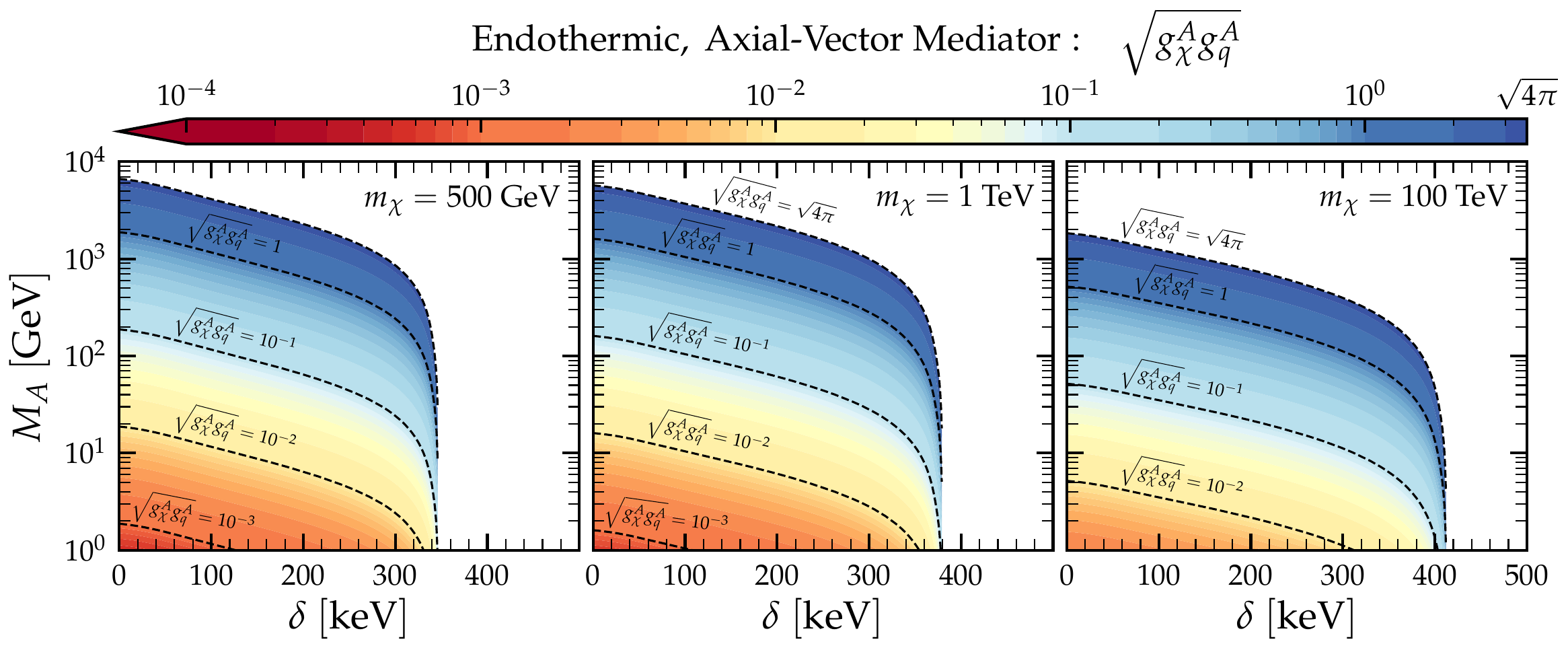}
  \caption{Same as Fig.~\ref{fig:endo_bestfit_delta}, for a heavy pseudoscalar (upper row), with $\textsl{g}=\sqrt{\textsl{g}^P_\chi \textsl{g}^P_u}$, and a heavy axial-vector (lower row), with $\textsl{g}=\sqrt{\textsl{g}^A_\chi \textsl{g}^A_q}$. The local significance $\mathcal{Z}$ grows slowly with $\delta$ for the three benchmark DM masses, from $\mathcal{Z} \simeq 2.9\sigma$ ($2.6\sigma$) at $\delta = 0$ to $3.6\sigma$ just below the cutoff, for the pseudoscalar (axial-vector) mediator.}
  \label{fig:endo_PA_bestfit_delta}
\end{figure*}

\begin{figure*}[t]
  \centering
  \includegraphics[width=0.7\textwidth]{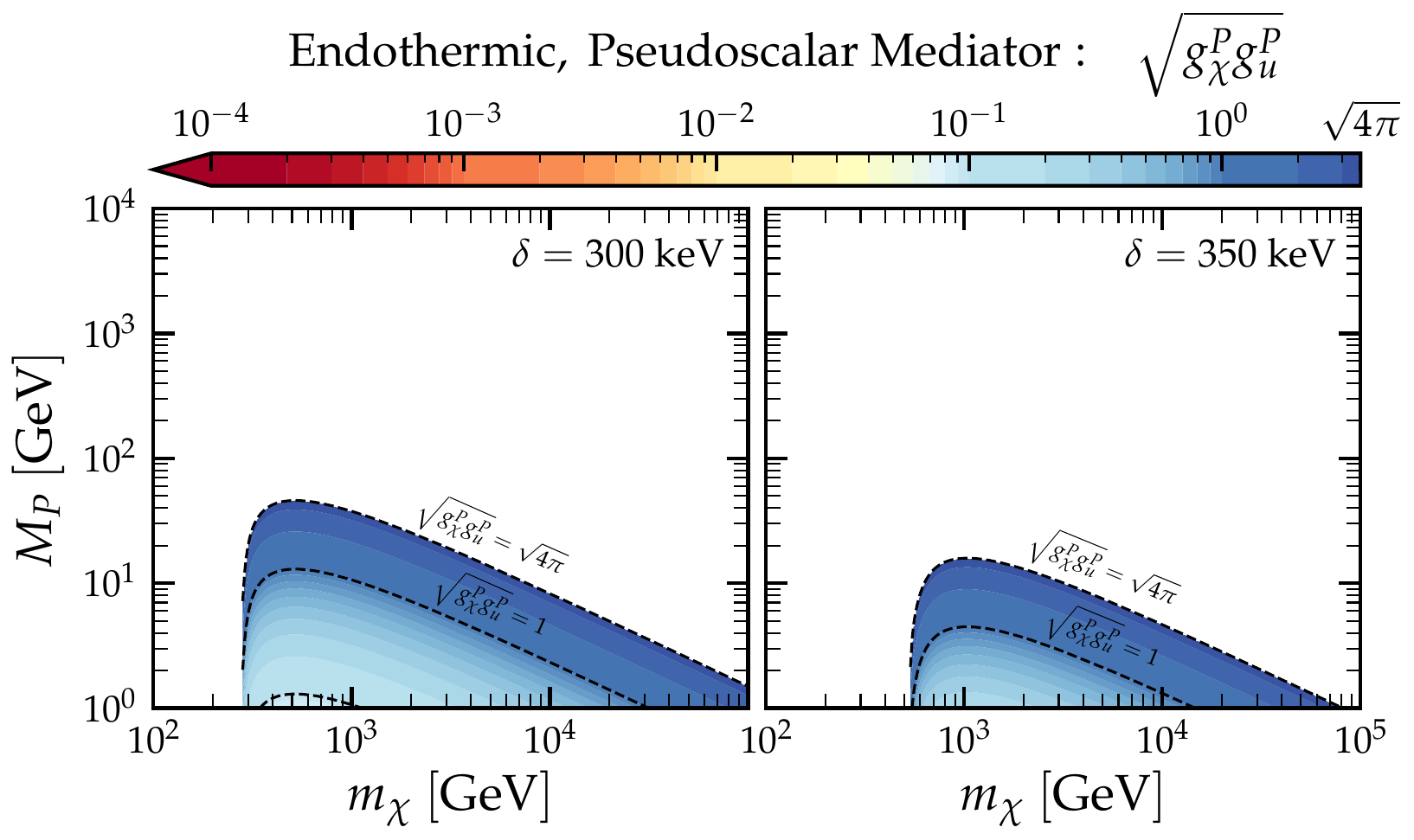}\\[6pt]
  \includegraphics[width=\textwidth]{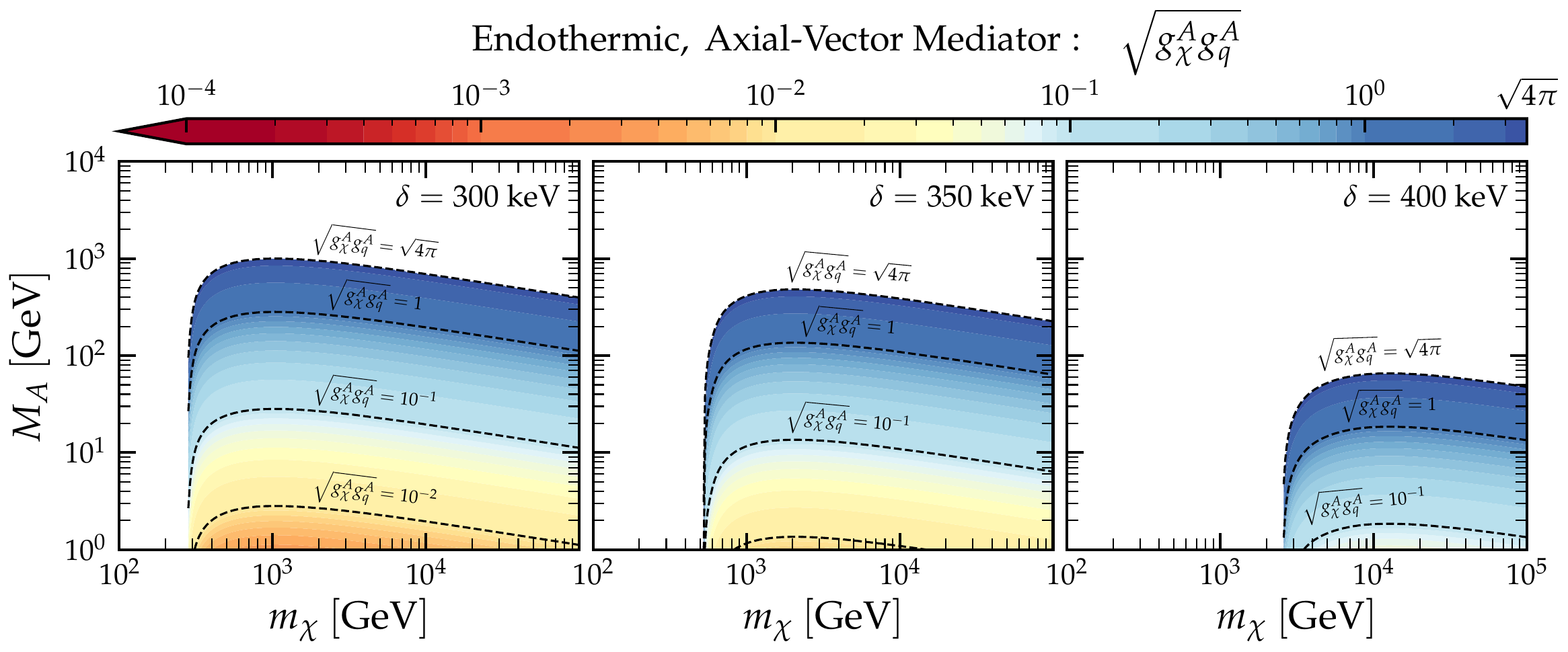}
  \caption{Same as Fig.~\ref{fig:endo_bestfit_mass}, for a heavy pseudoscalar (upper row) and a heavy axial-vector (lower row). For the pseudoscalar and $\delta=400$~keV, the best-fit coupling lies above the perturbative limit for all $M_P\geq 1$~GeV, and the corresponding panel is omitted. The significance $\mathcal{Z}$ is almost constant over the entire parameter space, with $\mathcal{Z} \simeq 3.2\sigma$ and $3.4\sigma$ for $\delta = 300$ and $350$~keV, and $3.6\sigma$ for $\delta = 400$~keV (axial-vector only).}
  \label{fig:endo_PA_bestfit_mass}
\end{figure*}

The corresponding pseudoscalar and axial-vector results are shown in Figs.~\ref{fig:endo_PA_delta}-\ref{fig:endo_PA_bestfit_mass}. Since only $^{129}$Xe and $^{131}$Xe contribute for spin-dependent scattering, the cutoffs of Eq.~\eqref{eq:delta_up} are now set by $^{131}$Xe. They move to $\delta_{\rm up}\simeq 347$, $380$ and $413$~keV in the scan over $\delta$, and to $m_\chi\simeq 0.28$, $0.53$ and $2.5$~TeV in the scan over $m_\chi$. The difference with respect to the scalar and vector cases is evident at small $\delta$. The spin-dependent spectra already reach high recoil energies for elastic scattering, so the data favor a signal for all $\delta$, and the allowed regions are two-sided bands. The local significance rises from $\mathcal{Z}\simeq 2.6\sigma$ (axial-vector) and $2.9\sigma$ (pseudoscalar) at $\delta=0$ to $3.6\sigma$ just below $\delta_{\rm up}$.

Again, the required couplings are larger than for the scalar and vector mediators, since the spin responses are not enhanced by coherence and only about half of natural xenon contributes. For the pseudoscalar scenario, the extra factor $q^4/(m_\chi^2 m_N^2)$ in Eq.~\eqref{eq:xsec_P} suppresses the rate further, and the allowed band for $C_P$ lies more than an order of magnitude above that for $C_A$. As discussed in the elastic case, this factor also changes the dependence on the DM mass;   $C_P^{\rm bf}\propto m_\chi^{3/4}$ while $C_A^{\rm bf}\propto m_\chi^{1/4}$, and the allowed bands follow the same trend with $m_\chi$. At $\delta=0$, $C_P$ grows from $1.2\times10^{-2}~\mathrm{GeV}^{-1}$ at $m_\chi=500$~GeV to $0.6~\mathrm{GeV}^{-1}$ at $100$~TeV.

For the axial-vector mediator, the perturbativity condition allows $M_A$ to reach $2$--$7$~TeV in the scan over $\delta$, and $1.0$, $0.5$ and $0.07$~TeV in the scan over $m_\chi$ for $\delta=300$, $350$ and $400$~keV, respectively. In contrast, perturbativity requires considerably lighter pseudoscalar mediators, with $M_P\lesssim 290$, $180$ and $6$~GeV for $m_\chi=500$~GeV, $1$~TeV and $100$~TeV, respectively, and $M_P\lesssim 46$ and $16$~GeV for $\delta=300$ and $350$~keV, respectively. Interestingly, for $\delta=400$~keV, the best-fit pseudoscalar coupling exceeds the perturbative limit for any $M_P\geq 1$~GeV.

\subsubsection{SM mediators: Higgs and $Z$ bosons}
\label{sec:results_endo_SM}

\begin{figure}[ht!]
  \centering
  \includegraphics[width=\textwidth]{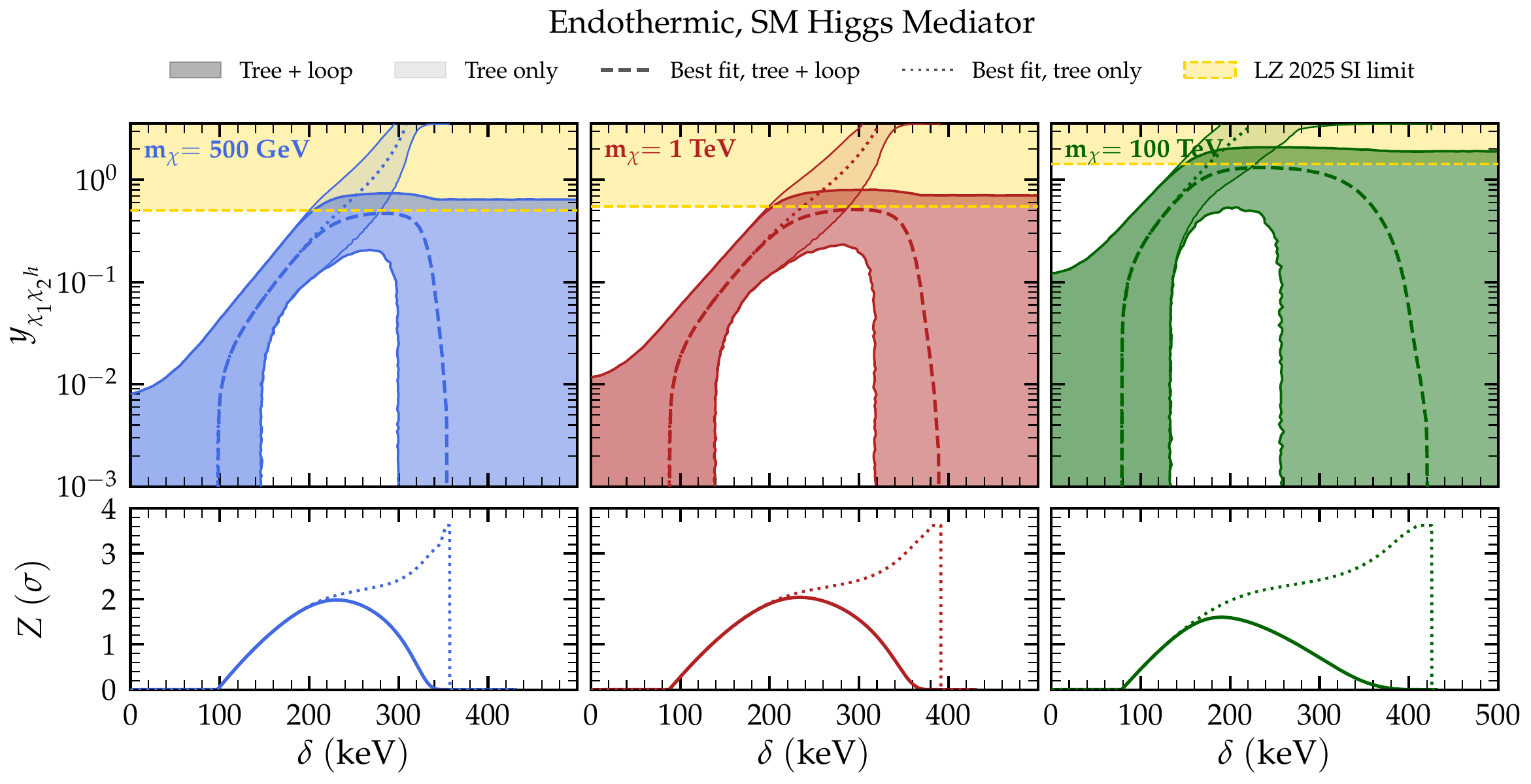}
  \caption{Endothermic DM-nucleus scattering mediated by the SM Higgs boson, as a function of $\delta$ for $m_\chi=500$~GeV, $1$~TeV and $100$~TeV. Upper panels: $90\%$ CL allowed regions of $y_{\chi_1\chi_2h}$, scanned up to $\sqrt{4\pi}$, for tree level scattering only (light shaded) and including the loop-induced elastic contribution (dark shaded), with the corresponding best-fit values (dotted and dashed lines). The yellow region is excluded by the LZ WS2022+WS2024 spin-independent limit~\cite{LZ:2024zvo} applied to the loop-induced elastic contribution.  Lower panels: local significance $\mathcal{Z}$ for the tree-level calculation (dotted) and the calculation including loop corrections (solid).}
  \label{fig:endo_higgs}
\end{figure}

For the SM Higgs boson mediated scenario, the coupling $y_{\chi_1\chi_2h}$ constitutes the only free parameter, which is varied up to the perturbative limit of $\sqrt{4\pi}$. Since the interaction is coherent and scalar, the results obtained considering inelastic scattering (tree-level calculation) shown in Fig.~\ref{fig:endo_higgs} (light regions and dotted lines) closely resemble those obtained for the scalar mediator, with nearly identical spectral shapes, local significances and kinematic boundaries. Only the magnitude of the coupling differs.
The best-fit Yukawa coupling is initially of order $10^{-2}$ for $m_\chi\lesssim 1$~TeV and increases with $\delta$. It reaches the perturbative limit of $\sqrt{4\pi}$ at $\delta\simeq 310$--$320$~keV for $m_\chi=0.5$--$1$~TeV, and already at $\delta\simeq 225$~keV for $m_\chi=100$~TeV. The largest local significances, attained near $\delta_{\rm up}$, therefore correspond to non-perturbative best-fit couplings. Restricting ourselves to perturbative best-fit couplings, Higgs-mediated scattering can accommodate the observed event with a local significance of up to $\mathcal{Z}\simeq 2.1$--$2.6\sigma$, depending on $m_\chi$.

The picture changes once  loop-induced elastic scattering (for details the reader is referred to   Appendix~\ref{app:loop_h}) is included in the calculation, see e.g., dark regions and dashed lines in Fig.~\ref{fig:endo_higgs}. The loop-induced elastic rate scales as $y_{\chi_1\chi_2h}^4$ and adds to the inelastic one without interference, since the final states differ. For large couplings it populates the low recoil slices, where no excess is observed. As a result, the best-fit coupling no longer grows up to the perturbative limit, but saturates at $y_{\chi_1\chi_2h}\simeq 0.45$, $0.53$ and $1.3$ for $m_\chi=500$~GeV, $1$~TeV and $100$~TeV, respectively. The local significance reaches its maximum of $\mathcal{Z}\simeq 2.0\sigma$ at $\delta\simeq 230$~keV for $m_\chi=0.5$ and $1$~TeV, and $1.6\sigma$ at $\delta\simeq 190$~keV for $m_\chi=100$~TeV. It then drops to zero above $\delta\simeq 350$, $380$ and $400$~keV, respectively. Above the kinematic cutoff $\delta_{\rm up}$ only the elastic contribution remains, and the excluded region turns into an upper limit, $y_{\chi_1\chi_2h}\lesssim 0.63$, $0.68$ and $1.8$.

Existing direct detection searches for elastic spin-independent scattering, such as XENONnT~\cite{XENON:2025vwd}, PandaX-4T~\cite{PandaX:2024qfu} and LZ~\cite{LZ:2024zvo}, consider only the low nuclear recoil window, but also constrain the loop-induced elastic contribution. Among them, the LZ-2025 result based on the WS2022+WS2024 datasets~\cite{LZ:2024zvo} currently gives the most stringent limit in the mass range of interest. We convert it into an upper limit on $y_{\chi_1\chi_2h}$ following the prescription described in Appendix~\ref{app:loop_h}, and we depict it with the yellow shaded region in Fig.~\ref{fig:endo_higgs}. As can be seen, it excludes $y_{\chi_1\chi_2h}\gtrsim 0.51$, $0.55$ and $1.44$ for $m_\chi=500$~GeV, $1$~TeV and $100$~TeV, respectively, which is slightly stronger than the elastic limit from the current LZ high-recoil search data itself. The best fit including loop corrections lies just below this limit.

\begin{figure}[ht!]
  \centering
  \includegraphics[width=0.6\textwidth]{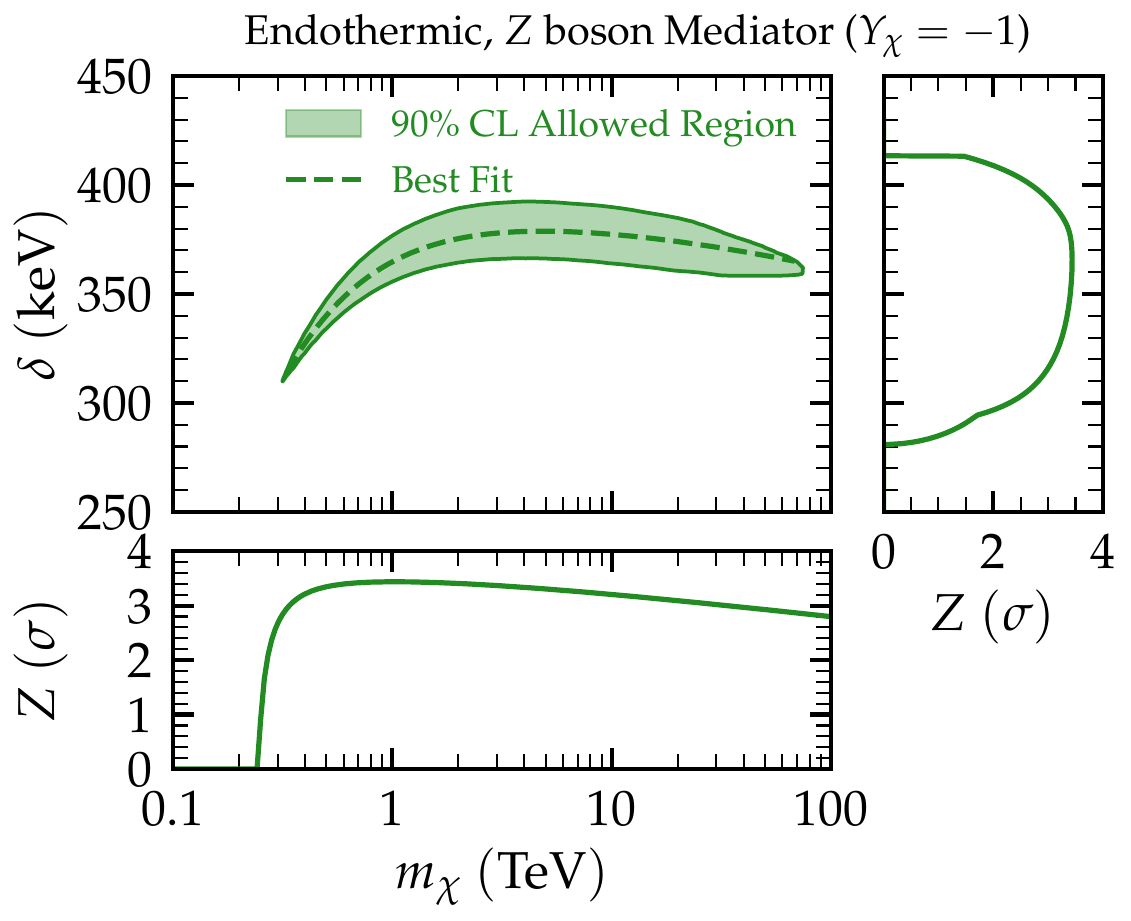}
  \caption{$90\%$ CL allowed region (shaded) and best-fit splitting (dashed) in the $(m_\chi,\delta)$ plane for endothermic scattering mediated by the SM $Z$ boson ($Y_\chi=-1$). The lower and right panels show the local significance $\mathcal{Z}$ as a function of $m_\chi$ and $\delta$, respectively. The result is essentially the same with and without the loop-induced elastic contribution.}
  \label{fig:endo_Z}
\end{figure}

We now focus on the $Z$ boson-mediated scenario; in this case, $Y_\chi=-1$, and since there is no free coupling, we perform the FC analysis directly in the $(m_\chi,\delta)$ plane, as shown in Fig.~\ref{fig:endo_Z}. Following Eq.~\eqref{eq:delta_up}, the allowed region is  a narrow band just below $\delta_{\rm up}(m_\chi)$, forming a closed contour with $0.3\lesssim m_\chi\lesssim 90$~TeV and $310\lesssim\delta\lesssim 395$~keV. The best-fit splitting rises from about $310$~keV at $m_\chi\simeq 0.3$~TeV to about $380$~keV at a few TeV. For even heavier DM, it decreases slowly to about $360$~keV at $100$~TeV. The local significance peaks at $\mathcal{Z}\simeq 3.4\sigma$ near $m_\chi=1$~TeV and falls to $2.8\sigma$ at $100$~TeV. Note that, since the allowed region is defined relative to the global best fit, this decrease in significance leads to the closure of the contour near $m_\chi=90$~TeV. The endothermic $Z$ boson-mediated interpretation therefore points to TeV-scale DM with $\delta\simeq 310$--$395$~keV. Contrary to the Higgs-mediated scenario discussed previously, these results hold both with and without the loop-induced elastic contribution (for details, see  Appendix~\ref{app:loop_Z}). Indeed, for the $Z$ boson mediated processes, the loop-induced elastic rate is small compared to the inelastic rate, hence its inclusion  in the FC analysis does not essentially modify the allowed region and the corresponding local significance. Its cross section also stays below the LZ limit~\cite{LZ:2024zvo} for all DM masses considered, so it gives no additional constraint.

\FloatBarrier

\subsection{Exothermic scattering}
\label{sec:results_exo}

\subsubsection{BSM mediators}
\label{sec:results_exoo_BSM}

\begin{figure*}[t]
  \centering
  \includegraphics[width=0.49\textwidth]{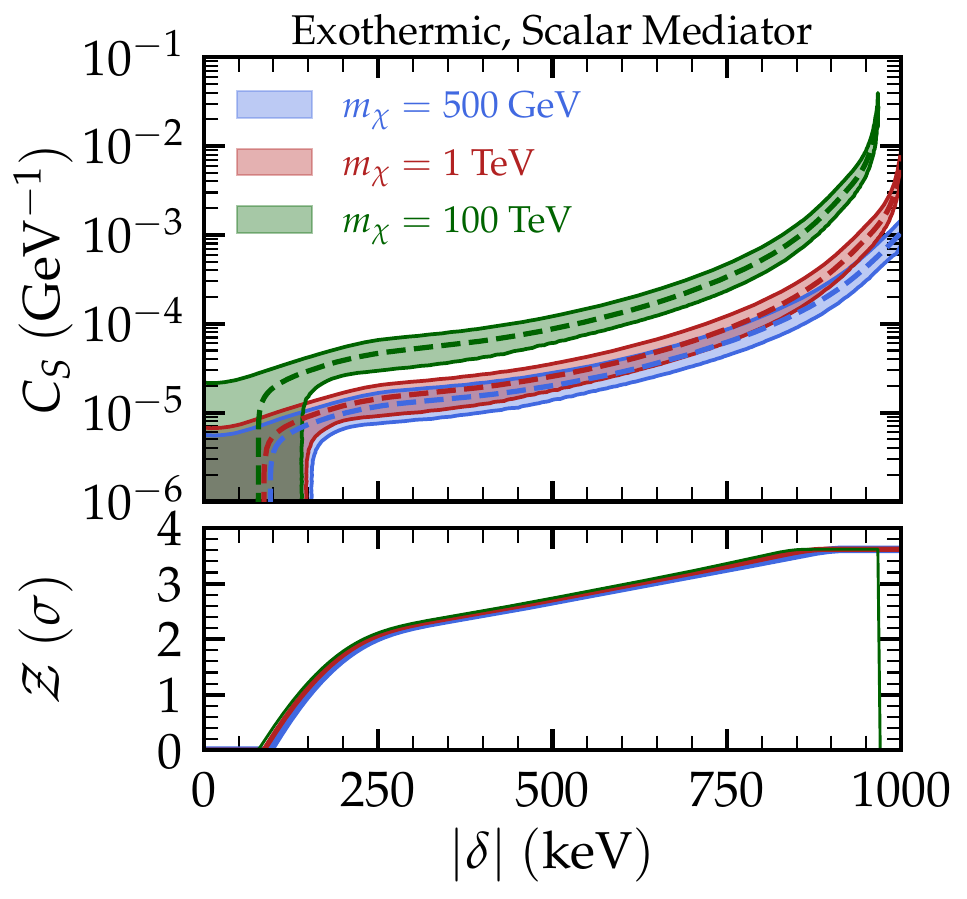}\hfill
  \includegraphics[width=0.49\textwidth]{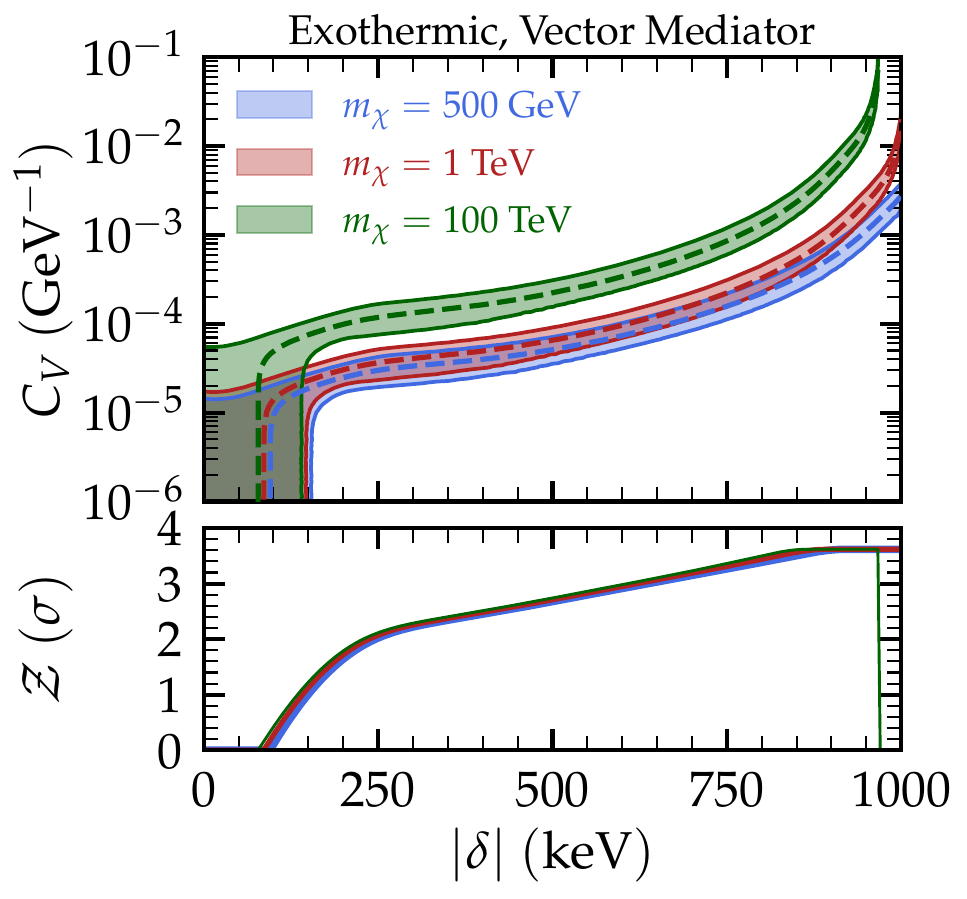}
  \caption{Exothermic DM-nucleus scattering mediated by a heavy scalar (left) and a heavy vector (right), as a function of the mass splitting $|\delta|$ for $m_\chi=500$~GeV, $1$~TeV and $100$~TeV. Upper frames: $90\%$ CL allowed regions (shaded) and best-fit couplings (dashed). Lower frames: local significance $\mathcal{Z}$.}
  \label{fig:exo_delta}
\end{figure*}

\begin{figure*}[t]
  \centering
  \includegraphics[width=0.49\textwidth]{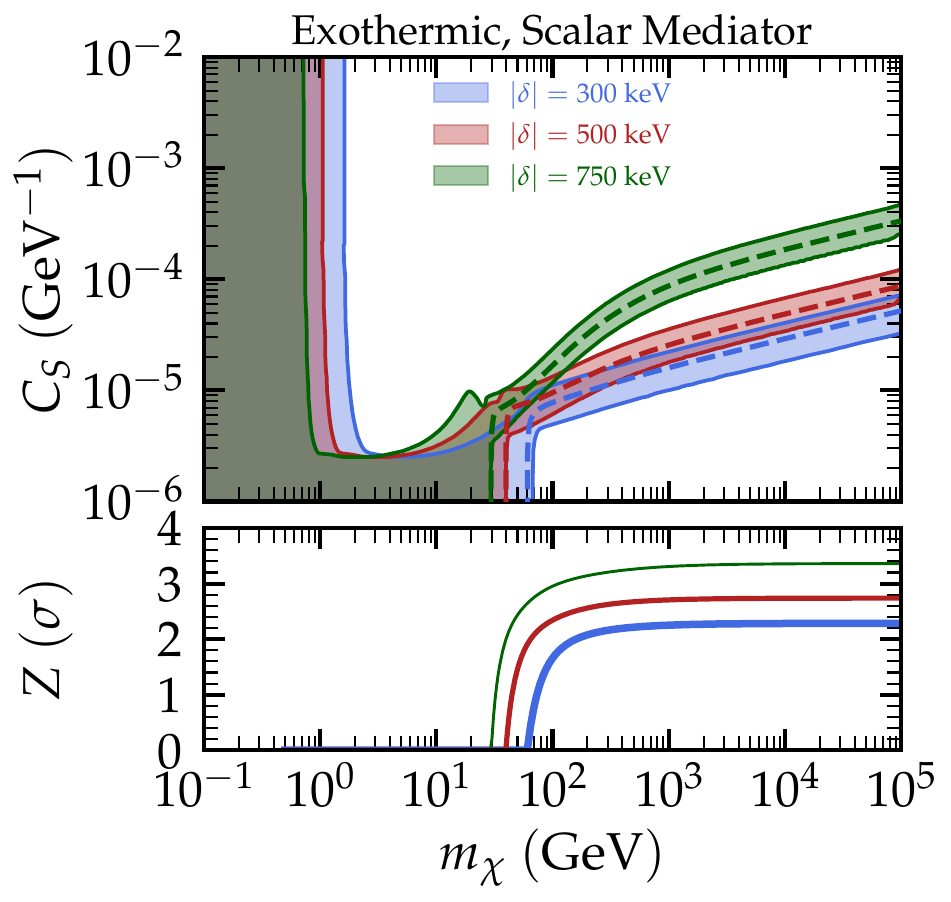}\hfill
  \includegraphics[width=0.49\textwidth]{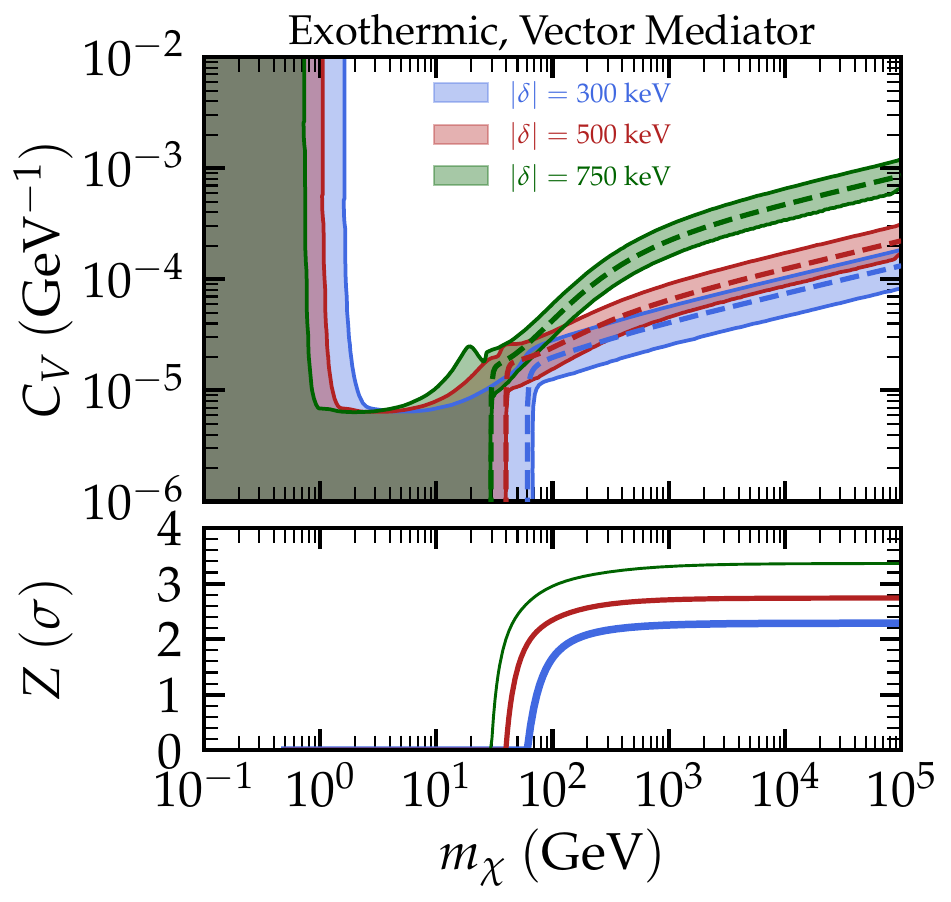}
  \caption{Same as Fig.~\ref{fig:exo_delta}, as a function of $m_\chi$ for fixed $|\delta|=300$, $500$ and $750$~keV.}
  \label{fig:exo_mass}
\end{figure*}

For exothermic scattering, $\delta<0$, we perform the same two scans: over $|\delta|$ at $m_\chi=500$~GeV, $1$~TeV and $100$~TeV (Fig.~\ref{fig:exo_delta}), and over $m_\chi$ at $|\delta|=300$, $500$ and $750$~keV (Fig.~\ref{fig:exo_mass}). As before, the scalar- and vector-mediated scenarios are characterized by identical recoil spectra, local significances and kinematic boundaries, with $C_V/C_S\simeq 2.5$.

\begin{figure*}[t]
  \centering
  \includegraphics[width=\textwidth]{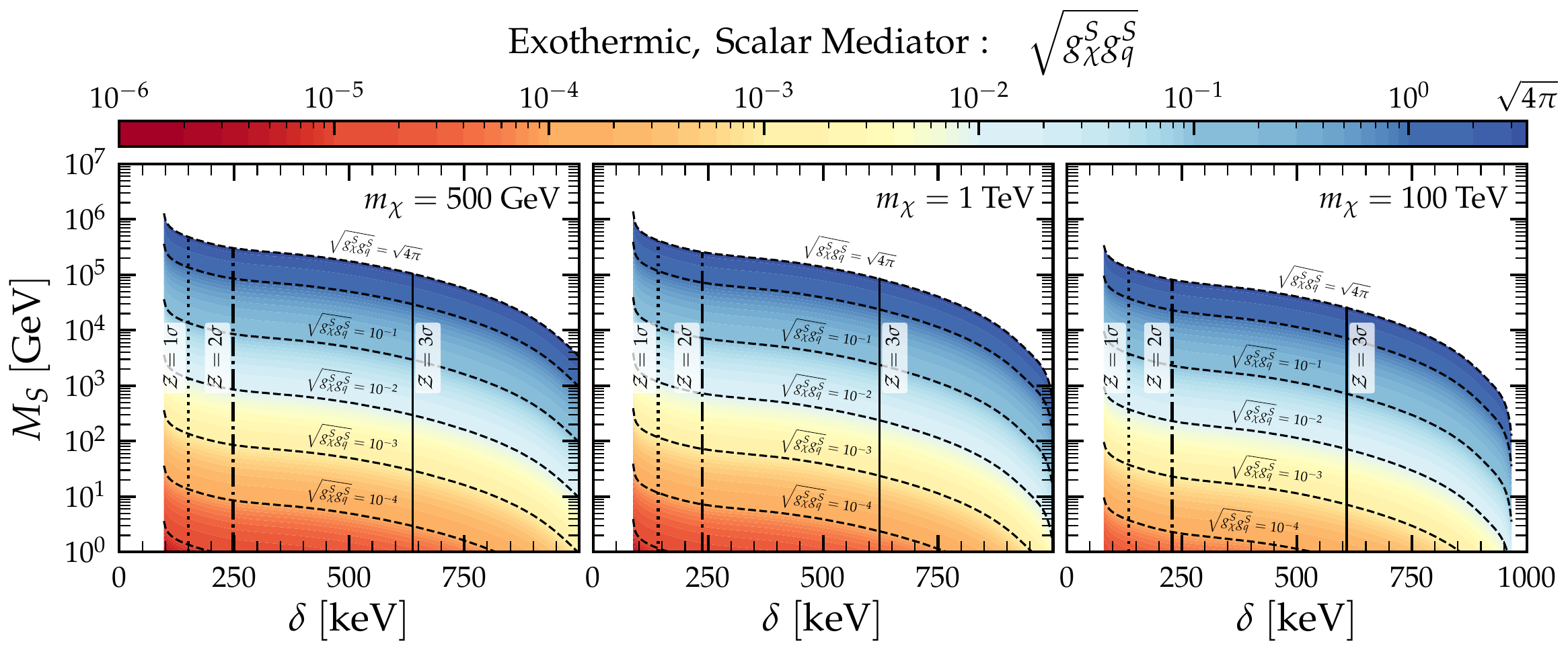}\\[6pt]
  \includegraphics[width=\textwidth]{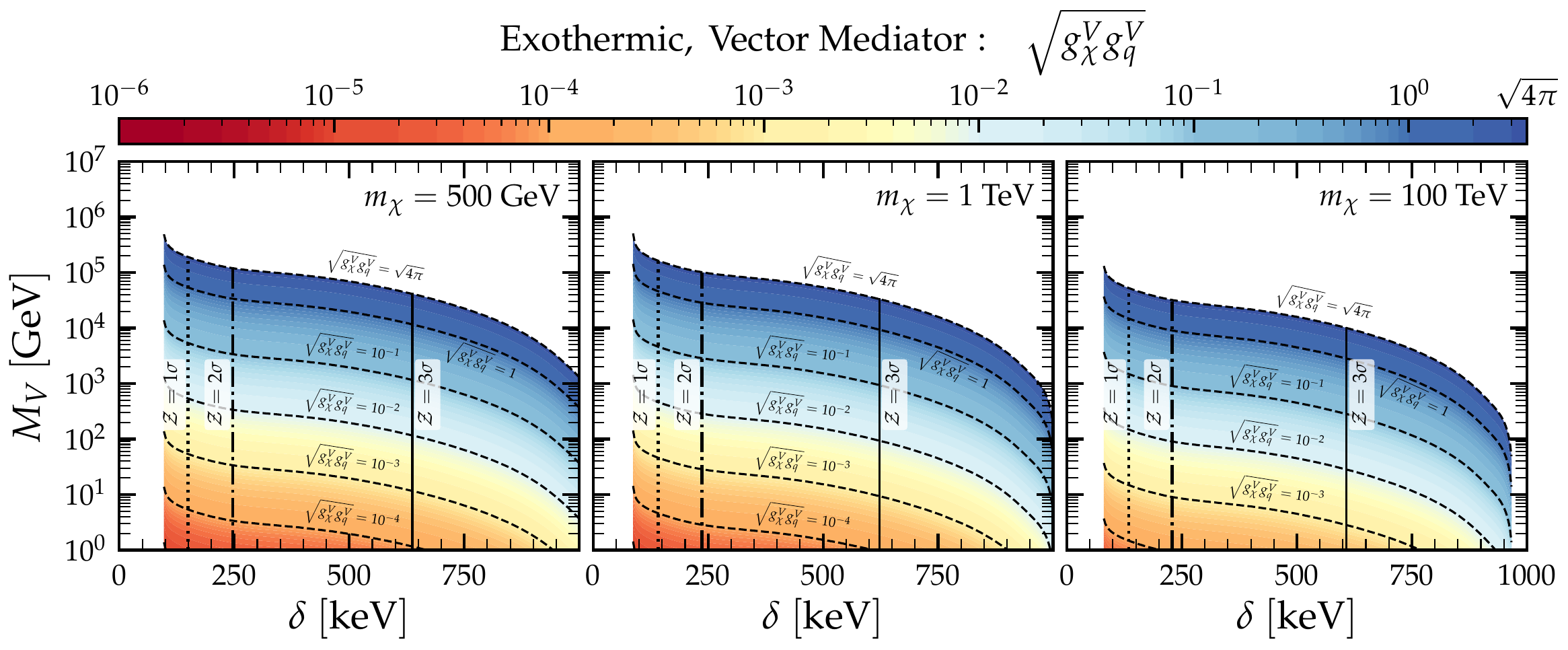}
  \caption{Best-fit coupling $\textsl{g}=\sqrt{\textsl{g}^X_\chi \textsl{g}^X_q}$ (color) in the $(|\delta|,M_X)$ plane for exothermic scattering via a heavy scalar (upper row) and a heavy vector (lower row), for $m_\chi=500$~GeV, $1$~TeV and $100$~TeV, shown up to the perturbative limit $\textsl{g}=\sqrt{4\pi}$. The vertical lines mark the values of $|\delta|$ at which the local significance reaches $\mathcal{Z} = 1\sigma$ (dotted), $2\sigma$ (dash dotted) and $3\sigma$ (solid).}
  \label{fig:exo_bestfit_delta}
\end{figure*}

\begin{figure*}[t]
  \centering
  \includegraphics[width=\textwidth]{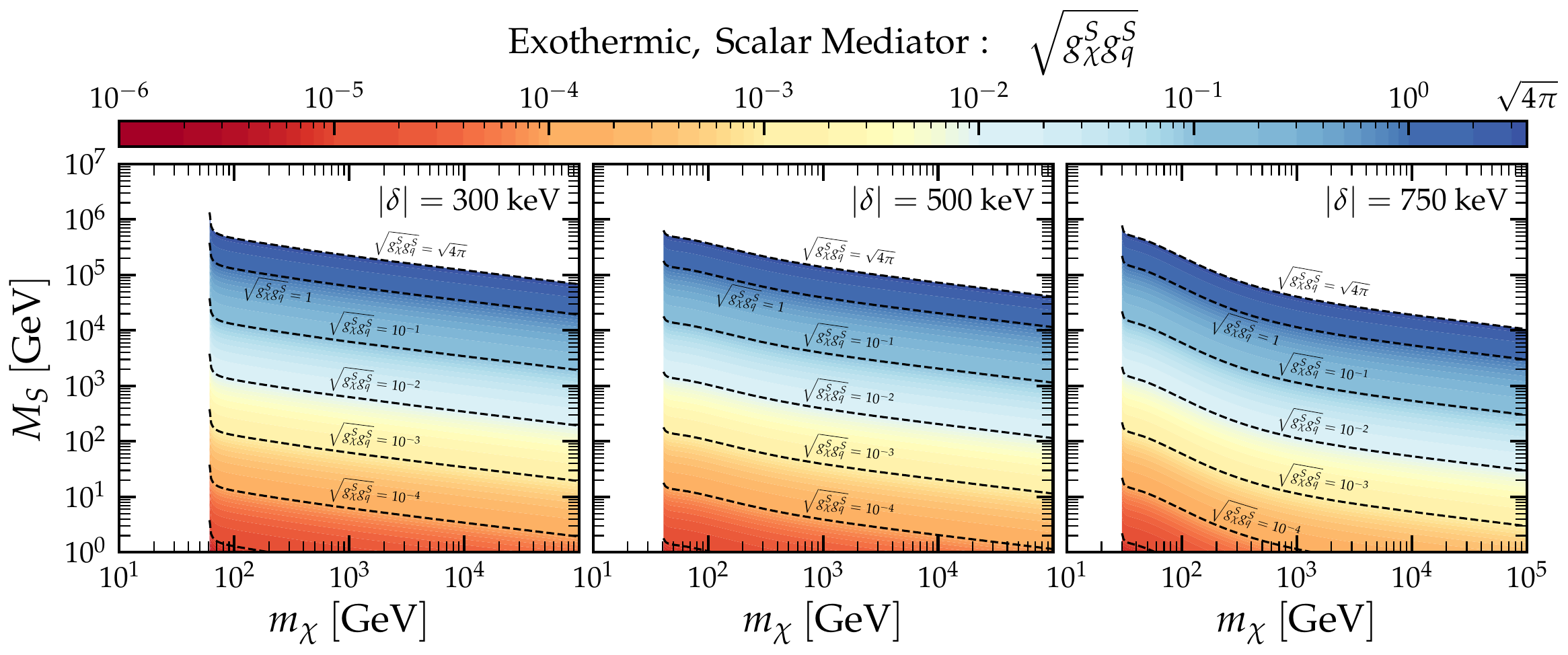}\\[6pt]
  \includegraphics[width=\textwidth]{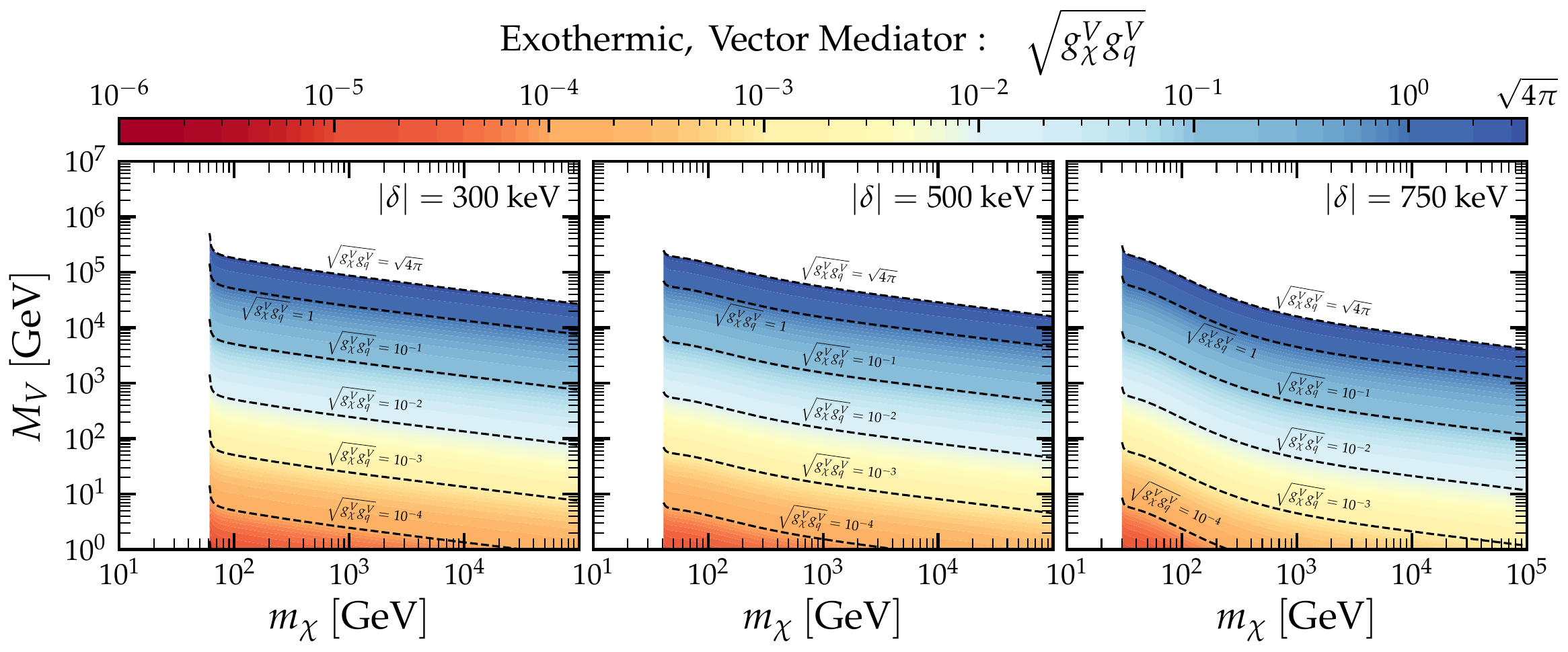}
  \caption{Best-fit coupling $\textsl{g}=\sqrt{\textsl{g}^X_\chi \textsl{g}^X_q}$ (color) in the $(m_\chi,M_X)$ plane for exothermic scattering via a heavy scalar (upper row) and a heavy vector (lower row), for $|\delta|=300$, $500$ and $750$~keV, shown up to the perturbative limit $\textsl{g}=\sqrt{4\pi}$. The dashed lines are contours of constant $\textsl{g}$. The local significance $\mathcal{Z}$ is almost constant for $m_\chi \gtrsim 300$~GeV, with $\mathcal{Z} \simeq 2.3\sigma$, $2.7\sigma$ and $3.4\sigma$ for $|\delta| = 300$, $500$ and $750$~keV, respectively.}
  \label{fig:exo_bestfit_mass}
\end{figure*}

We present the results for scalar and vector mediators in Figs.~\ref{fig:exo_delta}-\ref{fig:exo_bestfit_mass}. The left and right panels of Fig.~\ref{fig:exo_delta} show the confidence regions in the $(|\delta|,C_S)$ and $(|\delta|,C_V)$ planes, respectively. As evident from the plots, the data favor a nonzero signal for mass splittings of magnitude up to nearly $1$~MeV.
Note also that this extends well beyond the endothermic cutoff, since exothermic scattering is not subject to the same kinematic upper bound on $|\delta|$. As explained in Sec.~\ref{subsec:rate}, $v_{\rm min}$ vanishes at $T^\ast_\mathcal{N}=\mu_{\chi\mathcal{N}}|\delta|/m_\mathcal{N}$. Once $T^\ast_\mathcal{N}$ lies above the signal window, increasing $|\delta|$ leads to larger values of $v_{\rm min}$ throughout the window, thereby suppressing the event rate. This explains the steep rise of the best-fit coupling with $|\delta|$.
The rate within the recoil-energy window vanishes when $T^-_\mathcal{N}(v_{\rm max})$ exceeds the upper edge of the window. The corresponding cutoff is determined by the condition $v_{\rm min}(T_\mathcal{N}^{\rm max})=v_{\rm max}$, which yields
\begin{equation}
  |\delta|_{\rm up} =
  \frac{m_\mathcal{N}T_\mathcal{N}^{\rm max}}{\mu_{\chi\mathcal{N}}}
  + v_{\rm max}\sqrt{2m_\mathcal{N}T_\mathcal{N}^{\rm max}}\,,
  \label{eq:delta_up_exo}
\end{equation}
evaluated for $^{136}$Xe. This gives $|\delta|_{\rm up}\simeq 970$~keV for $m_\chi=100$~TeV, and $1$ and $1.04$~MeV for $m_\chi=1$~TeV and $500$~GeV, at the edge of the scanned range. As in the endothermic case, the significance is maximized  near the cutoff, reaching $\mathcal{Z}\simeq 3.6\sigma$. At small splittings, e.g., $|\delta|\lesssim 80$--$100$~keV, the data imply no preference for a signal ($\mathcal{Z}=0$), while the FC construction gives an upper limit on the coupling up to $|\delta|\simeq 140$--$160$~keV, and a two-sided band above it.

Next, in the scan over $m_\chi$ depicted in Fig.~\ref{fig:exo_mass}, the signal extends to lighter DM ($m_\chi<100$~GeV), by noting that unlike in the endothermic case, even slow WIMPs can scatter. For light DM, $T^\ast_\mathcal{N}$ becomes small and the entire spectrum falls below $5.4$~keV for $m_\chi\lesssim 1.6$, $1.1$ and $0.75$~GeV for $|\delta|=300$, $500$ and $750$~keV, respectively. Above these masses, the spectrum initially lies at low recoil energies, and hence our FC analysis yields only an upper limit on the coupling ($\mathcal{Z}=0$). The data favor a DM interpretation of the LZ230616 event within this scenario once the recoil spectrum extends to the higher slices, for $m_\chi\gtrsim 61$, $41$ and $30$~GeV, respectively. Unlike in the endothermic case, the absence of a velocity threshold results in the smallest best-fit coupling at the onset of the signal preference. For heavy DM, the local significance saturates at $\mathcal{Z}\simeq 2.3$, $2.7$ and $3.4\sigma$, respectively, increasing with $|\delta|$ as a larger fraction of the signal falls within the highest slice.

Figures~\ref{fig:exo_bestfit_delta} and \ref{fig:exo_bestfit_mass} show the corresponding best-fit coupling $\textsl{g}=C_X^{\rm bf} \times M_X$ for $X=S,V$ in the $(|\delta|,M_X)$ and $(m_\chi,M_X)$ planes, respectively.
As in the endothermic case, the small values of $C_S^{\rm bf}$ near the onset of the signal preference allow for scalar mediator masses as large as $M_S\simeq 10^{6}$~GeV while maintaining perturbativity.
The upper bound on $M_S$ decreases with increasing $|\delta|$ and $m_\chi$, reaching $M_S\lesssim 70$, $40$ and $10$~TeV at $m_\chi=100$~TeV for $|\delta|=300$, $500$ and $750$~keV, respectively. The corresponding bounds on $M_V$ are lower by a factor of $2.5$.

\begin{figure*}[t]
  \centering
  \includegraphics[width=0.49\textwidth]{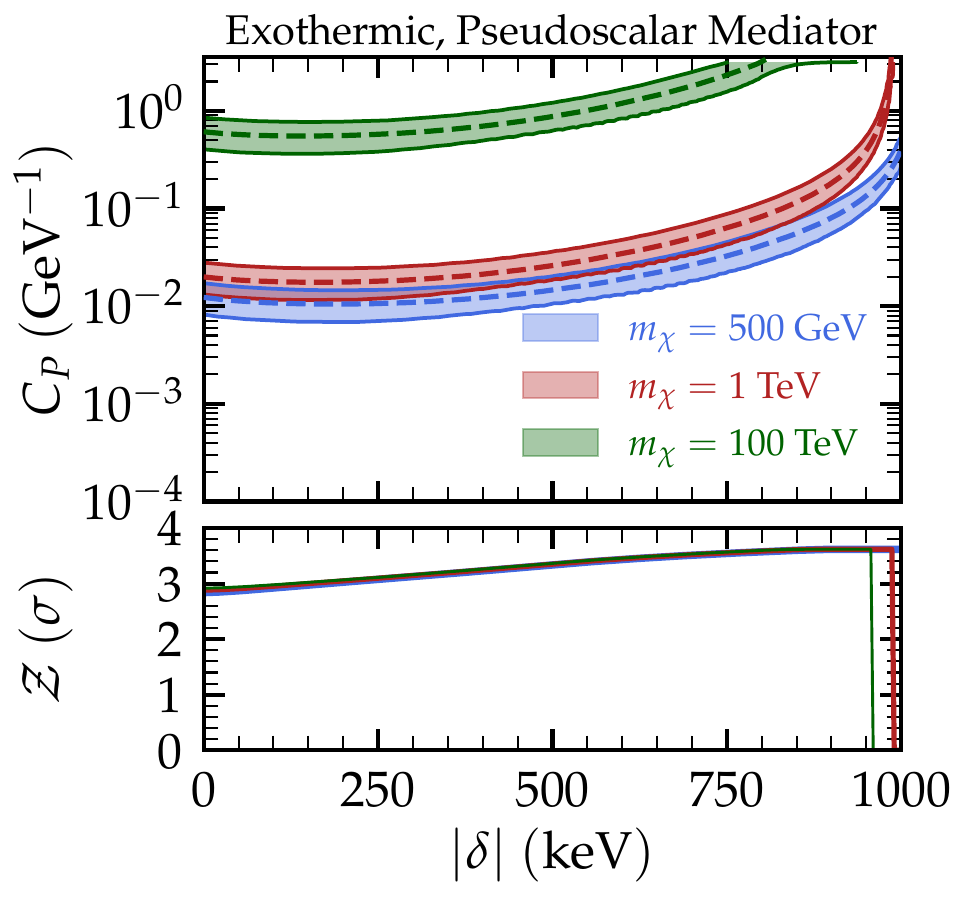}\hfill
  \includegraphics[width=0.49\textwidth]{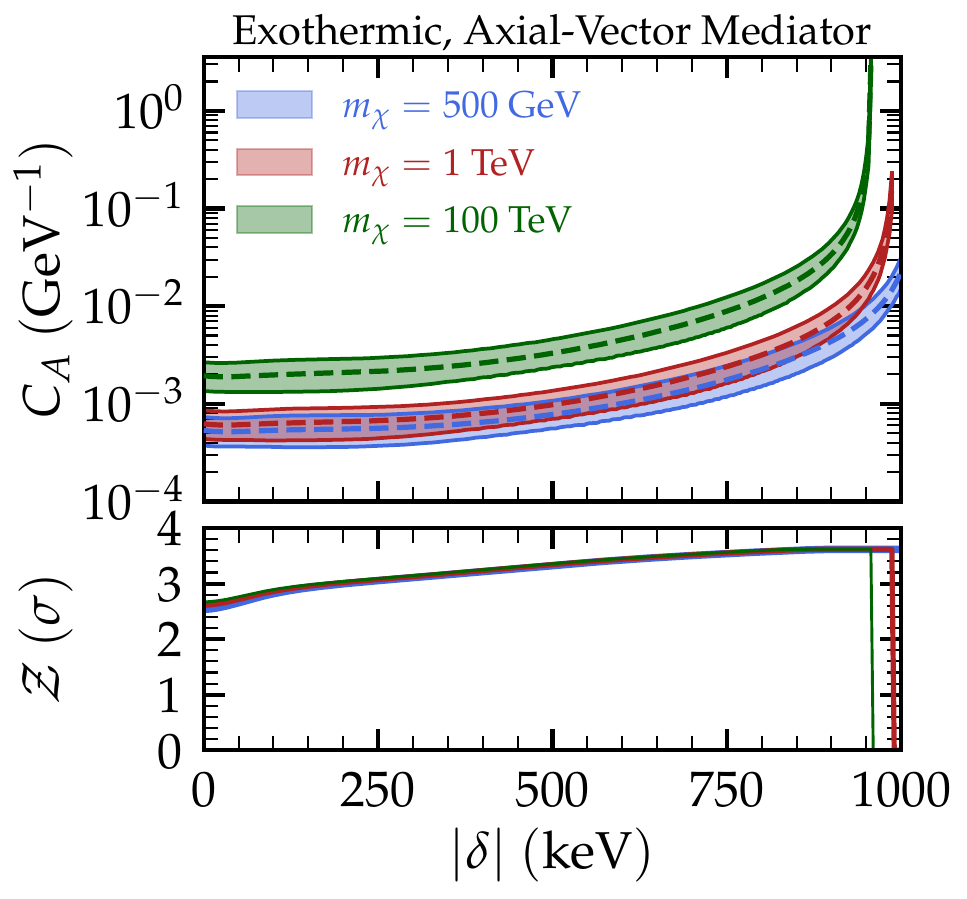}
  \caption{Same as Fig.~\ref{fig:exo_delta}, for a heavy pseudoscalar (left) and a heavy axial-vector (right) mediator.}
  \label{fig:exo_PA_delta}
\end{figure*}

\begin{figure*}[t]
  \centering
  \includegraphics[width=0.49\textwidth]{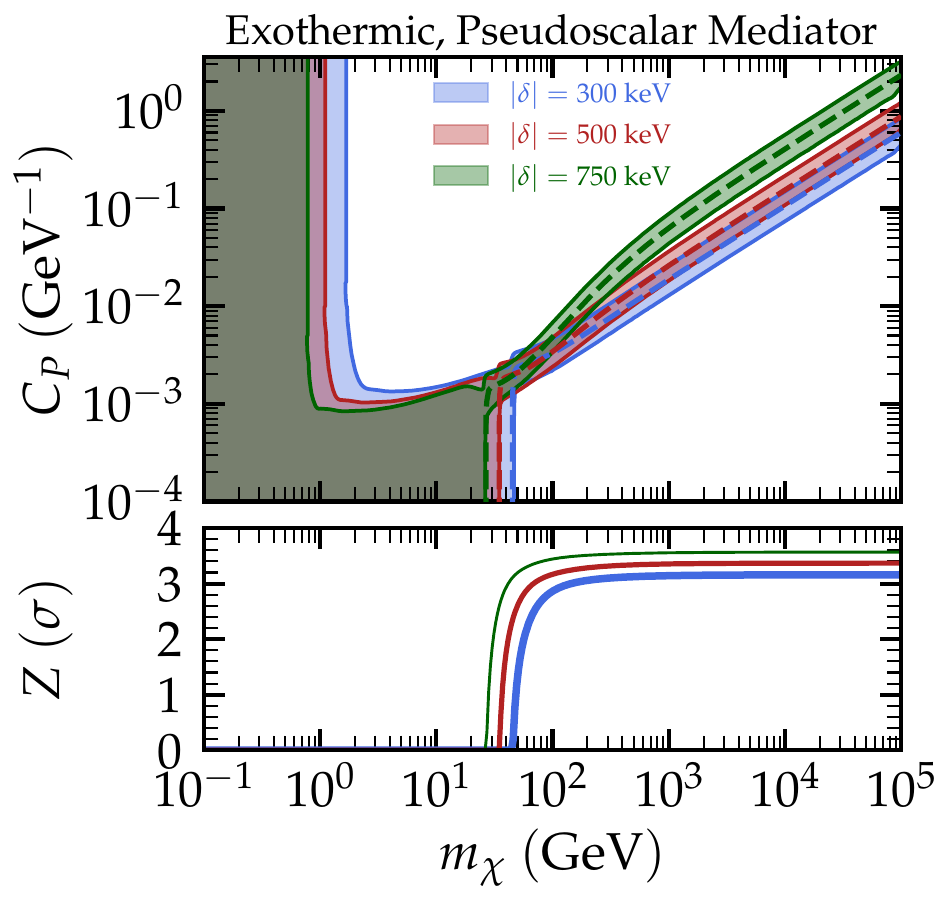}\hfill
  \includegraphics[width=0.49\textwidth]{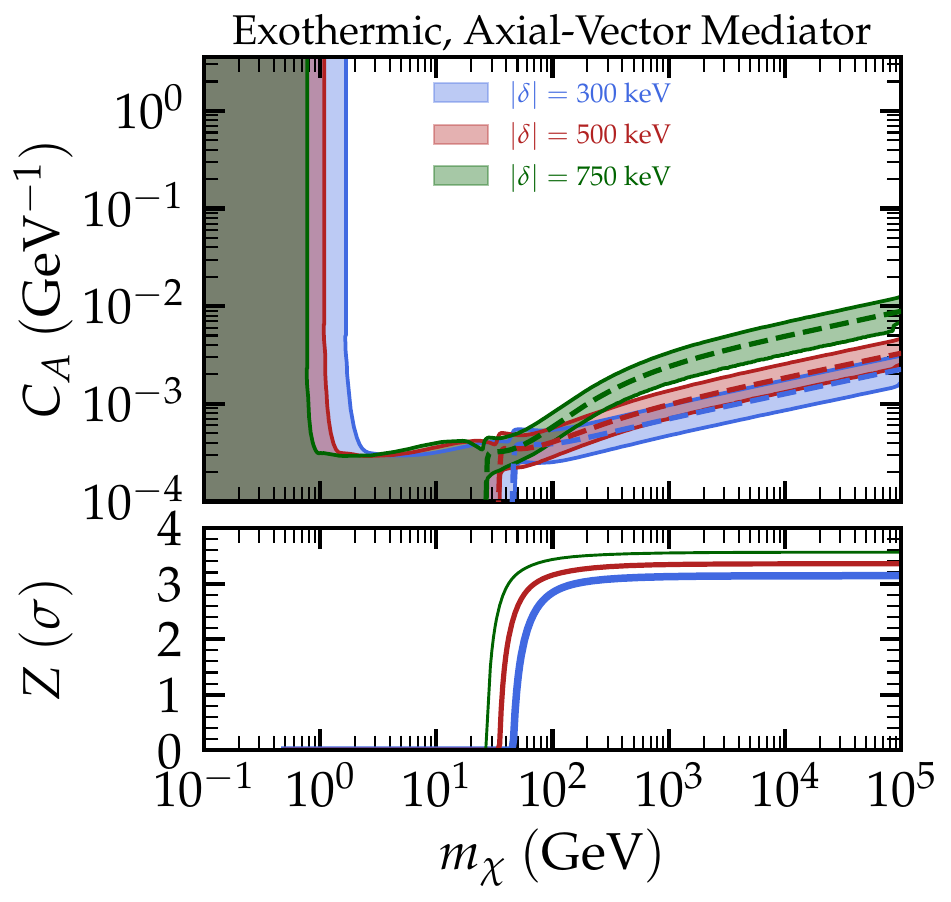}
  \caption{Same as Fig.~\ref{fig:exo_mass}, for a heavy pseudoscalar (left) and a heavy axial-vector (right) mediator.}
  \label{fig:exo_PA_mass}
\end{figure*}

\begin{figure*}[t]
  \centering
  \includegraphics[width=\textwidth]{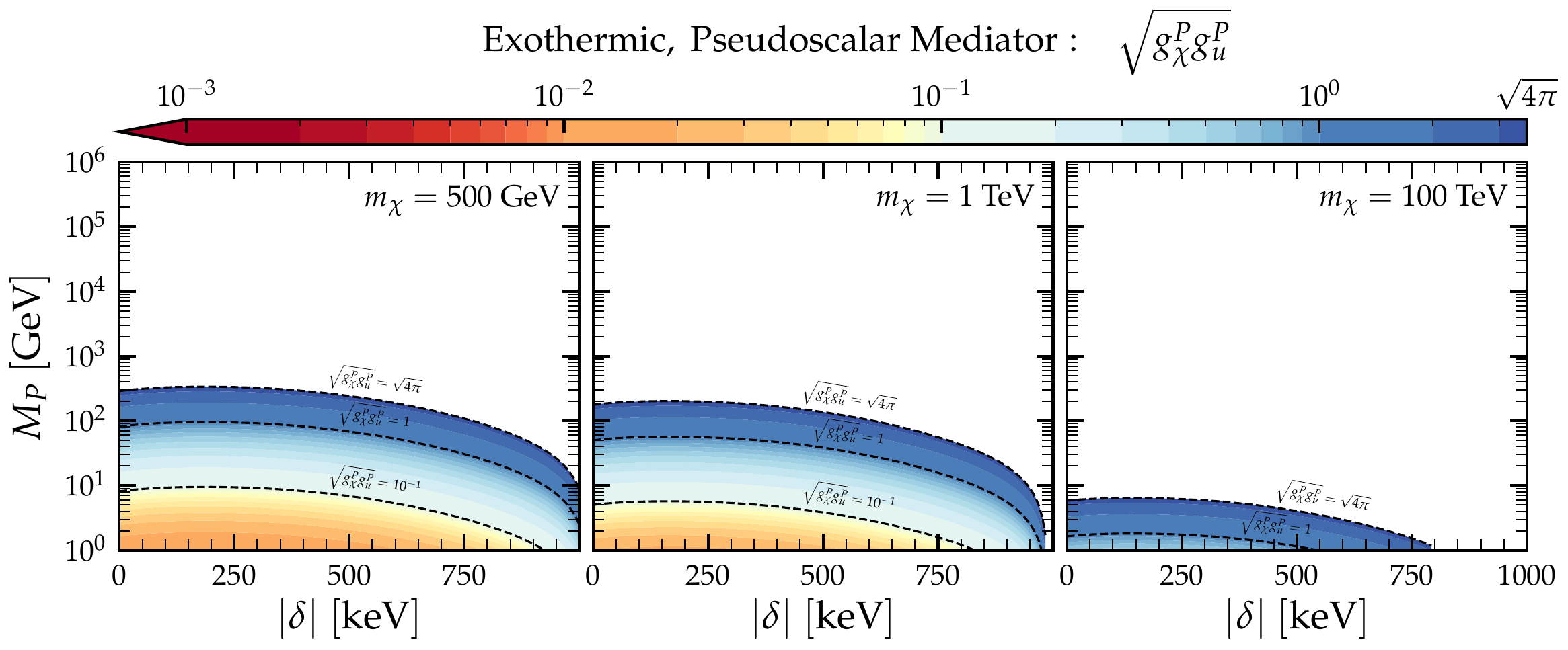}\\[6pt]
  \includegraphics[width=\textwidth]{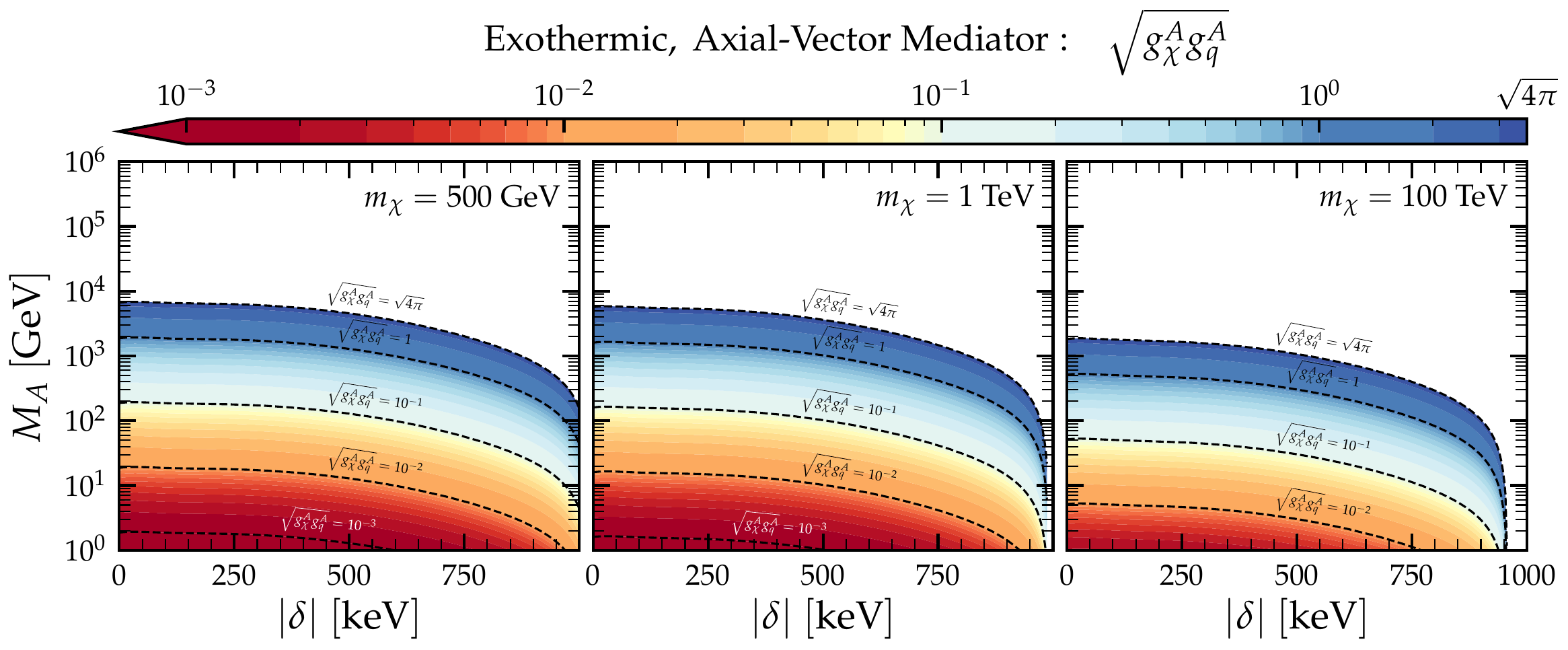}
  \caption{Same as Fig.~\ref{fig:exo_bestfit_delta}, for a heavy pseudoscalar (upper row), with $\textsl{g}=\sqrt{\textsl{g}^P_\chi \textsl{g}^P_u}$, and a heavy axial-vector (lower row), with $\textsl{g}=\sqrt{\textsl{g}^A_\chi \textsl{g}^A_q}$. The local significance $\mathcal{Z}$ grows slowly with $|\delta|$ for all three DM masses, from $\mathcal{Z} \simeq 2.9\sigma$ ($2.6\sigma$) at $|\delta| = 0$ to $3.6\sigma$ just below the cutoff, for the pseudoscalar (axial-vector) mediator.}
  \label{fig:exo_PA_bestfit_delta}
\end{figure*}

\begin{figure*}[t]
  \centering
  \includegraphics[width=\textwidth]{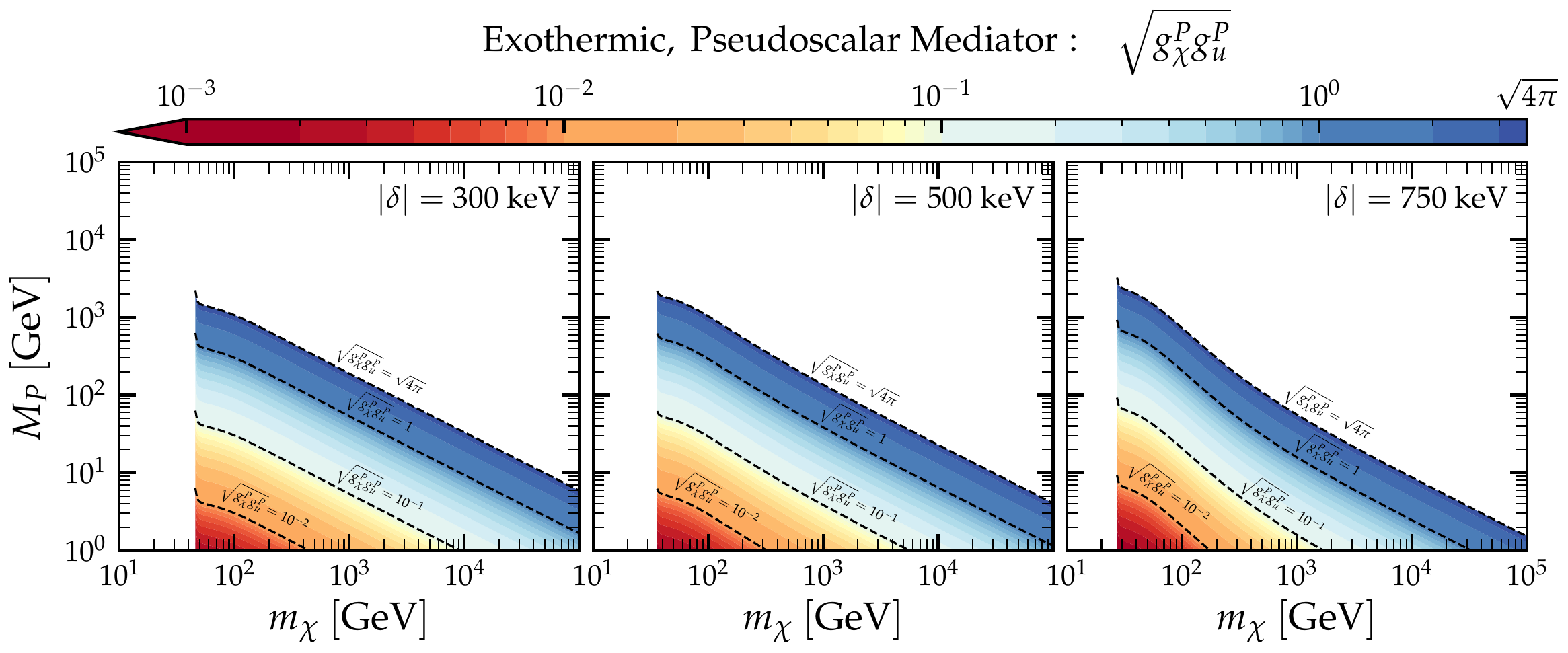}\\[6pt]
  \includegraphics[width=\textwidth]{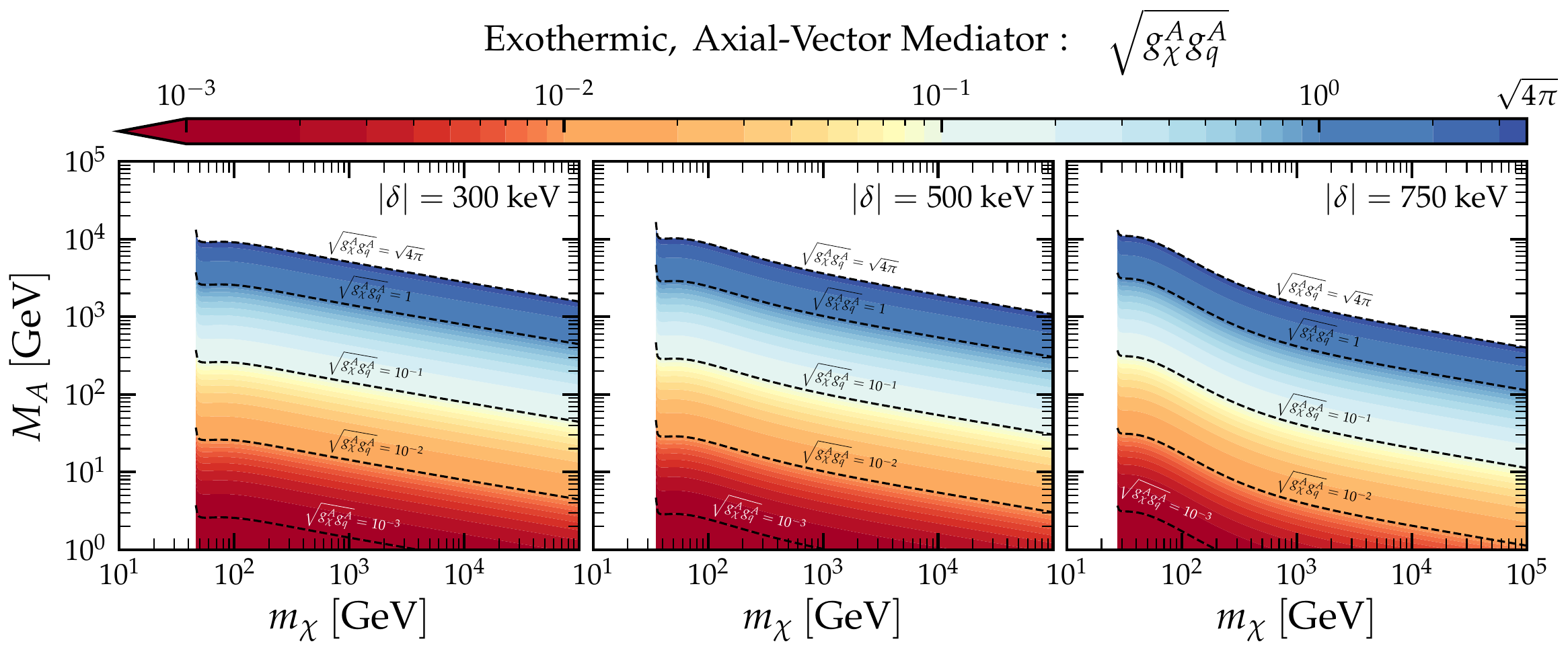}
  \caption{Same as Fig.~\ref{fig:exo_bestfit_mass}, for a heavy pseudoscalar (upper row), with $\textsl{g}=\sqrt{\textsl{g}^P_\chi \textsl{g}^P_u}$, and a heavy axial-vector (lower row), with $\textsl{g}=\sqrt{\textsl{g}^A_\chi \textsl{g}^A_q}$. As in  Fig. \ref{fig:exo_bestfit_mass} the local significance $\mathcal{Z}$ is almost constant for $m_\chi \gtrsim 300$~GeV, with $\mathcal{Z} \simeq 3.1\sigma$, $3.4\sigma$ and $3.6\sigma$ for $|\delta| = 300$, $500$ and $750$~keV, respectively.}
  \label{fig:exo_PA_bestfit_mass}
\end{figure*}

The pseudoscalar and axial-vector results are shown in Figs.~\ref{fig:exo_PA_delta}-\ref{fig:exo_PA_bestfit_mass}. The kinematic boundaries follow the scalar and vector cases with small shifts, since the cutoff implied by Eq.~\eqref{eq:delta_up_exo} is now set by $^{131}$Xe. Specifically, the latter moves to $|\delta|_{\rm up}\simeq 957$ and $990$~keV for $m_\chi=100$ and $1$~TeV, respectively, that is, about $13$~keV below the coherent case (Fig.~\ref{fig:exo_PA_delta}). In  the scan over $m_\chi$ shown in Fig.~\ref{fig:exo_PA_mass}, the threshold changes only slightly, namely to $1.7$, $1.1$ and $0.8$~GeV. As discussed previously, the spin-dependent recoil spectra extend to high recoil energies even for $\delta=0$, allowing for a DM interpretation of the high-recoil LZ event across the entire range of mass splittings considered. The local significance obtained in this framework is $\mathcal{Z}\simeq 2.9\sigma$ (pseudoscalar) and $2.6\sigma$ (axial-vector) at $\delta=0$, and rises to $3.6\sigma$ close to $|\delta|_{\rm up}$. As before, the scan over $m_\chi$ results in upper limits for light DM and two-sided bands for $m_\chi\gtrsim 30$--$50$~GeV. Finally, for heavy DM the local significance saturates at $\mathcal{Z}\simeq 3.1$--$3.6\sigma$, and grows with $|\delta|$.

As anticipated, the relative strength of the best-fit couplings follows the same order as before. The allowed band for $C_A$ lies more than an order of magnitude above that for $C_S$, and for TeV-scale DM the band for $C_P$ is again more than an order of magnitude above that for $C_A$. Since $C_P^{\rm bf}$ grows faster with $m_\chi$ than $C_A^{\rm bf}$, this gap widens with increasing DM mass, and at $m_\chi=100$~TeV we find $C_P\simeq 0.6$--$2.3~\mathrm{GeV}^{-1}$. For lighter DM, e.g., $m_\chi\simeq 30$--$100$~GeV, the difference is less pronounced with $C_P\simeq(1.5$--$5)\times10^{-3}~\mathrm{GeV}^{-1}$ and $C_A\simeq(3$--$6)\times10^{-4}~\mathrm{GeV}^{-1}$.

Figures~\ref{fig:exo_PA_bestfit_delta} and \ref{fig:exo_PA_bestfit_mass} show the corresponding best-fit coupling $\textsl{g}=C_X^{\rm bf} \times M_X$ for $X=P,A$ in the $(|\delta|,M_X)$ and $(m_\chi,M_X)$ planes, respectively.
In the scan over $\delta$, perturbativity allows $M_P\lesssim 340$ and $200$~GeV for $m_\chi=500$~GeV and $1$~TeV, respectively, and only a few GeV for $m_\chi=100$~TeV, where the perturbative region closes for $|\delta|\gtrsim 800$~keV. In the scan over $m_\chi$, perturbativity allows $M_A\simeq 10$~TeV near the onset of the signal preference, with the upper bound decreasing to $M_A\simeq 0.4$--$1.6$~TeV at $m_\chi=100$~TeV for the benchmark mass splittings considered. For the pseudoscalar mediator, $M_P$ reaches a few TeV only for light DM, $m_\chi\lesssim 100$~GeV.

\subsubsection{SM mediators: Higgs and $Z$ bosons}
\label{sec:results_exo_SM}

\begin{figure*}[t]
  \centering
  \includegraphics[width=\textwidth]{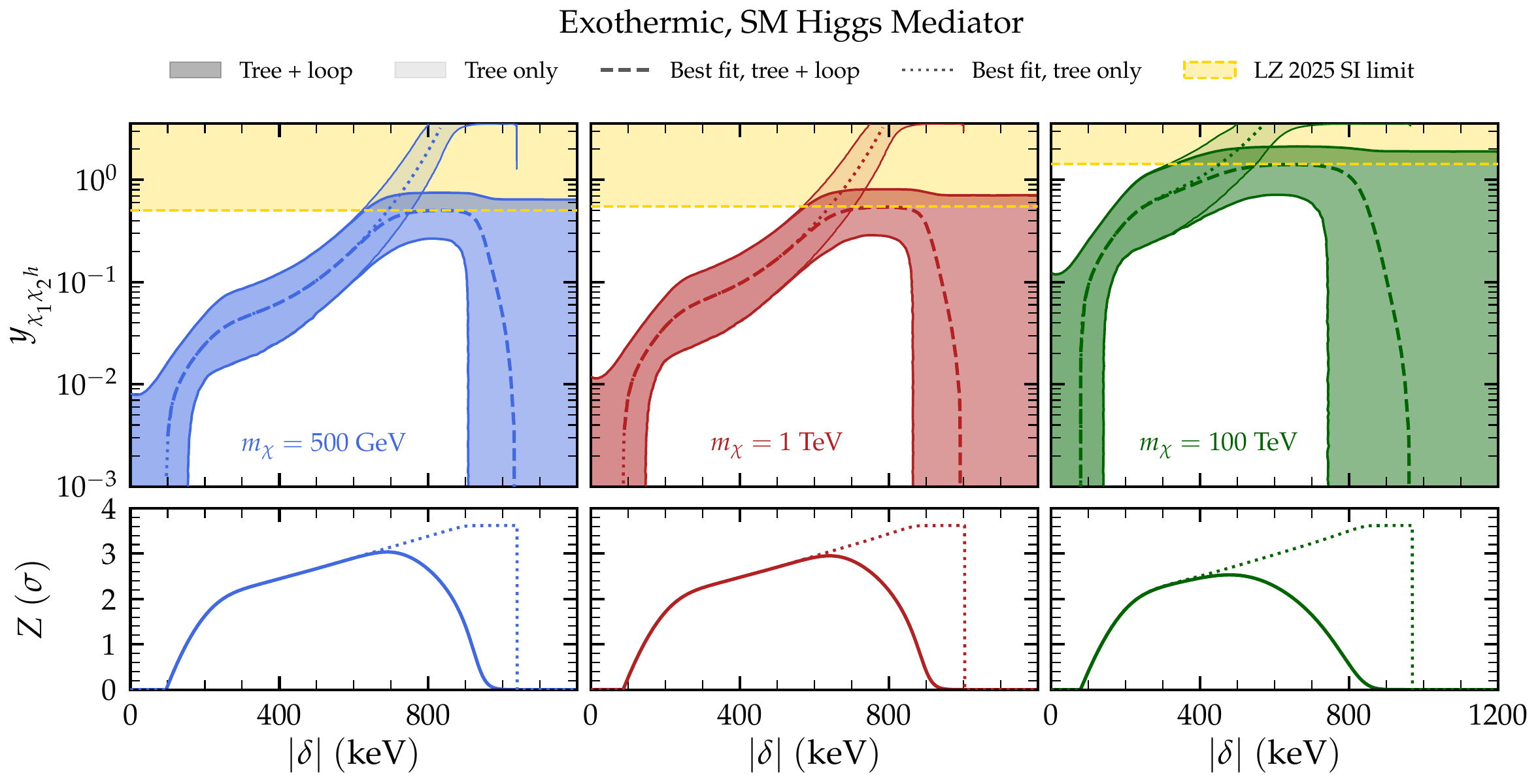}\hfill
  \includegraphics[width=\textwidth]{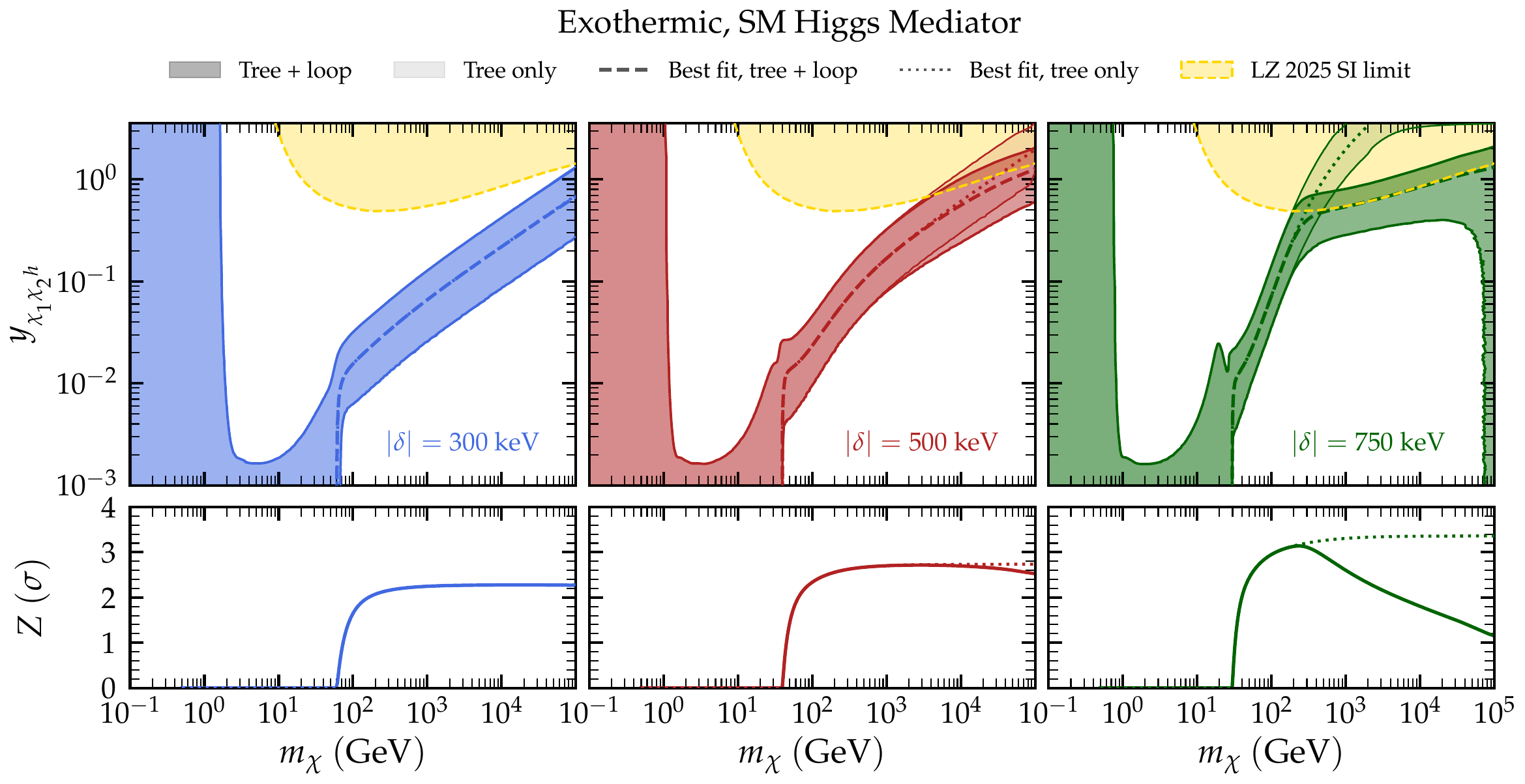}
  \caption{Same as Fig.~\ref{fig:endo_higgs}, for exothermic scattering, as a function of $|\delta|$ for $m_\chi=500$~GeV, $1$~TeV and $100$~TeV (upper panel) and as a function of $m_\chi$ for $|\delta|=300$, $500$ and $750$~keV (lower panel).}
  \label{fig:exo_higgs}
\end{figure*}

Turning to the SM Higgs boson-mediated scenario, in Fig.~\ref{fig:exo_higgs} we present the $90\%$ CL confidence regions and the best-fit Yukawa coupling in the $(|\delta|,y_{\chi_1\chi_2h})$ and $(m_\chi,y_{\chi_1\chi_2h})$ planes in the upper and lower panels, respectively. As in the endothermic case, the kinematic boundaries coincide with those of the scalar mediator.  Within this scenario, the data favor a DM interpretation of the high-recoil LZ event for $|\delta|\gtrsim 80$--$100$~keV and $m_\chi\gtrsim 30$--$60$~GeV, with the local significance reaching $\mathcal{Z}\simeq 3.6\sigma$ close to $|\delta|_{\rm up}$ (tree-level calculation). The best-fit Yukawa coupling increases with $|\delta|$ and, in the heavy DM limit scales approximately as $m_\chi^{1/2}$, ranging from $y_{\chi_1\chi_2h}\simeq(1.5$--$7)\times10^{-2}$ at $m_\chi=100$~GeV to $\mathcal{O}(1)$ in the TeV mass range. It eventually exceeds the perturbative limit for $|\delta|\gtrsim 830$, $780$ and $570$~keV at $m_\chi=500$~GeV, $1$~TeV and $100$~TeV, respectively, and for $m_\chi\gtrsim 2$~TeV at $|\delta|=750$~keV. Exothermic Higgs-mediated scattering can therefore accommodate the observed event with perturbative couplings for electroweak-scale DM and moderate mass splittings.

As in the endothermic case, the loop-induced elastic contribution is important only at large couplings. For $|\delta|\lesssim 670$, $620$ and $410$~keV at $m_\chi=500$~GeV, $1$~TeV and $100$~TeV, respectively, the results with and without loops coincide. At larger mass splittings the best-fit coupling saturates at $y_{\chi_1\chi_2h}\simeq 0.5$, $0.5$ and $1.3$, and the local significance reaches its maximum of $\mathcal{Z}\simeq 3.0$, $2.9$ and $2.5\sigma$ at $|\delta|\simeq 690$, $640$ and $480$~keV, respectively. It then drops to zero close to $|\delta|_{\rm up}$, while beyond that point the elastic contribution alone gives the upper limit $y_{\chi_1\chi_2h}\lesssim 0.59$, $0.67$ and $1.8$. In the scan over $m_\chi$, the loop contribution has no visible effect for $|\delta|=300$~keV, and lowers $\mathcal{Z}$ only slightly for $|\delta|=500$~keV, from $2.7\sigma$ to $2.5\sigma$ at $m_\chi=100$~TeV. For $|\delta|=750$~keV, where larger couplings are required, $\mathcal{Z}$ reaches $3.1\sigma$ at $m_\chi\simeq 250$~GeV and then decreases to $1.2\sigma$ at $100$~TeV, compared with $3.4\sigma$ at tree level. The LZ limit~\cite{LZ:2024zvo} indicated by the yellow shaded region, excludes the tree level best fit above $|\delta|\simeq 690$, $645$ and $460$~keV for the three benchmark masses, while the best fit including loop corrections remains at or just below it. Exothermic Higgs-mediated scattering thus still accommodates the observed event with $\mathcal{Z}\simeq 3\sigma$ for electroweak-scale DM.

\begin{figure}[ht!]
  \centering
  \includegraphics[width=0.6\textwidth]{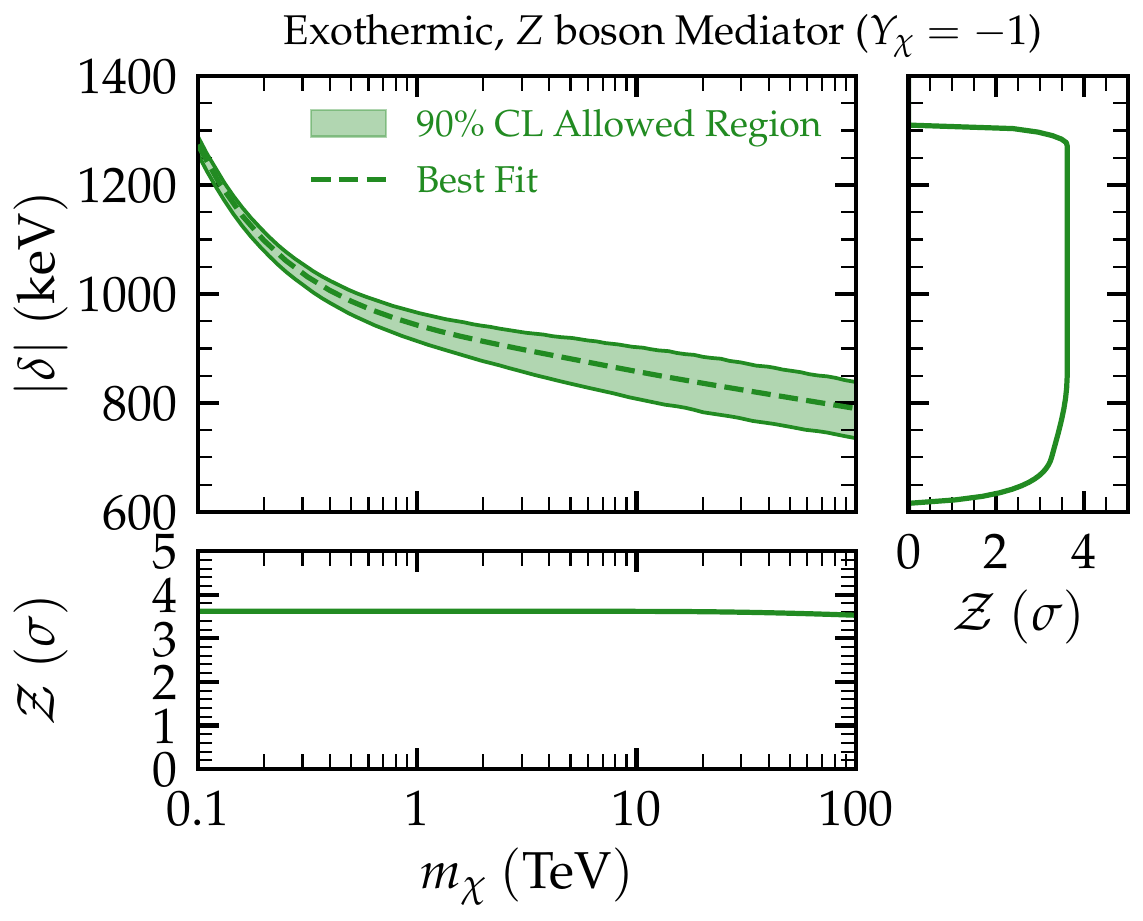}
  \caption{Same as Fig.~\ref{fig:endo_Z}, for exothermic scattering.}
  \label{fig:exo_Z}
\end{figure}

Finally, Fig.~\ref{fig:exo_Z} shows the $90\%$ CL confidence region for exothermic scattering mediated by the $Z$ boson. The allowed region forms a narrow band just below the endpoint $|\delta|_{\rm up}$. Unlike in the endothermic case, it remains open over the entire mass range considered. The best-fit splitting lies $40$--$60$~keV below the endpoint for $m_\chi\simeq 0.1$--$1$~TeV, and decreases from $|\delta|\simeq 1.27$~MeV at $m_\chi=100$~GeV to $0.94$~MeV at $1$~TeV and $0.79$~MeV at $100$~TeV. For $m_\chi\lesssim 10$~TeV, the entire signal falls within the highest $S1_c$ slice ($k=3$), and the local significance reached is $\mathcal{Z}\simeq 3.6\sigma$. For heavier DM, a fraction of the signal falls within the intermediate slice (about $25\%$ at $100$~TeV), and consequently $\mathcal{Z}$ gradually decreases to $3.5\sigma$ at $100$~TeV.
The exothermic $Z$-mediated interpretation thus selects a narrow strip with $|\delta|\simeq 0.7$--$1.3$~MeV. As in the endothermic case, the loop-induced elastic contribution affects this result only negligibly.

\FloatBarrier
\newpage
\FloatBarrier

\section{Conclusions}
\label{sec:conclusions}

The LZ Collaboration has reported a single isolated nuclear recoil event, LZ230616, at $T_\mathcal{N}\simeq 248$~keV, with no corresponding excess at lower recoil energies. In this work we studied whether this event can be explained by a spin-1/2 WIMP that scatters off xenon nuclei through a heavy BSM scalar, pseudoscalar, vector or axial-vector mediator. We considered elastic, endothermic and exothermic scattering, and also the cases where the inelastic transition is mediated by the SM Higgs or $Z$ boson. For each case we built a binned likelihood from the public LZ data and derived $90\%$ CL confidence regions relying on the Feldman-Cousins method. 

The kinematics of WIMP-nucleus scattering play a central role in interpreting our results. For instance, in the elastic case, every WIMP capable of producing a recoil at $248$~keV can also induce lower-energy recoils. Conversely, slower WIMPs contribute exclusively to the lower-energy part of the spectrum. This may lead to an excess of low-energy events, incompatible with the LZ data particularly for coherent interactions. In contrast, inelastic scattering suppresses low-energy recoils, which require WIMP speeds close to $v_\mathrm{max}$ and are kinematically forbidden below $T^-_\mathcal{N}(v_\mathrm{max})$. This naturally shifts the signal toward higher recoil energies, where the expected background is small.

For elastic scattering, the scalar and vector interactions yield steeply falling recoil spectra with a dip near $100$~keV due to the spin-independent nuclear form factor associated with the nuclear-$M$ response. The data show no preference for a DM signal at any DM mass, and hence neither interaction can account for the observed high-recoil LZ event. The most stringent bounds, $C_S\simeq 3.5\times10^{-6}~\mathrm{GeV}^{-1}$ and $C_V\simeq 9\times10^{-6}~\mathrm{GeV}^{-1}$, are obtained for $m_\chi\simeq 40$--$50$~GeV. In contrast, the pseudoscalar and axial-vector interactions yield considerably flatter recoil spectra. For these interactions, the data favor a DM interpretation of the LZ230616 event over the background-only hypothesis for $m_\chi\gtrsim 80$ and $90$~GeV, with local significances reaching up to $2.9\sigma$ and $2.6\sigma$, respectively.

We find that inelastic scattering can account for the observed event for all four mediators, with local significances reaching up to $3.6\sigma$. In particular, for endothermic scattering, the signal is kinematically allowed only below a cutoff, $\delta_{\rm up}\simeq 357$--$426$~keV for spin-independent interactions (scalar and vector) and $347$--$413$~keV for spin-dependent interactions (axial-vector and pseudoscalar), for DM masses between $500$~GeV and $100$~TeV. At fixed mass splitting, scattering also requires a minimum DM mass, ranging from $0.26$~TeV at $\delta=300$~keV to $1.3$~TeV at $\delta=400$~keV for spin-independent scattering, and reaching up to $2.5$~TeV for spin-dependent scattering. The highest local significance is attained close to the kinematic cutoff, where the entire signal falls within the $S1_c$ slice containing the high-recoil LZ event. In contrast, exothermic scattering is not subject to an intrinsic kinematic upper bound on $|\delta|$, and the data favor a DM interpretation of the observed event for mass splittings up to nearly $1$~MeV and DM masses as low as $30$--$60$~GeV. For the scalar and vector mediators, such an interpretation requires $|\delta|\gtrsim 80$--$100$~keV in both inelastic scenarios. For the spin-dependent interactions, however, the data favor a DM interpretation across the entire kinematically accessible range of mass splittings considered.

Mapping the best-fit effective couplings onto the couplings and masses of the underlying mediators indicates that the perturbativity requirement allows scalar and vector mediator masses to be  as large as $10^{5}$--$10^{6}$~GeV, while the axial-vector mediator mass can reach approximately $10$~TeV. More stringent upper bounds are obtained for the pseudoscalar mediator due to the additional suppression of its cross section. In this case, mediator masses of up to a few TeV are allowed only for light DM, with the upper bound decreasing to a few GeV at $m_\chi=100$~TeV.

For interactions mediated by SM bosons, the couplings to quarks are fixed. In the Higgs-mediated scenario, endothermic scattering near the kinematic cutoff requires a non-perturbative Yukawa coupling. Restricting the coupling to the perturbative regime, the local significance reaches only $2.1$--$2.6\sigma$. Exothermic Higgs-mediated scattering, on the other hand, can account for the observed event with perturbative couplings for electroweak-scale DM and moderate mass splittings. 
An important constraint in this case arises from loop-induced elastic scattering mediated by the Higgs boson, see Appendix~\ref{app:loop_h}. Incorporating the latter into the statistical analysis, we find that the allowed parameter space in the larger coupling regime turns out to be disfavored for both the endothermic and exothermic cases. Consequently, the maximum local significance achieved, drops to $1.6$--$2.0\sigma$ for the endothermic case and to $2.5$--$3.1\sigma$ for the exothermic case.  Constraints from previous DM elastic  searches by the LZ, XENONnT and PandaX-4T Collaborations become relevant,  ruling out additional high coupling parameter space. 
For the $Z$ boson-mediated scenario, endothermic scattering yields a closed confidence region with $0.3\lesssim m_\chi\lesssim 90$~TeV and $\delta\simeq 310$--$395$~keV, with a local significance reaching $3.4\sigma$. In contrast, exothermic scattering yields a narrow allowed band with $|\delta|\simeq 0.7$--$1.3$~MeV, extending over the entire DM mass range considered. Loop-induced elastic scattering mediated by $Z$-boson occurs as well, see e.g., the discussion in Appendix~\ref{app:loop_Z}. However, the constraint arising from its contribution is negligibly small and does not modify the allowed parameter space. Additionally, the  constraints from the past searches by LZ, XENONnT and PandaX-4T collaborations also do not rule out any part of the allowed parameter space.

While we have validated our approach against the official LZ result for endothermic scattering through $\mathcal{O}_1^s$, finding reasonable agreement, we should stress that our analysis is subject to certain limitations arising from the limited information publicly available. In particular, we rely on a binned projection of the LZ data, adopt a fixed background expectation, and map the $S1_c$ slices onto recoil energy intervals along the NR median. Moreover, the statistical significances reported in this work are local, and the corresponding global significances are expected to be lower. The results for inelastic scattering are particularly sensitive to the high-velocity tail of the DM velocity distribution, and hence to the adopted values of $v_\mathrm{esc}$ and $v_\mathrm{lab}$. The exothermic scenario further requires a sufficiently long-lived heavier state $\chi_1$ to constitute a sizable fraction of the present-day DM halo.

Given that LZ230616 is an isolated event, its origin cannot be unambiguously established with the currently available data. Future data from LZ, complemented by independent measurements from other xenon-based experiments, such as XENONnT and PandaX, will be crucial in testing the parameter space identified in this work. The different interactions considered here predict distinct recoil spectra, particularly in terms of the relative event populations at low and high recoil energies. The observation of additional high-recoil events, or their continued absence with increasing exposure, could therefore help discriminate between elastic, endothermic and exothermic scattering, as well as between the different underlying interaction mechanisms.

\acknowledgments

The authors acknowledge the utilization of AI (Claude and ChatGPT) for numerical computations and cross checks. D.K.P. acknowledges support from the European Union’s Horizon Europe research and innovation programme under the Marie Skłodowska‑Curie Actions grant agreement No.~101198541 (neutrinoSPHERE). D.K.P. benefits from the scientific environment of the Cluster of Excellence "Quantum Universe" funded by the Deutsche Forschungsgemeinschaft (DFG, German Research Foundation) under Germany’s Excellence Strategy (EXC 2121 “Quantum Universe”-390833306).

\appendix
\section{Loop-induced elastic scattering involving $Z$ and Higgs bosons}
\label{app:loop}

In the Higgs and $Z$ boson mediated scenarios discussed in Sec.~\ref{subsec:xsec}, the DM couples to the mediator only through the off-diagonal vertex $\bar\chi_2\,\Gamma\,\chi_1$. At the tree level this gives rise only to the inelastic process $\chi_1\,\mathcal{N}\to\chi_2\,\mathcal{N}$. However, at the loop level, two such vertices exist with an internal $\chi_2$ line that also induce the elastic process $\chi_1\,\mathcal{N}\to\chi_1\,\mathcal{N}$, as shown in Figs.~\ref{fig:loop_higgs} and \ref{fig:loop_Z}. The contributions of these loops have been  adopted from Ref.~\cite{Berlin:2015ymu}. For both mediators the loops give momentum-independent, spin-independent couplings $c_N$ ($N=p,n$) for $\chi_1\,\mathcal{N}\to\chi_1\,\mathcal{N}$. The loop-induced differential cross section then reads
\begin{equation}
\label{eq:xsec_loop}
\frac{\d\sigma^{\rm loop}_{\chi\mathcal{N}}}{\d T_\mathcal{N}} = \frac{2\, m_\mathcal{N}}{(2J+1)\, v^2} \sum_{N,N'} c_N\, c_{N'}\, W^{NN'}_{M}(q)\,,
\end{equation}
with $\delta=0$ in $v_\mathrm{min}$. Since the elastic and inelastic processes have different final states, they do not interfere, and the total rate is
\begin{equation}
\label{eq:rate_total}
\frac{\d R}{\d T_\mathcal{N}} = \left[\frac{\d R}{\d T_\mathcal{N}}\right]^{X}_{\chi\mathcal{N}} + \left[\frac{\d R}{\d T_\mathcal{N}}\right]^{\rm loop}_{\chi\mathcal{N}}\,, \qquad X = h, Z\,.
\end{equation}
For the heavy quarks $Q=c,b,t$ we use $m_c=1.27$~GeV, $m_b=4.18$~GeV and $m_t=172.57$~GeV.

\subsection{Higgs boson}
\label{app:loop_h}

\begin{figure}[h!]
  \centering
  \begin{subfigure}[b]{0.32\textwidth}\centering
    \includegraphics[width=\textwidth]{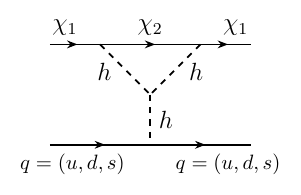}\caption{}\label{fig:loop_a}
  \end{subfigure}\hfill
  \begin{subfigure}[b]{0.26\textwidth}\centering
    \includegraphics[width=\textwidth]{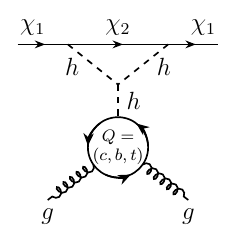}\caption{}\label{fig:loop_b}
  \end{subfigure}\hfill
  \begin{subfigure}[b]{0.26\textwidth}\centering
    \includegraphics[width=\textwidth]{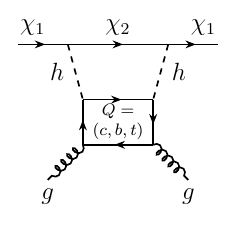}\caption{}\label{fig:loop_c}
  \end{subfigure}
  \caption{Loop-induced elastic $\chi_1\,\mathcal{N}\to\chi_1\,\mathcal{N}$ scattering in the Higgs boson mediated scenario: (a) triangle with the trilinear Higgs coupling, attached to a light quark, (b) the same triangle attached to gluons through a heavy quark loop, and (c) box with two Higgs bosons attached to a heavy quark loop.}
  \label{fig:loop_higgs}
\end{figure}

The relevant Feynman diagrams leading to loop-induced Higgs-mediated elastic WIMP-nucleus scattering are shown in Fig.~\ref{fig:loop_higgs}. In this case the coupling is $c_N = c^{(a+b)}_N + c^{(c)}_N$. Diagrams (a) and (b) share the same DM triangle and differ only in the nucleon matrix element. Light quarks enter through $f^{(N)}_{Tq}$ and heavy quarks through Eq.~\eqref{eq:fTG}, so that
\begin{equation}
\label{eq:c_ab}
c^{(a+b)}_N = \frac{3\, y_{\chi_1\chi_2h}^2\, m_\chi\, m_N}{16\pi^2\, v_h^2} \Big(\sum_{q=u,d,s} f^{(N)}_{Tq} + \sum_{Q=c,b,t} f^{(N)}_{TQ}\Big) \int_0^1 \d x\, \frac{x(1+x)}{\mathcal{D}_h(x)}\,, \qquad
\mathcal{D}_h(x) = x\, m_h^2 + (1-x)^2 m_\chi^2\,.
\end{equation}
The box diagram (c) couples to gluons through the heavy quark loop,
\begin{equation}
\label{eq:c_c}
c^{(c)}_N = -\frac{y_{\chi_1\chi_2h}^2\, m_\chi\, m_N\, f^{(N)}_{TG}}{72\pi^2} \sum_{Q=c,b,t} \frac{m_Q^2}{v_h^2} \int_0^1 \d x_1\, \d x_2\, \d x_3 \sum_{i=1}^{9} T_i\,,
\end{equation}
with
\begin{align}
T_1&=\frac{2}{\mathcal{D}_{hh}^2\xi^2}\,(x_1-1)x_1(x_2-1)x_3^2\,,\nonumber\\
T_2&=\frac{1}{\mathcal{D}_{hh}^2\xi^3}\,(x_1-1)x_1(x_2-1)x_3^2\big[2x_1(x_1-1)(x_3-1)+x_2x_3\big]\,,\nonumber\\
T_3&=\frac{3}{2\mathcal{D}_{hh}^2\xi^4}\,(x_1-1)^2x_1^2(x_2-1)x_2(x_3-1)x_3^3\,,\nonumber\\
T_4&=\frac{4m_Q^2}{3\mathcal{D}_{hh}^3\xi^2}\,\big(3(x_1-1)x_1+2\big)(x_2-1)(x_3-1)x_3^2\,,\nonumber\\
T_5&=\frac{2m_Q^2}{3\mathcal{D}_{hh}^3\xi^3}\,(x_2-1)(x_3-1)x_3^2\nonumber\\
&\quad\times\Big\{x_3\big[(x_1-1)x_1\big((1-2x_1)^2+3x_2\big)+2x_2\big]+(1-2x_1)^2(x_1-1)x_1(x_3-2)\Big\}\,,\nonumber\\
T_6&=-\frac{1}{\mathcal{D}_{hh}^3\xi^4}\,(x_1-1)x_1(x_2-1)x_2(x_3-1)x_3^3\big[2m_\chi^2(x_1-1)x_1x_2x_3-m_Q^2(1-2x_1)^2(x_3-1)\big]\,,\nonumber\\
T_7&=-\frac{m_\chi^2}{\mathcal{D}_{hh}^3\xi^5}\,(x_1-1)^2x_1^2(x_2-1)x_2^3(x_3-1)x_3^5\,,\nonumber\\
T_8&=-\frac{2m_\chi^2m_Q^2}{\mathcal{D}_{hh}^4\xi^4}\,(1-2x_1)^2(x_1-1)x_1(x_2-1)x_2^2(x_3-1)^2x_3^4\,,\nonumber\\
T_9&=-\frac{m_\chi^2m_Q^2}{\mathcal{D}_{hh}^4\xi^5}\,(1-2x_1)^2(x_1-1)x_1(x_2-1)x_2^3(x_3-1)^2x_3^5\,,
\end{align}
where
\begin{equation}
\mathcal{D}_{hh}=\frac{x_2^2x_3^2}{\xi}\,m_\chi^2+(x_2-1)\,x_3\,m_h^2+(x_3-1)\,m_Q^2\,,
\qquad
\xi=x_1(x_1-1)(1-x_3)-x_3\,.
\end{equation}
Since $c_N\propto y_{\chi_1\chi_2h}^2$, the loop-induced elastic WIMP-nucleus rate scales as $y_{\chi_1\chi_2h}^4$, while the corresponding tree-level inelastic rate scales as $y_{\chi_1\chi_2h}^2$. The loop contribution therefore matters most at large Yukawa coupling. It is the only contribution beyond the kinematic cutoff $\delta_{\rm up}$ ($|\delta|_{\rm up}$), where it turns the excluded region into an upper limit on $y_{\chi_1\chi_2h}$.

\textbf{LZ spin-independent limit.} Since Eq.~\eqref{eq:xsec_loop} has the same form as standard spin-independent elastic scattering, the LZ-2025 limit (based on  LZ's WS2022+WS2024 dataset)~\cite{LZ:2024zvo} applies directly to the reference cross section $\sigma^0_{\chi N}$ of Eq.~\eqref{eq:sigma0}. LZ assumes equal couplings to protons and neutrons, while here $c_p$ and $c_n$ differ by about $3\%$. We therefore replace $c_N$ in Eq.~\eqref{eq:sigma0} by its average over xenon, $(54\,c_p + 77.3\,c_n)/131.3$. The resulting upper limit on the Yukawa coupling is
\begin{equation}
\label{eq:y_LZ}
y_{\chi_1\chi_2h} \leq \left[\frac{\sigma^{\rm LZ}_{\chi N}(m_\chi)}{\sigma^0_{\chi N}(m_\chi)\big|_{y_{\chi_1\chi_2h}=1}}\right]^{1/4},
\end{equation}
where $\sigma^{\rm LZ}_{\chi N}$ is the $90\%$ CL upper limit of Ref.~\cite{LZ:2024zvo}.

\subsection{$Z$ boson}
\label{app:loop_Z}

\begin{figure}[h!]
  \centering
  \begin{subfigure}[b]{0.30\textwidth}\centering
    \includegraphics[width=\textwidth]{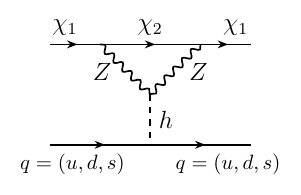}\caption{}\label{fig:loopZ_a}
  \end{subfigure}\hspace{1cm}
  \begin{subfigure}[b]{0.24\textwidth}\centering
    \includegraphics[width=\textwidth]{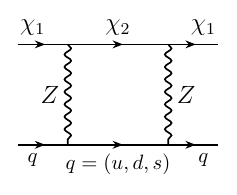}\caption{}\label{fig:loopZ_b}
  \end{subfigure}\\[8pt]
  \begin{subfigure}[b]{0.24\textwidth}\centering
    \includegraphics[width=\textwidth]{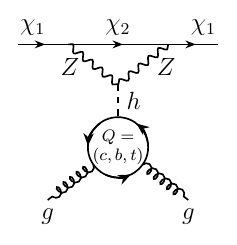}\caption{}\label{fig:loopZ_c}
  \end{subfigure}\hspace{1cm}
  \begin{subfigure}[b]{0.24\textwidth}\centering
    \includegraphics[width=\textwidth]{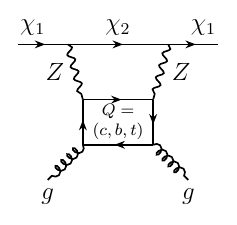}\caption{}\label{fig:loopZ_d}
  \end{subfigure}
  \caption{Loop-induced elastic $\chi_1\,\mathcal{N}\to\chi_1\,\mathcal{N}$ scattering in the $Z$ boson mediated scenario: (a) triangle with the $ZZh$ coupling, attached to a light quark, (b) box with two $Z$ bosons attached to a light quark line, (c) the same triangle as (a) attached to gluons through a heavy quark loop, and (d) box with two $Z$ bosons attached to a heavy quark loop.}
  \label{fig:loop_Z}
\end{figure}

For the $Z$ boson mediated scenario, the relevant Feynman diagrams are shown in Fig.~\ref{fig:loop_Z}. The coupling is $c_N = c^{(a+c)}_N + c^{(b)}_N + c^{(d)}_N$. The DM couples to the $Z$ boson with the vector coupling $\textsl{g}^Z_\chi$ given in Eq.~\eqref{eq:CZ}. In the loops the axial couplings of the quarks also enter, and we write them as $\textsl{g}^Z_\chi\, \textsl{g}^q_A$, with $\textsl{g}^q_A = 1/2$ for $q=u$ and $\textsl{g}^q_A = -1/2$ for $q=d,s$. For the heavy quarks we use $\textsl{g}^Q_V$ and $\textsl{g}^Q_A$, with the values of $u$ for $Q=c,t$ and of $d$ for $Q=b$. They enter through the combinations
\begin{equation}
\textsl{g}^{(\pm)}_{q,Q} = \big(\textsl{g}^Z_\chi\big)^2\left[\big(\textsl{g}^{q,Q}_V\big)^2 \pm \big(\textsl{g}^{q,Q}_A\big)^2\right].
\end{equation}
Diagrams (a) and (c) share the same DM triangle
\begin{equation}
\label{eq:c_df}
c^{(a+c)}_N = \frac{m_N\, m_Z^4\, m_\chi}{4\pi^2\, m_h^2\, v_h^4} \Big(\sum_{q=u,d,s} f^{(N)}_{Tq} + \sum_{Q=c,b,t} f^{(N)}_{TQ}\Big) \int_0^1 \d x\, \frac{1-x^2}{\mathcal{D}_Z(x)}\,, \qquad
\mathcal{D}_Z(x) = x^2 m_\chi^2 + (1-x)\, m_Z^2\,.
\end{equation}
For the box diagram (b) with a light quark line, the coupling is
\begin{equation}
\label{eq:c_e}
c^{(b)}_N = 2 m_N \Big[\sum_{q=u,d,s} f^{(N)}_{Tq}\, B_q + \frac{3}{4} \sum_{q=u,d,s} \big(q^{(N)}(2)+\bar q^{(N)}(2)\big)\, B^{(2)}_q\Big]\,,
\end{equation}
where $q^{(N)}(2)$ and $\bar q^{(N)}(2)$ are the second moments of the quark and antiquark distributions in the nucleon. At the $m_Z$ scale  we use $0.254$, $0.156$ and $0.054$ for $q=u,d,s$ in the proton, with $u$ and $d$ exchanged for the neutron. The corresponding loop functions are
\begin{align}
B_q&=\frac{\big(\textsl{g}^Z_\chi\big)^2\, m_\chi}{8\pi^2}\int_0^1\!\d x_2\int_0^{1-x_2}\!\d x_1\,(x_1+x_2-1)
\nonumber\\
&\quad\times\left\{\frac{-\textsl{g}^{(-)}_q(1+x_1)+\textsl{g}^{(+)}_q\big(\tfrac12+\tfrac{x_1}{2}-\tfrac{x_2}{2}-3x_1x_2\big)}{\mathcal{D}_{ZZ}^2}
+\frac{\textsl{g}^{(+)}_q\,m_\chi^2\,x_1^2x_2(2x_1-1)}{\mathcal{D}_{ZZ}^3}\right\},\nonumber\\
B^{(2)}_q&=\frac{\textsl{g}^{(+)}_q\,\big(\textsl{g}^Z_\chi\big)^2\, m_\chi}{4\pi^2}\int_0^1\!\d x_2\int_0^{1-x_2}\!\d x_1\,(x_1+x_2-1)\nonumber\\
&\quad\times\left\{\frac{-4x_1x_2+x_1+x_2-1}{\mathcal{D}_{ZZ}^2}+\frac{2m_\chi^2x_1^2x_2(2x_1-1)}{\mathcal{D}_{ZZ}^3}\right\},
\end{align}
with $\mathcal{D}_{ZZ}=x_1^2m_\chi^2+(1-x_1-x_2)\,m_Z^2$. 

Finally, the box diagram (d) couples to gluons through the heavy quark loop
\begin{equation}
\label{eq:c_g}
c^{(d)}_N = -\frac{m_N\, f^{(N)}_{TG}\, \big(\textsl{g}^Z_\chi\big)^2\, m_\chi}{72\pi^2} \sum_{Q=c,b,t} \int_0^1 \d x_1\, \d x_2\, \d x_3 \sum_{i=1}^{7} H_i\,,
\end{equation}
with
\begin{align}
H_1&=\frac{\textsl{g}^{(+)}_Q}{\mathcal{D}_{QZ}^2\xi^2}\,(x_1-1)x_1(x_2-1)x_3^2\,,\nonumber\\
H_2&=-\frac{\textsl{g}^{(+)}_Q}{\mathcal{D}_{QZ}^2\xi^3}\,(x_1-1)x_1(x_2-1)x_3^2\big[x_2x_3-x_1(x_1-1)(x_3-1)\big]\,,\nonumber\\
H_3&=\frac{2m_Q^2}{3\mathcal{D}_{QZ}^3\xi^2}\,\big(3(x_1-1)x_1+1\big)(x_2-1)(x_3-1)x_3^2\big(2\textsl{g}^{(-)}_Q-\textsl{g}^{(+)}_Q\big)\,,\nonumber\\
H_4&=\frac{2m_Q^2}{3\mathcal{D}_{QZ}^3\xi^3}\,(x_2-1)(x_3-1)x_3^2\nonumber\\
&\quad\times\Big[(1-x_3)(x_1-1)x_1P_Q+x_2x_3\big(3(x_1-1)x_1+1\big)\big(\textsl{g}^{(+)}_Q-2\textsl{g}^{(-)}_Q\big)\Big]\,,\nonumber\\
H_5&=-\frac{2}{\mathcal{D}_{QZ}^3\xi^4}\,(x_1-1)x_1(x_2-1)x_2(x_3-1)x_3^3\nonumber\\
&\quad\times\Big[m_Q^2(x_3-1)\Big(\textsl{g}^{(-)}_Q(x_1-1)x_1-2\textsl{g}^{(+)}_Q\big(3(x_1-1)x_1+1\big)\Big)+\textsl{g}^{(+)}_Qm_\chi^2(x_1-1)x_1x_2x_3\Big]\,,\nonumber\\
H_6&=-\frac{2m_\chi^2m_Q^2}{\mathcal{D}_{QZ}^4\xi^4}\,(x_1-1)x_1(x_2-1)x_2^2(x_3-1)^2x_3^4
\Big[\textsl{g}^{(-)}_Q(x_1-1)x_1+\textsl{g}^{(+)}_Q\big(3(x_1-1)x_1+1\big)\Big]\,,\nonumber\\
H_7&=\frac{2m_\chi^2m_Q^2}{\mathcal{D}_{QZ}^4\xi^5}\,(x_1-1)x_1(x_2-1)x_2^3(x_3-1)^2x_3^5
\Big[\textsl{g}^{(-)}_Q(x_1-1)x_1-\textsl{g}^{(+)}_Q\big(6(x_1-1)x_1+2\big)\Big]\,,
\end{align}
where $\xi$ is defined as in the Higgs case and
\begin{equation}
\begin{aligned}
P_Q=&\textsl{g}^{(+)}_Q\big(3(x_1-1)x_1+1\big)-2\textsl{g}^{(-)}_Q(x_1-1)x_1\,, \\
\mathcal{D}_{QZ}=&\frac{x_2^2x_3^2}{\xi}\,m_\chi^2+(x_2-1)\,x_3\,m_Z^2+(x_3-1)\,m_Q^2\,.
\end{aligned}
\end{equation}
Here there is no free coupling, and the loop-induced rate is fixed by $m_\chi$ alone. For the $Z$ boson mediated scenario the loop contribution changes our results negligibly.

\bibliographystyle{utphys}
\bibliography{bibliography}
\end{document}